\documentclass[aps,prc,preprint,groupedaddress]{revtex4-1}
\usepackage{amsmath}
\usepackage{multirow}
\usepackage{xcolor}
\usepackage{graphicx}
\usepackage[normalem]{ulem}  
\usepackage{hyperref}
\graphicspath{{figures/}{soft_figures/}{diagrams/}}
\newcommand{\figpanel}[3][0.325]{%
  \begin{minipage}[t]{#1\linewidth}%
    \includegraphics[width=\linewidth]{#2}%
  \end{minipage}}
\newcommand{\hicpanel}[3][0.48]{%
  \begin{minipage}[t]{#1\linewidth}%
    \includegraphics[width=\linewidth,trim=25 0 5 0,clip]{#2}%
  \end{minipage}}
\newcommand{\cfgstyles}{Line styles mark the four configurations: $\kappa_g=1.0$ and $0.16$, both with
  $\kappa_q=4.5\,\kappa_g$, so that $\mu_q^2=\mu_g^2$, each with the thermal masses
  switched on ($m_{\rm HTL}\neq0$) or off ($m_{\rm HTL}=0$).}

\newcommand{\Msq}{\overline{|\mathcal{M}|^{2}}}
\newcommand{\Msqreg}{\overline{|\mathcal{M}|^{2}}_{\mathrm{reg}}}
\newcommand{\Li}{\operatorname{Li}_{2}}
\newcommand{\dcd}{1+\delta_{cd}}

\newcommand{\dd}{\mathrm{d}}
\newcommand{\eq}{\;=\;}
\newcommand{\sigmas}{\hat\sigma^{ab\to cd}\left(\hat s\right)}

\begin{document}

\title{Modelling collisional energy loss of light and heavy quarks in the QGP}

\author{Josef Bobek}
\email[]{josef.bobek@fjfi.cvut.cz}
\author{Iurii Karpenko}
\email[]{iurii.karpenko@fjfi.cvut.cz}
\affiliation{Faculty of Nuclear Sciences and Physical Engineering, Czech Technical University in Prague, B\v{r}ehov\'a 7, 11519 Prague 1, Czech Republic}

\date{\today}

\begin{abstract}
We develop and benchmark a Monte Carlo procedure for the collisional energy loss of gluons, light quarks, and heavy quarks in the quark-gluon plasma. All leading-order $2\to2$ QCD processes, including flavour conversion and heavy-quark pair production, are sampled on the fly from regularised matrix elements, incorporating the exact kinematics of the thermal masses of the plasma partons, along with Bose enhancement and Pauli blocking factors. The scatterings are interleaved, time step by time step, with a transverse-momentum-ordered final-state shower evolved in space-time, and the struck medium partons can be followed as recoils. For a parton in a static medium, we quantify how the transverse-momentum broadening, the energy loss, and the transport coefficient $\hat q$ depend on the infrared regulator, the masses of medium partons, and the energy and mass of the parton.

In Pb+Pb collisions at $\sqrt{s_{\rm NN}}=5.02$~TeV, collisional energy loss alone, with a regulator matched to the hard-thermal-loop (HTL) energy loss and without recoils, reproduces the nuclear modification factor of inclusive jets measured by ATLAS in a broad transverse momentum range $p_{\rm T}^{\rm jet}=100$--800~GeV. The same scenario agrees, within the experimental uncertainties, with the measured nuclear modification factor of D$^0$-tagged jets and with the ratio of the $b$-jet to the inclusive-jet nuclear modification factor. The fragmentation function at high $z$ follows the energy loss through the migration of jets between fixed $p_{\rm T}^{\rm jet}$ intervals, and the recoil partons fill the deficit of soft particles inside the jets.
\end{abstract}

\maketitle
\section{INTRODUCTION}
Energy loss or suppression of jets and single hadrons with high transverse momentum $p_{\rm T}$, manifested as a downward shift of the properly normalised $p_{\rm T}$ distributions in heavy-ion collisions with respect to the proton-proton baseline, serves as robust evidence for the creation of a super-dense, super-hadronic state of matter, the quark-gluon plasma (QGP), produced at the Relativistic Heavy-Ion Collider (RHIC) at Brookhaven National Laboratory (BNL), as well as later at the Large Hadron Collider (LHC) at CERN. The shift corresponds to either the transition of populations of jets or single hadrons into lower-$p_{\rm T}$ bins (energy loss) or their entire disappearance (suppression), and it is generally driven by two mechanisms: momentum transfer due to collisions with the constituents of the medium or medium-induced gluon radiation. The former is also known as collisional (or elastic) energy loss, whereas the latter is known as radiative (or inelastic) energy loss.

The established paradigm in modern hard probe studies is that, for sufficiently hard partons in the QGP medium, the dominant energy loss mechanism is medium-induced gluon radiation. This, however, depends on the kind of observable and the associated medium effects. For example, the medium recoil process originates dominantly from elastic scatterings, which are therefore essential for the jet wake phenomenon in heavy-ion collisions~\cite{Jing:2025bwi}.

Collisional energy loss was, in fact, the first mechanism proposed for jet quenching. In the seminal preprint~\cite{Bjorken:1982tu}, Bjorken estimated the energy loss of an energetic parton due to elastic scatterings off the thermal quarks and gluons of the plasma, a QCD analogue of the ionisation energy loss of a charged particle traversing matter, and suggested that it could lead to the extinction of high-$p_{\rm T}$ jets, i.e., to events in which one jet escapes while its back-to-back partner is absorbed.
A complete leading-order calculation became possible with the soft/hard matching technique applied by Braaten and Thoma to the energy loss of a heavy fermion (a muon) in a hot QED plasma~\cite{Braaten:1991jj}. An arbitrary intermediate scale $q^*$, with $gT\ll q^*\ll T$, separates the two regions: momentum transfers $q>q^*$ are computed with tree-level matrix elements, which require no screening but depend logarithmically on $q^*$, whereas soft momentum transfers $q<q^*$ are computed with the propagator of the exchanged gauge boson resummed with hard thermal loops (HTL). The dependence on $q^*$ cancels in the sum, so that both ends of the logarithm are fixed by the physics of the plasma and by the kinematics of the scattering rather than by hand. The same method, applied to a heavy quark of mass $M_Q$ in the QGP~\cite{Braaten:1991we}, yields simple expressions for $-\dd E/\dd x$ in the two regimes $E\ll M_Q^2/T$ and $E\gg M_Q^2/T$, with a crossover at $E\approx 1.8\,M_Q^2/T$ for $n_f=2$.
It was also pointed out in the latter publication that, for light partons, a complete calculation of $\dd E/\dd x$ necessarily depends on the definition of the jet: very large energy transfers to a collinear recoil parton do not disperse energy into the plasma and should rather be interpreted as an evolution of the jet, a remark that is directly relevant to the medium-recoil effects mentioned above. The ultrarelativistic regime $E\gg M_Q^2/T$ was revisited by Peign\'e and Peshier~\cite{Peigne:2008nd}, who showed that the Braaten-Thoma result relies on the assumption that the momentum transfer is small compared to $E$, which does not hold in this regime.

Analytic calculations of this kind provide the mean energy loss of a single parton traversing a static and infinitely large medium. In a heavy-ion collision, however, the medium is finite and expanding, and the energy loss fluctuates strongly from parton to parton. Elastic scatterings deflect the projectile, may change its flavour, and set recoiling medium partons into motion. The parton receiving the kick is released from the medium and becomes part of a developing parton shower. These effects are most naturally accounted for in Monte Carlo event generators, several of which include elastic scatterings explicitly.

The level of sophistication in the modelling of elastic energy loss varies from generator to generator. An early example of the explicit Monte Carlo implementation of elastic scatterings with the QGP medium is JEWEL~\cite{Zapp:2008gi,Zapp:2013vla}, where the medium is represented as a collection of quasi-free partonic scattering centres, and the elastic interaction of a jet parton with a scattering centre is described by the leading $t$-channel term of the leading-order (LO) $2\to2$ cross-section, regularised in the infrared by a Debye mass $\mu_D$. Around the same time, a more advanced Monte Carlo model of purely elastic energy loss~\cite{Auvinen:2009qm} of leading partons was developed, featuring a hydrodynamically evolving medium. The scattering partners are sampled from Bose-Einstein or Fermi-Dirac distributions in the local rest frame of the fluid, and the full set of LO perturbative QCD $2\to2$ matrix elements is used, including the flavour-changing channels, with the singularities at $t,u\to 0$ regularised by a cut-off $|t|,|u|\geq m^2$, $m=s_m g_s T$, instead of HTL-resummed propagators. The Monte Carlo framework accounts for exact energy-momentum conservation, non-eikonal propagation, conversions of the leading parton species, and the creation of hard recoil partons from the medium. For a fixed coupling $\alpha_s=0.3$, elastic energy loss alone was found to be insufficient to describe the $\pi^0$ nuclear modification factor $R_{\rm AA}$ measured at RHIC, yet it is far from negligible. At the same time, the results turned out to be strongly sensitive to both $\alpha_s$ and the regulator $s_m$, so that the magnitude of $R_{\rm AA}$ alone cannot determine the relative importance of elastic processes.

The Linear Boltzmann Transport (LBT) model~\cite{He:2015pra,Luo:2023nsi} likewise implements the complete set of LO $2\to2$ processes with full matrix elements, including large-angle scatterings, annihilation, and flavour conversion. The divergences are regularised by the Lorentz-invariant condition $-s+\mu_D^2\leq t\leq-\mu_D^2$ with the LO Debye mass $\mu_D^2=g^2T^2(N_c+N_f/2)/3$, and the transport is based on local scattering rates in a medium evolving according to relativistic hydrodynamics. The defining feature of LBT is that, in addition to the jet partons, the recoiling thermal partons are tracked and further transported, together with the holes (``negative'' partons) left behind in the medium, whereas interactions among the jet and recoil partons themselves are neglected; hence, the attribute ``linear''. Already with elastic processes only, the recoil partons were found to have a significant influence on the jet shape, the fragmentation functions, and the angular distribution of reconstructed jets~\cite{He:2015pra}. In its present form~\cite{Luo:2023nsi}, LBT supplements the elastic scatterings with medium-induced gluon emission based on the higher-twist formalism, applied to both jet-shower and recoil partons, and the rescatterings of radiated gluons and recoil partons have been shown to be essential for the enhancement of soft particles towards the edge of the jet cone.

In this work, we develop a Monte Carlo procedure for the collisional energy loss of gluons, light quarks and heavy quarks, as a module of a jet energy loss event generator. All LO $2\to2$ QCD processes, including flavour conversion and heavy-quark pair production, are sampled from matrix elements regularised in the infrared by the screening masses of the plasma, with the exact kinematics of the thermal masses of the medium partons and with Bose enhancement and Pauli blocking. The scatterings are interleaved, time step by time step, with a $k_{\rm T}$-ordered final-state parton shower \`a la PYTHIA~8 evolved in space-time, so that every formed parton of the shower scatters, and the struck medium partons can be followed as recoils. We first describe the model (Sec.~\ref{sec:model}), then benchmark the momentum broadening, the energy loss and $\hat q$ of a single parton in a static medium (Sec.~\ref{sec:brick}), and finally
compare jet observables in Pb+Pb collisions at $\sqrt{s_{\rm NN}}=5.02$~TeV with data (Sec.~\ref{sec:hic}). Incorporation of the medium-induced radiation and the details of the shower algorithm will be presented in an upcoming publication.

\section{The Model}\label{sec:model}
\subsection{Masses and regulators}\label{sec:masses}
The gluon screening scale is proportional to the Debye mass, which is obtained from the static limit of
the longitudinal gluon self-energy~\cite{Weldon:1982aq},
\begin{equation}
  m_D^2(T) \eq 4\pi\,\alpha_s\left(\frac{N_c}{3}+\frac{N_f}{6}\right)T^2 .
  \label{eq:debye}
\end{equation}
The plasma consists of gluons and $N_f=3$ light quark flavours. Throughout the study, $\alpha_s$ is the temperature-dependent
effective coupling of Ref.~\cite{Karpenko:2024fgg},
\begin{equation}
  \alpha_s(T)\eq\frac{0.42}{\ln\left(1.15+0.64\,T/T_c\right)} ,
  \label{eq:alphas}
\end{equation}
with $T_c$ the freeze-out temperature of the hydrodynamic medium; a fixed $\alpha_s=0.3$ is available as an option.
The same self-energies also give the plasma constituents an effective mass, whose value
depends on the momentum region probed. For soft momenta, $p \ll gT$, the HTL
propagators develop poles at~\cite{Weldon:1982aq,Weldon:1982bn}
\begin{align}
  m_{q,\mathrm{th}}^2 &\eq \frac{\pi\,C_F\,\alpha_s}{2}\,T^2
                       \eq \frac{g^2 C_F}{8}\,T^2 ,
  \label{eq:mqth}\\[2pt]
  m_{g,\mathrm{th}}^2 &\eq \frac{m_D^2}{3} .
  \label{eq:mgth}
\end{align}
For hard momenta,
$p \gg gT$---the regime relevant for both the propagating jet parton and
the exchanged and radiated quanta---the dispersion relation instead
approaches $E^2 \eq p^2 + m_\infty^2$, with the asymptotic masses~\cite{Arnold:2002zm}
\begin{align}
  m_{q,\infty}^2 &\eq \frac{g^2 C_F}{4}\,T^2 \eq 2\,m_{q,\mathrm{th}}^2 ,
  \label{eq:mqasym}\\[2pt]
  m_{g,\infty}^2 &\eq \frac{m_D^2}{2} \eq \frac{3}{2}\,m_{g,\mathrm{th}}^2 .
  \label{eq:mgasym}
\end{align}
In the simulation, the medium partons carry the thermal masses, and the free jet partons carry the asymptotic ones on top of
their current mass, which is zero for the light quarks; a heavy quark carries $M_Q^2+m_{q,\infty}^2$, with the vacuum
masses $m_c=1.5$~GeV and $m_b=4.8$~GeV. A jet parton outside the medium, $T<T_c$, is placed on the vacuum shell of its
flavour: massless for a gluon, the constituent masses $m_u=m_d=0.33$~GeV and $m_s=0.5$~GeV for the light quarks, and
$M_Q$ for a heavy quark. With the thermal masses switched off, as in some configurations below, both the thermal and
the asymptotic masses vanish: the medium partons are massless, and a jet parton in the medium carries its current mass
alone.
The regulator $\mu^2$ can generally be different for quark and gluon exchange. For this reason, we introduce infrared regulators
\begin{align}
    \mu_g^2(T)&\eq\kappa_g\, m_D^2(T),\label{eq:mug}\\
    \mu_q^2(T)&\eq\kappa_q\, m_{q,\infty}^2(T),\label{eq:muq}
\end{align}
where $\kappa_g$ and $\kappa_q$ are tunable parameters; a fraction of the Debye mass was used as the regulator also in Ref.~\cite{Gossiaux:2008jv}. The regulators do not
depend on whether the thermal masses are switched on. The regulators $\mu_g^2$ and $\mu_q^2$ are applied to the squared matrix element to regulate the divergences of the $t$ and $u$ channels by shifting the
Mandelstam variables in the denominator,
\begin{equation}
  \Msq\eq\frac{N(\hat s,\hat t,\hat u)}{\hat s^{n_s}\,\hat t^{n_t}\,\hat u^{n_u}}
  \qquad\longrightarrow\qquad
  \Msqreg\eq\frac{N(\hat s,\hat t,\hat u)}{\hat s^{n_s}\,(\hat t-\mu_t^{2})^{n_t}\,(\hat u-\mu_u^{2})^{n_u}},
  \label{eq:regprescription}
\end{equation}
with $\mu_t^{2},\mu_u^{2}\in\{\mu_g^{2},\mu_q^{2}\}$ fixed per process.
In $Qg\to Qg$ and $gg\to Q\bar Q$, the numerator vanishes at the heavy-quark poles for $M_Q\to0$, where they become the
single poles of $gq\to gq$ and $gg\to q\bar q$. Only one power of each heavy-quark propagator is therefore regularised,
e.g., $(M_Q^2-\hat u)^2\to(M_Q^2-\hat u)(M_Q^2+\mu_q^2-\hat u)$, so that $\Msqreg$ reduces to the regularised light
process for $M_Q\to0$; the other power is bounded away from zero by $M_Q^2$ on the physical window
(Appendices~\ref{app:ggQQ} and~\ref{app:QgQg}).
All these mass scales are compared as functions of the temperature in Fig.~\ref{fig:masses} of
Appendix~\ref{app:masses}.
\subsection{Density of scattering centres}\label{sec:density}
The number of scattering centres per unit volume in the local rest frame of the medium follows from the
corresponding equilibrium distribution. For a species of degeneracy $g$
carrying a thermal mass $m$, the integration over the momentum distribution
can be written as a Bessel series,
\begin{align}
  n_q(T,m) &\eq \frac{g_q}{2\pi^2}\,m^2 T
              \sum_{k=1}^{\infty}\frac{(-1)^{k+1}}{k}\,
              K_2\!\left(\frac{k\,m}{T}\right) ,
  \label{eq:nq}\\[2pt]
  n_g(T,m) &\eq \frac{g_g}{2\pi^2}\,m^2 T
              \sum_{k=1}^{\infty}\frac{1}{k}\,
              K_2\!\left(\frac{k\,m}{T}\right) ,
  \label{eq:ng}
\end{align}
where $K_2$ is the modified Bessel function of the second kind, and the
alternating sign in the quark case is the signature of Fermi statistics. The degeneracies are $g_q=4N_cN_f=36$ for the quarks and antiquarks (spin,
colour, flavour) and $g_g=2(N_c^2-1)=16$ for the gluons.

The medium partons follow, in the fluid rest frame, the Fermi-Dirac distribution for quarks and the
Bose-Einstein distribution for gluons,
\begin{equation}
  f_F(E,T) \eq \frac{1}{e^{E/T}+1} ,
  \qquad
  f_B(E,T) \eq \frac{1}{e^{E/T}-1} ,
  \label{eq:distributions}
\end{equation}
Writing $\dd^3p = 4\pi p^2\, \dd p$ and using $p\,\dd p = E\,\dd E$, the energy of a thermal parton, irrespective
of any collision, is distributed according to
\begin{equation}
  \frac{\dd N}{\dd E} \propto E\,p\,f_{F,B}(E).
  \label{eq:dNdE}
\end{equation}
This distribution, normalised in Eq.~(\ref{eq:wb}), enters the rate (Sec.~\ref{sec:rate}) and gives the energy of the
thermal neutraliser that closes the colour line of a struck medium parton (Sec.~\ref{sec:recoils}). The scattering
partner of a jet parton is additionally weighted by the flux and the cross-section of the collision, and its energy is
sampled from Eq.~(\ref{eq:Jmassless}) (Sec.~\ref{sec:mc}).
\subsection{Elastic scatterings}
\subsubsection{Matrix element and cross-section}
The prescription starts with the squared matrix element $\Msq$, which is constructed for all possible QCD elastic
scattering processes at LO with massless external legs and intermediate partons, covering all possible channels and their
interferences (Table~\ref{tab:mesq} in Appendix~\ref{app:mesq}). The vacuum masses of heavy quarks in the processes $Qg\to Qg$, $Qq\to Qq$, $gg\to Q\bar Q$, and
$q\bar q\to Q\bar Q$ are kept, $M_Q\neq0$. $\Msq$ contains poles in $\hat s$, $\hat t$, and $\hat u$. Only the $\hat t$- and
$\hat u$-channel poles diverge in the physical region, and they are regularised with the prescription of
Eq.~(\ref{eq:regprescription}). The terms with $\hat s$ in the denominator are not shifted: their numerators vanish as
fast as $\hat s$ does, since $|\hat t|,|\hat u|\leq\hat s$ for massless legs, and the $\hat s$-channel heavy-quark
propagator is kept off its pole by $M_Q$. The regularised matrix element is then written as a
function of two Mandelstam variables, $\Msqreg(\hat s,\hat t)$, by eliminating $\hat u$ with the kinematics of the
massless legs, $\hat s+\hat t+\hat u=0$, or $\hat s+\hat t+\hat u=2M_Q^2$ in the processes with heavy quarks.

In the simulation, all partons also carry in-medium masses (Sec.~\ref{sec:masses}), the thermal masses for the medium
partons and the asymptotic masses for the jet partons, which $\Msq$ does not contain. The
Mandelstam variables of a collision with massive external legs satisfy
\begin{equation}
  \hat s+\hat t+\hat u\eq m_a^2+m_b^2+m_c^2+m_d^2 ,
  \label{eq:mandelstam}
\end{equation}
so the massless function $\Msqreg$ has to be evaluated at a point of massless kinematics that represents the
collision. Its first argument is fixed by the strength of the poles. A massless matrix element depends on $\hat s$ only
through $2p_a\cdot p_b$, and its leading term at small $|\hat t|$ is proportional to $\hat s^2/\hat t^2$. We therefore
evaluate it at the reduced Mandelstam variable
\begin{equation}
  \hat s_{\rm red}\;\equiv\;\hat s-m_a^2-m_b^2\eq2p_a\cdot p_b .
  \label{eq:sred}
\end{equation}
At $\hat s$ itself, the leading term would grow against the flux of the massive legs by $(\hat s/\hat s_{\rm red})^2$,
which, for a carrier with $m_a^2\gg2p_a\cdot p_b$, makes the cross-section grow with its mass. The heavy quark in
$Qg\to Qg$ and $Qq\to Qq$ maintains its mass, $M_Q^2=m_a^2$, and $\Msqreg$ is evaluated at $\hat s-m_b^2$, so that again
$\hat s-m_b^2-M_Q^2=2p_a\cdot p_b$. In the pair channels $gg\to Q\bar Q$ and $q_i\bar q_i\to Q\bar Q$, $\Msqreg$ is evaluated
at $\hat s_{\rm red}$ with $M_Q^2=m_c^2-(m_a^2+m_b^2)/4$, so that the threshold $\hat s_{\rm red}=4M_Q^2$ coincides with the
physical one, $\hat s=4m_c^2$.

The cross-section is the integral of the matrix element over the physical range of $\hat t$, with the flux of the
massive incoming legs $1/(16\pi\lambda(\hat s,m_a^2,m_b^2))$, where $\lambda$ is the K\"all\'en function
\begin{equation}
  \lambda(a,b,c)\eq a^{2}+b^{2}+c^{2}-2ab-2ac-2bc.
  \label{eq:kallen}
\end{equation}
The kinematic boundaries $\hat t_\pm$ are the exact four-mass Mandelstam bounds
\begin{equation}\label{eq:tbounds}
\begin{aligned}
\hat t_\pm\eq&m_a^{2}+m_c^{2}
        -\frac{(\hat s+m_a^{2}-m_b^{2})(\hat s+m_c^{2}-m_d^{2})
               \mp\sqrt{\lambda(\hat s,m_a^{2},m_b^{2})\,\lambda(\hat s,m_c^{2},m_d^{2})}}{2\hat s}\\
    \eq& m_a^2 + m_c^2 - 2E_a^\ast E_c^\ast \pm 2p_a^\ast p_c^\ast ,
\end{aligned}
\end{equation}
where
\begin{alignat}{2}
  E_a^\ast &\eq \frac{\hat s+m_a^2-m_b^2}{2\sqrt{\hat s}} , &\qquad
  p_a^\ast &\eq \frac{\lambda^{1/2}(\hat s,m_a^2,m_b^2)}{2\sqrt{\hat s}} , \\
  E_c^\ast &\eq \frac{\hat s+m_c^2-m_d^2}{2\sqrt{\hat s}} , &\qquad
  p_c^\ast &\eq \frac{\lambda^{1/2}(\hat s,m_c^2,m_d^2)}{2\sqrt{\hat s}} ,
\end{alignat}
are the centre-of-mass energies and momenta. In the massless limit, $\hat t_+=0$ and $\hat t_-=-\hat s$.

A single point of massless kinematics with first argument $\hat s_{\rm red}$ cannot reproduce both physical exchange
invariants: by Eq.~(\ref{eq:mandelstam}), $\hat s_{\rm red}+\hat t+\hat u=m_c^2+m_d^2$. If the second argument is the
physical $\hat t$, the $\hat t$-channel propagators of $\Msqreg$ are evaluated at the physical $\hat t$, but the
$\hat u$-channel propagators at
\begin{equation}
  \hat u_{\rm red}\;\equiv\;-\hat s_{\rm red}-\hat t\eq\hat u-m_c^2-m_d^2 .
\end{equation}
In an elastic collision with all legs on their shells, $m_c=m_a$ and $m_d=m_b$, the boundaries of Eq.~(\ref{eq:tbounds})
are
\begin{equation}
  \hat t_+\eq0 ,\qquad \hat t_-\eq-\frac{\lambda(\hat s,m_a^2,m_b^2)}{\hat s}\eq-\hat s_{\rm red}+\varepsilon ,\qquad
  \varepsilon\eq m_a^2+m_b^2-\frac{(m_a^2-m_b^2)^2}{\hat s}\;\geq\;0 .
  \label{eq:eps}
\end{equation}
The window therefore reaches the $\hat t$-channel pole at $\hat t=0$, whereas at its lower end $\hat u_{\rm red}=-\varepsilon$,
and the $\hat u$-channel pole is regularised by $\mu_u^2+\varepsilon$ instead of $\mu_u^2$. For identical outgoing partons the
two poles correspond to the same configurations with $c$ and $d$ interchanged, and the symmetry factor $1/(\dcd)$ then
averages an unsuppressed and a suppressed peak. Since each peak contributes $\int\dd\hat t/(\mu^2-\hat t)^2\simeq1/\mu^2$,
the cross-section is reduced to $\simeq\frac12[1+\mu^2/(\mu^2+\varepsilon)]$ of its symmetric value at every $\hat s$, to 0.58
for $gg\to gg$ at $T=0.3$~GeV and $\kappa_g=0.16$.

We therefore evaluate the two poles at separate points of massless kinematics. The regularised matrix element of the
processes with massless external legs is split into two terms,
\begin{equation}
  \Msqreg\eq\Msqreg(\hat{s}_{\rm red},\hat t_t)\,g(x_t)+\Msqreg(\hat{s}_{\rm red},\hat t_u)\,g(1-x_u),
  \qquad x_{t,u}\equiv-\frac{\hat t_{t,u}}{\hat s_{\rm red}} ,
  \label{eq:copies}
\end{equation}
where $\hat t_t$ and $\hat t_u$ are given below in Eq.~(\ref{eq:tu}), and $g(x)$ is a weight on $0\leq x\leq1$ that satisfies
$g(x)+g(1-x)=1$, so that $\int_0^1\!\dd x\,g(x)=\int_0^1\!\dd x\,g(1-x)=\frac12$. Furthermore, we require $g$ to decrease from 1 at the $\hat t$-channel pole ($x=0$) to 0 at the
$\hat u$-channel pole ($x=1$), and $g(1-x)$ to do the reverse. These properties are fulfilled by
\begin{equation}
  g(x)\eq(1-x)^2(1+2x) .
  \label{eq:g-weight}
\end{equation}

The first term of Eq.~(\ref{eq:copies}) contains the full $\hat t$-channel pole and no $\hat u$-channel pole; the second contains the full $\hat u$-channel pole and no $\hat t$-channel pole,
and both are non-negative. Each term is evaluated at a point of massless kinematics of its own, at which its pole
variable is the physical exchange invariant measured from the largest value it can take. For two on-shell momenta,
$(p_i-p_j)^2=m_i^2+m_j^2-2p_i\cdot p_j\leq(m_i-m_j)^2$, with equality only if $i$ and $j$ are at rest relative to each other.
The $\hat t$-channel exchange, $p_a-p_c=p_d-p_b$, and the $\hat u$-channel exchange, $p_a-p_d=p_c-p_b$, are subject to this
bound at both of their vertices, so their largest scales are
\begin{equation}
  q_{t,\max}^2\eq\min\bigl[(m_a-m_c)^2,\,(m_b-m_d)^2\bigr] ,\qquad
  q_{u,\max}^2\eq\min\bigl[(m_a-m_d)^2,\,(m_b-m_c)^2\bigr] .
  \label{eq:qmax}
\end{equation}
The first term of Eq.~(\ref{eq:copies}) is evaluated at the massless point $(\hat s_{\rm red},\hat t_t)$, whose second invariant equals
$\hat t-q_{t,\max}^2$; the second is at the massless point $(\hat s_{\rm red},\hat t_u)$, whose third invariant,
$-\hat s_{\rm red}-\hat t_u$, equals $\hat u-q_{u,\max}^2$. With Eq.~(\ref{eq:mandelstam}),
\begin{equation}
  \hat t_t\eq\hat t-q_{t,\max}^2 ,\qquad \hat t_u\eq\hat t-\left(m_c^2+m_d^2-q_{u,\max}^2\right) .
  \label{eq:tu}
\end{equation}
In an elastic collision, $c$ and $d$ remain on the shells of $a$ and $b$, so that $q_{t,\max}^2=0$ and $\hat t_t=\hat t$;
$q_{t,\max}^2$ differs from zero in gluon fusion $gg\to q_i\bar q_i$ and the annihilation channels $q_i\bar q_i\to gg$, in which the exchanged
quark connects partons on different shells. For a light jet parton, $q_{u,\max}^2$ is at most of the order of the
differences of the thermal masses, whereas for a heavy carrier, such as a coherent bunch of partons, it keeps the
$\hat u$-channel pole out of the physical region by design.

The cross-section in this scheme is
\begin{equation}
\begin{aligned}
  \sigmas\eq&\frac{1}{16\pi\,\lambda(\hat s,m_a^{2},m_b^{2})}\int_{\hat t_-}^{\hat t_+}\!\dd\hat t\,
   \Bigl[\Msqreg^{\,ab\to cd}(\hat s_{\rm red},\hat t_t)\,g(x_t)\\
  &\qquad+(1-\delta_{cd})\,\Msqreg^{\,ab\to cd}(\hat s_{\rm red},\hat t_u)\,g(1-x_u)\Bigr] ,
\end{aligned}
  \label{eq:sigmadef}
\end{equation}
where each term contributes only when its second argument lies in $[-\hat s_{\rm red},0]$. For identical outgoing partons, $\delta_{cd}=1$, the second term describes the configurations of the first with $c$ and $d$ interchanged; it is omitted, as it takes the place of the symmetry factor $1/(\dcd)$.

For massless legs, $q_{t,\max}^2=q_{u,\max}^2=0$, $\hat t_t=\hat t_u=\hat t$ and $x_t=x_u=-\hat t/\hat s_{\rm red}\equiv x$, and the two terms add up to $\Msqreg$. For identical outgoing partons, $\Msqreg$ is symmetric under $x\to1-x$, so the first term integrates to half of $\Msqreg$ over $[-\hat s,0]$, and Eq.~(\ref{eq:sigmadef}) reduces to the massless cross-section.

For legs on their thermal shells, the first term coincides with $\Msqreg$ near the $\hat t$-channel pole, while at the lower end of the window, where Eq.~(\ref{eq:eps}) leaves the gap $\varepsilon$, $g(x_t)\simeq3(1-x_t)^2$ is negligible. The second term continuously takes over for $x_u\to1$ via the weight $g(1-x_u)$, where $\Msqreg$ is properly evaluated. For identical outgoing partons, the cross-section therefore approaches its symmetric value with the first term.

For a carrier much heavier than the medium parton, $m_c=m_a=M\gg T$, such as a parton that scatters coherently with the invariant mass of its shower, $q_{u,\max}^2=(M-m_b)^2$ keeps the second term far from its pole, and the window covers only $x_t\leq4p_b^2/\hat s_{\rm red}\ll1$, where $p_b$ is the momentum of $b$ in the rest frame of $a$ and $g\simeq1$. The cross-section is the full $\hat t$-channel contribution without a symmetry factor, i.e., screened Rutherford scattering with $\hat s_{\rm red}^2/\lambda=1/v_{ab}^2$, where $v_{ab}$ is the velocity of $b$ in the rest frame of $a$. This is the static limit of a distinguishable colour source, and it does not depend on $M$.

The fact that we use massless matrix elements with regularisation $\Msqreg$ instead of calculating $\Msq$ with external legs of general masses $m_a,m_b,m_c,m_d$, along with a mass for an intermediate leg $\mu$, makes this framework usable for Monte-Carlo simulations without precalculated rate tables. For the pure $\hat t$-channel process $q_iq_j\to q_iq_j$ with legs on their mass shells, $m_c=m_a$ and $m_d=m_b$, and a gluon of mass $\mu_g$, the tree-level result can be compared directly. The quark currents are conserved, so the result does not depend on the gauge, and
\begin{equation}
  F_{\rm massive}(\hat s,\hat t)\eq F^{q_iq_j\to q_iq_j}(\hat s_{\rm red},\hat t)
  +\frac{2(m_a^2+m_b^2)\,\hat t}{(\mu_g^2-\hat t)^2} ,
  \label{eq:ijij_massive}
\end{equation}
with $F^{q_iq_j\to q_iq_j}$ of Eq.~(\ref{eq:ijij_F}) and $\hat s_{\rm red}$ of Eq.~(\ref{eq:sred}). The massive legs therefore leave the $\hat t$-channel pole and its residue unchanged once $\Msqreg$ is evaluated at $\hat s_{\rm red}$. The difference vanishes for $\hat t\to0$ and reaches $-2(m_a^2+m_b^2)/\hat s_{\rm red}$ of $\Msqreg$ at the backward end of the window, where the matrix element is smallest. For a light quark on its asymptotic shell scattering off a thermal quark, the scheme of Eq.~(\ref{eq:sigmadef}) overestimates the thermally averaged rate and $\hat q$ by less than 2\,\% at $E=3$~GeV, 0.4\,\% at 10~GeV and 0.03\,\% at 50~GeV, for $0.2\leq T\leq0.5$~GeV and both $\kappa_g=1.0$ and 0.16. The comparison is gauge independent only for processes without external or exchanged gluons, such as $q_iq_j\to q_iq_j$; the full calculation with massive legs and massive propagators exists for all binary channels in quasiparticle models~\cite{Berrehrah:2013mua,Moreau:2019vhw}, where the cross-sections are tabulated. It fixes the role of the masses of the external legs only; the regulator $\mu_g^2$ itself stands in for the HTL-resummed exchange, and its value is discussed in Sec.~\ref{sec:brick}.

Below $\hat s_{\rm red}=\max(\mu_g^2,\mu_q^2)$ the two terms are no longer dominated by their poles, and the processes with
massless external legs are not evaluated there. The processes with heavy quarks, whose $\Msqreg$ contains $M_Q$ and whose
outgoing partons are never identical, are not split; for them the bracket in Eq.~(\ref{eq:sigmadef}) is $\Msqreg$ itself,
and the pair channels are integrated over the part of $[\hat t_-,\hat t_+]$ covered by their own window
(Appendices~\ref{app:ggQQ} and~\ref{app:iiQQ}).
\subsubsection{Elastic rate}\label{sec:rate}
The elastic rate can be expressed as
\begin{equation}\label{eq:Gamma_general}
\begin{aligned}
\Gamma^{a b \to c d}\eq & \frac{g_b}{2 E_a} \int \frac{\dd^3 p_b}{(2 \pi)^3 2 E_b} \int \frac{\dd^3 p_c}{(2 \pi)^3 2 E_c} \int \frac{\dd^3 p_d}{(2 \pi)^3 2 E_d} \\
& f_b\left(E_b, T\right)\left[1\pm f_c\left(E_c, T\right)\right]\left[1\pm f_d\left(E_d, T\right)\right]\Msqreg(\hat s, \hat t)\\
&(2 \pi)^4 \delta^{(4)}\left(p_a+p_b-p_c-p_d\right) .
\end{aligned}
\end{equation}
The factors $\left[1\pm f_c\left(E_c, T\right)\right]\left[1\pm f_d\left(E_d, T\right)\right]$ correspond to Pauli blocking ($-$ sign) and Bose enhancement ($+$ sign) for the outgoing particles; an outgoing heavy quark carries none since the medium is assumed to contain no heavy quarks. They depend on the full kinematics of the collision through $E_c$ and $E_d$. The factors are replaced in the rate by their upper bound $B^{cd}$ and restored collision by collision in the Monte Carlo (Sec.~\ref{sec:mc}) via a veto,
\begin{equation}
    \Gamma^{ab\to cd}\eq B^{cd}\,\Gamma_0^{ab\to cd}\,\Big\langle\frac{\left[1\pm f_c\left(E_c, T\right)\right]\left[1\pm f_d\left(E_d, T\right)\right]}{B^{cd}}\Big\rangle ,
    \label{eq:Gamma_thinned}
\end{equation}
where the mean runs over the collisions distributed as in $\Gamma_0^{ab\to cd}$, the rate without the factors,
\begin{equation}
    \Gamma_0^{ab\to cd}\eq g_b \int\! \frac{\dd^3 p_b}{(2\pi)^3}\; f_b\left(E_b, T\right)\;
                 v_{\rm rel}(\hat s,E_a,E_b)\; \sigmas ,
\end{equation}
where $v_{\rm rel}$ is the M\o{}ller velocity
\begin{equation}\label{eq:moller}
    v_{\rm rel}(\hat s,E_a,E_b) \eq \frac{\sqrt{\lambda(\hat s,m_a^{2},m_b^{2})}}{2E_a E_b}.
\end{equation}

We convert the integral over $\dd^3p_b/(2\pi)^3$ into spherical coordinates and map the integral over $\cos\theta_{12}$ onto the Mandelstam variable $\hat s$,
\begin{equation}
    \frac{\mathrm d^3p_b}{(2\pi)^3}\eq\frac{2\pi\,p_b^2\,\mathrm dp_b\,\mathrm d\cos\theta_{12}}{(2\pi)^3}
\eq\frac{p_bE_b\,\mathrm dE_b}{4\pi^2}\;\frac{\mathrm d\hat s}{2p_ap_b}
\eq\frac{E_b\,\mathrm dE_b\,\mathrm d\hat s}{8\pi^2\,p_a} .
\end{equation}
The elastic rate then takes the form commonly used for its numerical evaluation,
\begin{equation}
\begin{aligned}
\Gamma_0^{ab\to cd}(E_a,T)\eq&\frac{g_b}{2\pi^2}\int_{m_b}^{\infty}\!\mathrm dE_b\;p_bE_b\,f_b\left(E_b, T\right)\times\\
&\times\frac{1}{4p_ap_b}\int_{\hat s_-}^{\hat s_+}\!\mathrm d\hat s\;v_{\rm rel}(\hat s,E_a,E_b)\,\sigmas,
\end{aligned}
\end{equation}
where the kinematic boundaries of $\hat s$ are
\begin{equation}
    \hat s_\pm \eq m_a^2+m_b^2+2E_aE_b \pm 2p_ap_b.
\end{equation}
The width of the $\hat s$ window is
\begin{equation}
    \Delta \hat s\;\equiv\; \hat s_+-\hat s_-\eq4p_ap_b,
\end{equation}
and, with Eqs.~(\ref{eq:nq}) and (\ref{eq:ng}), we define the normalised thermal weight
\begin{equation}
w_b(E_b,T)\;\equiv\;\frac{p_bE_bf_b\left(E_b, T\right)}{\int_{m_b}^\infty\mathrm dE\,pE\,f_b(E,T)}\eq \frac{g_b}{2\pi^2}\frac{p_bE_bf_b\left(E_b, T\right)}{n_b(T)},\qquad\int_{m_b}^\infty\!\mathrm dE_b\,w_b\eq1 .
\label{eq:wb}
\end{equation}
The rate without the final-state factors then factorises into the density of scattering centres and a two-dimensional mean of $v_{\rm rel}\,\hat\sigma$ over a uniform $\hat s$ and a thermally weighted $E_b$,
\begin{equation}
\begin{aligned}
    \Gamma_0^{ab\to cd}(E_a,T)\eq&n_b(T)\,\Big\langle v_{\rm rel}(\hat s,E_a,E_b)\;\sigmas\Big\rangle_{(E_b,\hat s)},\\
\big\langle X\big\rangle_{(E_b,\hat s)}\;\equiv\;&\int_{m_b}^{\infty}\!\mathrm dE_b\;w_b(E_b,T)\;\frac{1}{\Delta \hat s}\int_{\hat s_-}^{\hat s_+}\!\mathrm d\hat s\;X.
\end{aligned}
\end{equation}
The total rate for a jet parton is
\begin{equation}
\begin{aligned}
    \Gamma^g \eq&
\Gamma^{g g \to g g} + \sum_i\left[\Gamma^{g g \to q_i \bar{q}_i}+\Gamma^{g q_i \to g q_i}+\Gamma^{g \bar{q}_i \to g \bar{q}_i}\right]+\sum_{Q=c,b}\Gamma^{gg\to Q\bar Q},\\
\Gamma^{q_i} 
    \eq&\Gamma^{q_i g \to q_i g}+\sum_{j\neq i}\left[\Gamma^{q_i q_j \to q_i q_j}+\Gamma^{q_i \bar{q}_j \to q_i \bar{q}_j}+\Gamma^{q_i \bar{q}_i \to q_j \bar{q}_j}\right]\\
    &+\Gamma^{q_i q_i \to q_i q_i}+\Gamma^{q_i \bar{q}_i \to q_i \bar{q}_i}+\Gamma^{q_i \bar{q}_i \to gg}+\sum_{Q=c,b}\Gamma^{q_i\bar q_i\to Q\bar Q},\\
\Gamma^{Q}
    \eq&\Gamma^{Qg\to Qg}+\sum_i\left[\Gamma^{Qq_i\to Qq_i}+\Gamma^{Q\bar q_i\to Q\bar q_i}\right],
\end{aligned}
\end{equation}
where the sums over $i$ and $j$ run over the $N_f$ light flavours. In the light pair channels $gg\to q_i\bar q_i$ and
$q_i\bar q_i\to q_j\bar q_j$ both outgoing quarks carry the mass of a free jet quark in the medium, $m_{q,\infty}$,
the same for all light flavours, whose current masses vanish. A heavy quark only scatters elastically, without
annihilation. The heavy-quark pair channels $gg\to Q\bar Q$ and $q_i\bar q_i\to Q\bar Q$ have their rates computed separately for charm and bottom with their own mass (Appendices~\ref{app:ggQQ} and~\ref{app:iiQQ}), and carry no Bose or Pauli factor for the outgoing pair.

The bound is $1$ for Pauli blocking. An outgoing gluon is never lighter than a medium gluon, $E\ge m_g$, so $1+f_g(m_g,T)$ bounds its Bose factor. For two outgoing gluons ($gg\to gg$, $q\bar q\to gg$), $\ln(1+f_g)$ is convex in $E$, so the product is largest at an end of $E_c+E_d=E_a+E_b\ge E_a$,
\begin{equation}
    B^{cd}\eq\begin{cases}
      1 & \text{no outgoing gluon},\\
      1+f_g(m_g,T) & \text{one outgoing gluon},\\
      \left[1+f_g(m_g,T)\right]\left[1+f_g(\max(E_a-m_g,m_g),T)\right] & \text{two outgoing gluons}.
    \end{cases}
    \label{eq:Bcd}
\end{equation}
With the in-medium masses, $B^{cd}\lesssim1.4$ for $T\le0.5$~GeV.

\begin{figure}
  \centering
  \figpanel[0.48]{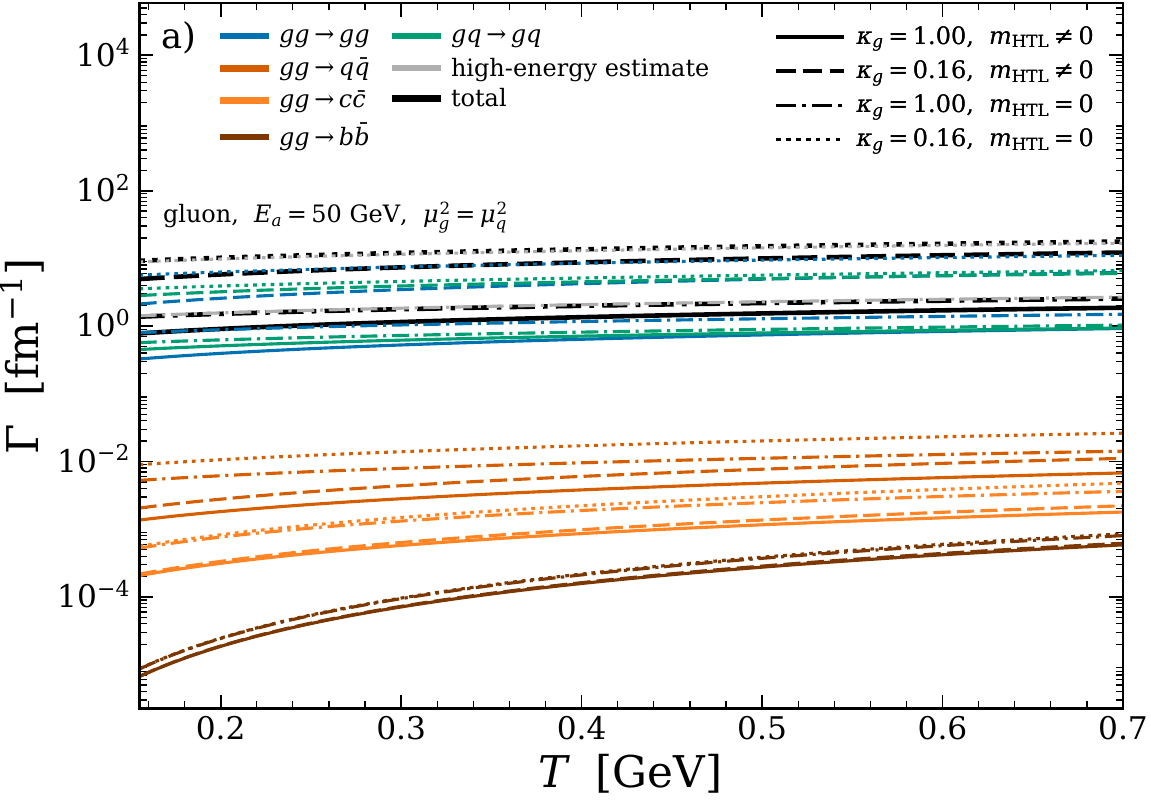}{a}\hfill
  \figpanel[0.48]{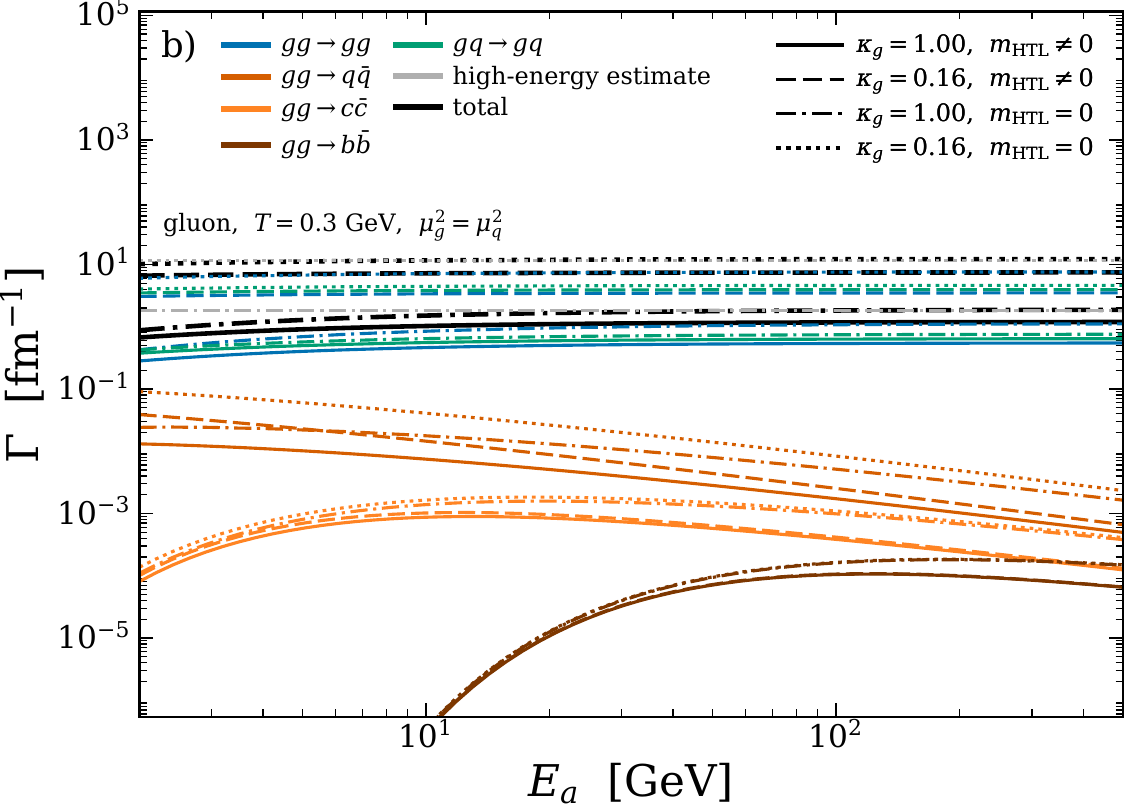}{b}\\[5pt]
  \figpanel[0.48]{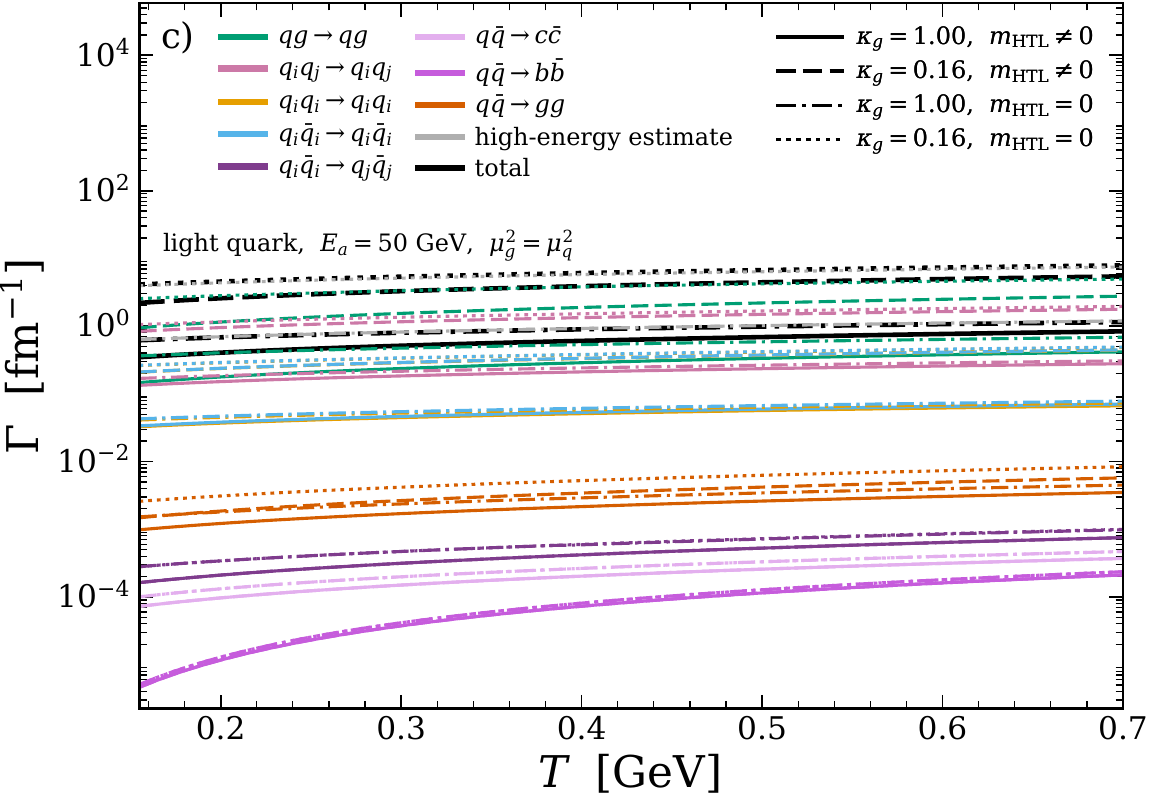}{c}\hfill
  \figpanel[0.48]{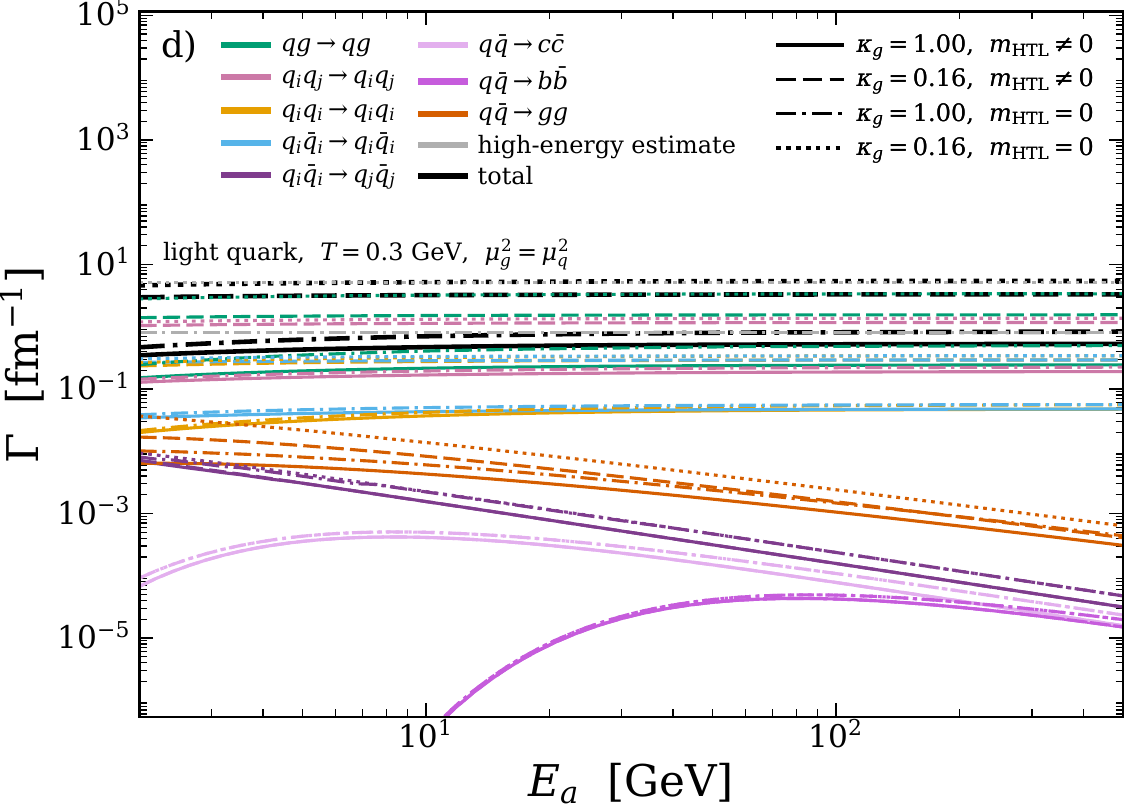}{d}\\[6pt]
  \figpanel[0.48]{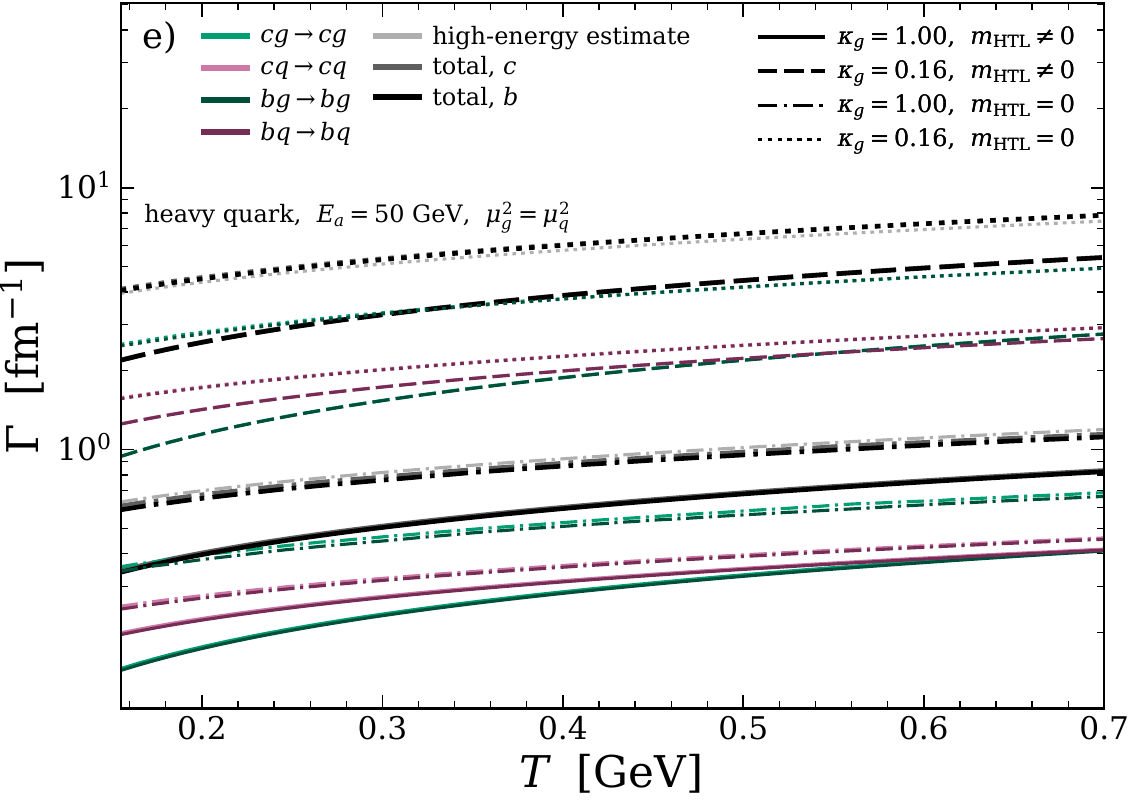}{e}\hfill
  \figpanel[0.48]{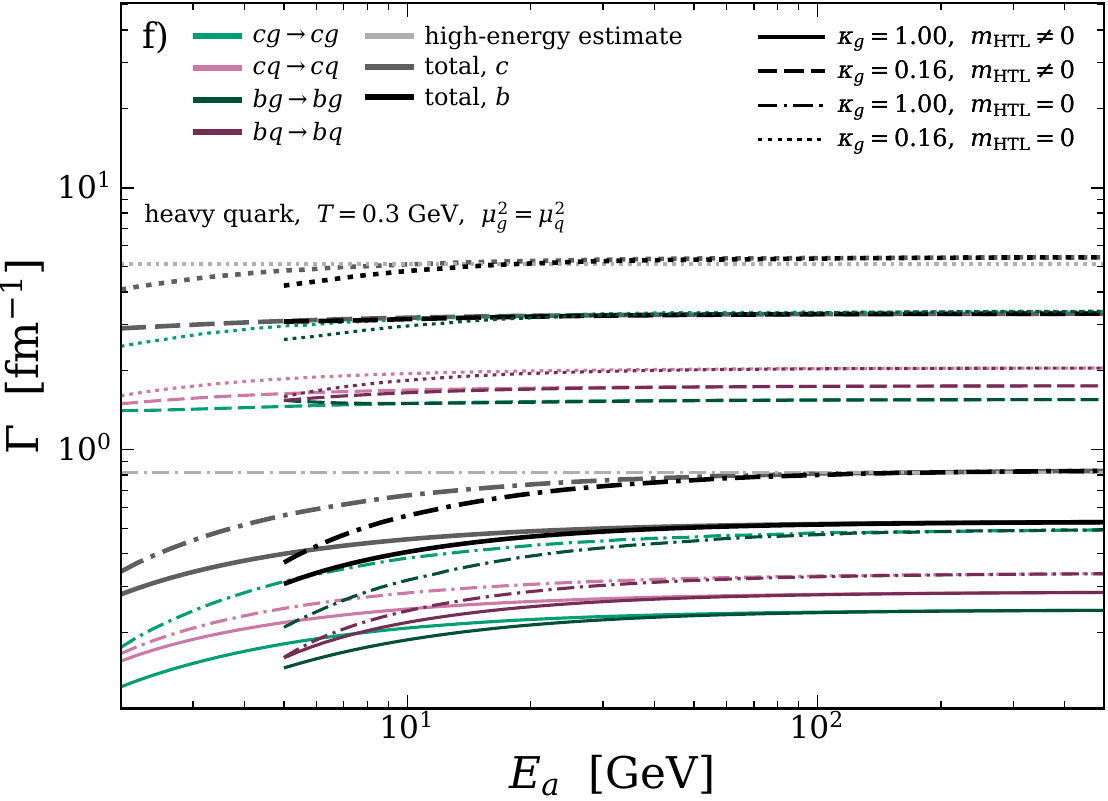}{f}
  \caption{\label{fig:rates} Elastic rates of a gluon (a,\,b), a light-quark (c,\,d) and a heavy-quark (e,\,f) jet
  parton, against the temperature $T$ at $E_a=50$~GeV (a,\,c,\,e) and against the jet-parton energy $E_a$ at
  $T=0.3$~GeV (b,\,d,\,f). Coloured lines are the partial rates $\Gamma^{ab\to cd}$ of the individual channels, black
  lines the total rate $\Gamma^a$, Eq.~(\ref{eq:Gamma_thinned}), with the final-state factors included. The grey line is the massless high-energy estimate
  $\Gamma^a\simeq42\,\zeta(3)\,C_a\,\alpha_s^2T^3/(\pi\mu_g^2)$~\cite{He:2015pra}, with $C_g=C_A$ and $C_q=C_F$. \cfgstyles}
\end{figure}

The partial and total rates are shown in Fig.~\ref{fig:rates}.
The total rate is dominated by the $t$-channel gluon exchange. The annihilation and
pair channels contribute less than 0.5\,\% at $E_a=50$~GeV, and their share decreases with $E_a$; the heavy-quark pair
channels are even smaller. At $T=0.3$~GeV and $E_a=50$~GeV, the total rate is 1.15~fm$^{-1}$ for a gluon and 0.51~fm$^{-1}$ for a light quark with
$\kappa_g=1.0$ and thermal masses, i.e., a mean free path of about 0.9 and 2~fm, and charm and bottom quarks scatter as
often as light quarks. Above $E_a\approx10$~GeV, the rate depends only weakly on the energy since the cross-section is dominated by the regulated pole and does not grow with $\hat s$. With the running
coupling, $\alpha_s^2T^3/\mu_g^2\propto\alpha_sT$, the rate grows with the temperature only as $T^{0.4}$--$T^{0.6}$. The
rate is inversely proportional to the regulator: $\kappa_g=0.16$ increases it by a factor close to 1/0.16. The thermal masses reduce it by a factor of about 1.55; with them, the rate is about two thirds of the massless
high-energy estimate, from 0.61 at $T=0.2$~GeV to 0.71 at $T=0.5$~GeV, while without them it agrees with the estimate
within a few per cent.

\subsubsection{Monte Carlo implementation}\label{sec:mc}
At every timestep, the number of trial scatterings is drawn from a Poisson distribution with the mean $\Gamma^a\,\dd t$,
which is the probability $\Gamma^a\,\dd t$ of one trial for a small step. Here $\dd t$ is the time step in the fluid
rest frame, $\dd t=\dd t_{\rm lab}\,u\cdot p_a/E_a$, with $u$ as the fluid four-velocity and $E_a$ as the lab-frame energy, and $\Gamma^a=\sum B^{cd}\,\Gamma_0^{ab\to cd}$ is the total rate on the bounds of Eq.~(\ref{eq:Bcd}). The specific process is sampled according to its relative rate:
\begin{equation}
    P(ab\to cd)\eq\frac{B^{cd}\,\Gamma_0^{ab\to cd}}{\Gamma^{a}}.
\end{equation}
In the light pair channels, the flavour of the pair is drawn next, in proportion to its share of the produced
flavours.
When the specific process $ab\to cd$ is accepted, the kinematic variables are sampled in this order: energy of a medium parton before scattering $E_b$, Mandelstam $\hat s$, and Mandelstam $\hat t$, all from the distributions of $\Gamma_0^{ab\to cd}$. Once the outgoing momenta are built (Sec.~\ref{sec:kinematics}), the collision is kept with probability
\begin{equation}
    P_{\rm keep}\eq\frac{\left[1\pm f_c\left(E_c, T\right)\right]\left[1\pm f_d\left(E_d, T\right)\right]}{B^{cd}}\;\le\;1 ,
    \label{eq:pkeep}
\end{equation}
with $E_c$ and $E_d$ in the fluid rest frame; a rejected collision leaves the partons unchanged. This thinning gives the retained collisions the rate of Eq.~(\ref{eq:Gamma_thinned}) and the distribution of Eq.~(\ref{eq:Gamma_general}) up to the approximation in the
sampling of $E_b$ described below.

The energy of the medium parton $E_b$ would be sampled from 
\begin{equation}
    P(E_b)\propto E_b\,f_b\left(E_b, T\right)\int_{\hat s_-}^{\hat s_+}\!\mathrm d\hat s\;v_{\rm rel}(\hat s,E_a,E_b)\,\sigmas.
\end{equation}
With Eqs.~(\ref{eq:sigmadef}) and (\ref{eq:moller}), and $\dd\hat s=\dd\hat s_{\rm red}$, this is
\begin{equation}
    P(E_b)\propto f_b\left(E_b, T\right)\int_{\hat s_-}^{\hat s_+}\!\frac{\dd\hat s}{\sqrt{\lambda(\hat s,m_a^2,m_b^2)}}
    \int_{\hat t_-}^{\hat t_+}\!\dd\hat t\;\bigl[\,\cdots\bigr] ,
    \label{eq:PEbexact}
\end{equation}
with the bracket of Eq.~(\ref{eq:sigmadef}).
The inner integral is known in closed form, but $\sqrt\lambda$ and the boundaries $\hat t_\pm$ of
Eq.~(\ref{eq:tbounds}) depend on $\hat s$ through square roots, so the $\hat s$ integral is not. It would have to be
computed numerically for every trial $E_b$ of the sampling in every collision, since $T$, $E_a$, and the masses
change from one collision to the next. In the massless limit, $\sqrt\lambda=\hat s_{\rm red}$ and
$[\hat t_-,\hat t_+]=[-\hat s_{\rm red},0]$, and Eq.~(\ref{eq:PEbexact}) reduces to $f_b\,J$ with the function $J$
defined below, whose $\hat s$ integral is known in closed form (Appendix~\ref{app:closedforms}). For this reason, the energy of the medium parton $E_b\in[m_b,E_{b,\max}]$ is sampled from the distribution
\begin{align}
  P(E_b)&\;\propto\; f_b\left(E_b, T\right)\,J\left(E_b,E_a\right),\\
  J\left(E_b,E_a\right)&\;\equiv\;\frac{1}{(\dcd)\,16\pi}
    \int_{\hat s_{{\rm red},-}}^{\hat s_{{\rm red},+}}\frac{\dd\hat s_{\rm red}}{\hat s_{\rm red}}
    \int_{-\hat s_{\rm red}}^{0}\!\dd\hat t\;\Msqreg(\hat s_{\rm red},\hat t) ,
  \label{eq:Jmassless}
\end{align}
by rejection, similarly to the $\Omega$ function in Ref.~\cite{Auvinen:2009qm}. The function $J$ is the massless limit of $2E_aE_b\int\dd\hat s\,v_{\rm rel}\,\hat\sigma$, i.e., of the
$\hat s$-integrated rate density of a jet parton $a$ on a medium parton of energy $E_b$. It depends on $E_a$ and $E_b$
only through its boundaries $\hat s_{{\rm red},\pm}=\hat s_\pm-m_a^2-m_b^2=2(E_aE_b\pm p_ap_b)$, which are the only places
where the masses of the external legs enter (for the heavy-quark pair channels, $\hat t$ runs over the pair window
instead; see Appendix~\ref{app:ggQQ}). For the processes with massless external legs, $\hat s_{{\rm red},-}$ is raised to
$\max(\mu_g^2,\mu_q^2)$, where they open. The upper limit $E_{b,\max}\approx20\,T$ leaves out less than $10^{-6}$ of the massless thermal weight $w_b$.

The Mandelstam variable $\hat s\in(\hat s_-,\hat s_+)$ is sampled from
\begin{equation}
    P(\hat s)\propto v_{\rm rel}(\hat s,E_a,E_b)\,\sigmas,
\end{equation}
and $\hat t$ from the integrand of Eq.~(\ref{eq:sigmadef}) within the boundaries $\hat t_\pm$ of
Eq.~(\ref{eq:tbounds}). For the processes with massless external legs, one of the two terms is selected with
probability proportional to its integral, and its second argument, $\hat t_t$ or $\hat t_u$ of Eq.~(\ref{eq:tu}), is sampled
from that term within $[-\hat s_{\rm red},0]$; the processes with heavy quarks sample $\hat t$ from $\Msqreg$, the pair
channels within their own window. Unlike in $J$, all masses enter here.
The matrix elements, cross-sections and $J$ functions behind these distributions are shown in
Appendix~\ref{app:distributions}.
\subsubsection{Kinematics}\label{sec:kinematics}
The collision is constructed in the local rest frame of the fluid, where the medium partons are distributed
isotropically, and the outgoing momenta are boosted back to the computational frame afterwards. Besides
$E_b$, $\hat s$, and $\hat t$, a $2\to2$ collision on a thermal parton needs two azimuths, $\phi_{12}$ and $\psi$.
Since $\Msqreg$ depends only on $\hat s$ and $\hat t$, both are uniform in $(0,2\pi)$.

In the frame where $\vec p_a$ points along the $z$ axis, $\hat s$ fixes the angle $\theta_{12}$ between the
incoming partons, and $\phi_{12}$ is the azimuth of $\vec p_b$ about $\vec p_a$,
\begin{equation}
  \cos\theta_{12}\eq\frac{m_a^2+m_b^2+2E_aE_b-\hat s}{2p_ap_b} ,\qquad
  \vec p_b\eq p_b\left(\sin\theta_{12}\cos\phi_{12},\,\sin\theta_{12}\sin\phi_{12},\,\cos\theta_{12}\right) .
  \label{eq:pb}
\end{equation}
Both partons are then boosted to their centre-of-mass frame, with velocity
$\vec\beta=(\vec p_a+\vec p_b)/(E_a+E_b)$. There, $\hat t$ fixes the angle $\theta^\ast$ between
$\vec p_c^{\,\ast}$ and $\vec p_a^{\,\ast}$ by inverting Eq.~(\ref{eq:tbounds}),
\begin{equation}
  \cos\theta^\ast\eq\frac{\hat t-m_a^2-m_c^2+2E_a^\ast E_c^\ast}{2p_a^\ast p_c^\ast} ,
  \label{eq:thetastar}
\end{equation}
and $\psi$ is the azimuth of $\vec p_c^{\,\ast}$ about $\vec p_a^{\,\ast}$, measured from the plane spanned by
$\vec p_a$ and $\vec p_b$,
\begin{equation}
  \vec p_c^{\,\ast}\eq p_c^\ast\left(\sin\theta^\ast\cos\psi\,\hat e_1+\sin\theta^\ast\sin\psi\,\hat e_2
  +\cos\theta^\ast\,\hat p_a^{\,\ast}\right) ,\qquad \vec p_d^{\,\ast}\eq-\vec p_c^{\,\ast} ,
  \label{eq:pcstar}
\end{equation}
where $\hat e_1$ lies in that plane, perpendicular to $\hat p_a^{\,\ast}$, and
$\hat e_2=\hat p_a^{\,\ast}\times\hat e_1$. The outgoing momenta are boosted back by $\vec\beta$, rotated to the
direction of $\vec p_a$, and boosted with the fluid velocity to the computational frame.

The two azimuths play different roles. A change of $\phi_{12}$ rotates the whole collision rigidly about $\vec p_a$
and leaves $E_c$ unchanged. At fixed $\hat s$ and $\hat t$, $\psi$ moves $E_c$ between its minimum at $\psi=0$ and
its maximum at $\psi=\pi$, so it must be sampled for the energy loss to be correct.

For identical outgoing partons ($\delta_{cd}=1$), the labels of $c$ and $d$ are exchanged when $E_d>E_c$,
so that the jet parton always continues as the harder one.
\subsection{Recoils and medium response}\label{sec:recoils}
The struck medium parton $d$ is freed from the medium only if its energy in the fluid rest frame exceeds a
threshold $E_{\rm rec}(T)$, defined as a percentile $P_{\rm rec}$ of its thermal energy distribution,
Eq.~(\ref{eq:wb}),
\begin{equation}
  \int_{m_d}^{E_{\rm rec}}\!\dd E\;w_d(E,T)\eq P_{\rm rec} ,
  \label{eq:Erec}
\end{equation}
where $m_d$ is the thermal mass of the medium parton. Since $m_d/T$ depends on $T$ only through $\alpha_s$, the
threshold is nearly proportional to the temperature. The default $P_{\rm rec}=0.97$ corresponds to
$E_{\rm rec}\approx7.3\,T$ for quarks and $E_{\rm rec}\approx7.5$--$7.9\,T$ for gluons, and $P_{\rm rec}=0.9$, the
other value used in Sec.~\ref{sec:results}, to $E_{\rm rec}\approx5.7$--$5.8\,T$ and $5.9$--$6.3\,T$, between
$T=0.41$~GeV and $T_c=0.163$~GeV of the fluid (Sec.~\ref{sec:medium}). The fusion and annihilation
channels $gg\to q\bar q$, $q\bar q\to gg$, $q_i\bar q_i\to q_j\bar q_j$, $gg\to Q\bar Q$, and $q_i\bar q_i\to Q\bar Q$
always free the recoil, since otherwise the colour line they break would have no partner. Below the threshold, the
parton $d$ stays part of the medium, and the four-momentum $p_a-p_c$ lost by the jet parton is given to the medium (see the end of this section for the
setup used in Sec.~\ref{sec:hic}).

A freed parton becomes a part of the jet and scatters further from the next time step onwards. During the collision, it
carries the thermal mass of the medium partons, Eqs.~(\ref{eq:mqth}) and~(\ref{eq:mgth}), while a free hard parton carries the asymptotic mass, Eqs.~(\ref{eq:mqasym})
and~(\ref{eq:mgasym}). The collision is therefore rebuilt with the same $E_b$, $\hat s$, $\hat t$, $\phi_{12}$, and
$\psi$ on the new mass of $d$.

\begin{figure}
  \centering
  \includegraphics[width=0.95\linewidth]{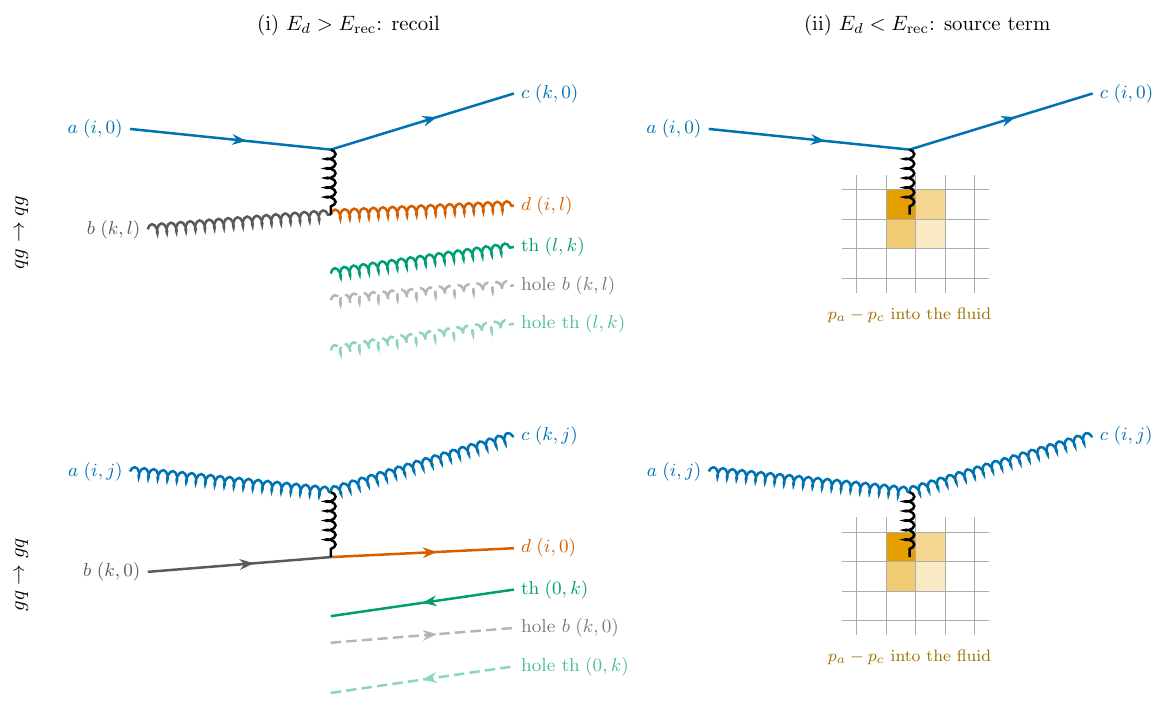}
  \caption{\label{fig:recoil}Bookkeeping of an elastic scattering of a quark jet off a thermal gluon, $qg\to qg$
  (top), and of a gluon jet off a thermal quark, $gq\to gq$ (bottom), drawn as the dominant $t$-channel gluon
  exchange. (i)~The struck parton is freed, $E_d>E_{\rm rec}$: $c$, $d$ and the thermal neutraliser th join the jet
  partons, while $b$ and th are booked as holes (dashed). In $gq\to gq$ the neutraliser is an antiquark.
  (ii)~Below the threshold, $E_d<E_{\rm rec}$, the four-momentum $p_a-p_c$ is deposited in the fluid cells around
  the scattering point, shared among them with trilinear weights (shading), and $c$ keeps the colours of $a$. The
  colour tags (col,\,acol) are those of the large-$N_c$ colour flow.}
\end{figure}

The medium parton $b$ removed from the plasma leaves an open colour line. It is closed by a thermal
neutraliser, a gluon if $b$ is a gluon, and a thermal antiquark (quark) of a randomly drawn light flavour if $b$
is a quark (antiquark), with an energy drawn from $w_b(E,T)$ of Eq.~(\ref{eq:wb}) on the thermal mass and an isotropic direction in the
fluid rest frame. Both $b$ and the neutraliser are booked as holes, with momenta $p_b$ and $p_{\rm th}$. The hole partons are hadronised separately, and hole hadrons are subtracted from the final state when jet
observables are computed, similarly to Refs.~\cite{He:2015pra,KunnawalkamElayavalli:2017hxo,Milhano:2017nzm}. The four-momentum is then conserved exactly,
\begin{equation}
  p_c+p_d+p_{\rm th}-p_b-p_{\rm th}\eq p_a .
  \label{eq:recoilbalance}
\end{equation}
Figure~\ref{fig:recoil} shows this bookkeeping, with the colour tags of the partons for a quark jet scattering off
a thermal gluon and a gluon jet scattering off a thermal quark, together with the case of a struck parton below
the threshold.
The results of Sec.~\ref{sec:hic} use an averaged initial state and a single hydrodynamic simulation for all jets,
without the jets as a source. In that setup there is no medium response: when $E_d<E_{\rm rec}$, the four-momentum
$p_a-p_c$ deposited in the fluid does not affect the medium and is lost from the final state. The implementation also
allows an event-by-event hydrodynamic background with medium response. In that case, the deposited four-momentum
enters the fluid as an energy-momentum source term, and the holes and thermal neutralisers, as well as partons that
have lost most of their energy, can be dissolved into the medium in the same way. The requirement of colour-closed
events is then dropped, and the partons are reconnected before hadronisation. This is computationally demanding,
since a hydrodynamic simulation is orders of magnitude more expensive than the jet simulation, and the medium response
in this model will be addressed in a future study.


\subsection{Vacuum-like parton shower}\label{sec:shower}
The hard partons are generated with PYTHIA~8.3~\cite{Bierlich:2022pfr} as LO QCD $2\to2$ scatterings, with the
free-proton PDF of the Monash tune, NNPDF2.3 QCD+QED LO~\cite{Ball:2013hta,Skands:2014pea}, multiplied by the
per-nucleon EPS09 LO nuclear modification~\cite{Eskola:2009uj}, and with initial-state radiation; PYTHIA's final-state
shower, multiparton interactions and hadronisation are switched off. The outgoing partons of the hard process, the
initial-state emissions and the beam remnants, with their colour connections, start their final-state shower from the
scale at which PYTHIA produced them, and the hard scattering is placed at the transverse position of a minijet of the
MC-EKRT events that also define the medium (Sec.~\ref{sec:medium}). The final-state shower follows the
transverse-momentum-ordered dipole-end shower of PYTHIA~8~\cite{Sjostrand:2004ef,Bierlich:2022pfr}: the splittings
$q\to qg$, $g\to gg$ and $g\to q\bar q$ are drawn from the DGLAP kernels with a one-loop $\alpha_s(k_{\rm T}^2)$,
$\alpha_s(m_Z)=0.1365$, the colour partner of the emitter takes the recoil, and the evolution ends at
$k_{\rm T,min}=0.5$~GeV. Unlike in PYTHIA~8, the shower is evolved in space-time. Each splitting $a\to bc$, with the
momentum fraction $z$ and the transverse momentum $k_{\rm T}$, forms after the time
\begin{equation}
  \tau_f\eq\frac{2z(1-z)E_a}{k_{\rm T}^2}
  \label{eq:tauf}
\end{equation}
in the laboratory frame, and the splittings are carried out in the order of their formation times, with the $k_{\rm T}$ ordering kept within each dipole. Between splittings, the partons propagate along straight lines and scatter elastically in the medium (Sec.~\ref{sec:mc}), so that a parton can scatter before its shower has ended; a
scattering changes the kinematics of the dipoles to which the parton belongs, and their pending splittings are kept, re-accepted with the ratio of the splitting weights, or drawn again below their scale. Where $T>T_c$, the legs of a splitting carry their in-medium masses (Sec.~\ref{sec:masses}), which shorten $\tau_f$ and suppress the emission, and
once a parton has left the medium its remaining splittings are carried out with the vacuum kinematics of PYTHIA~8. These medium modifications of the vacuum-like shower, and the shower algorithm in detail, will be presented in a separate upcoming publication. For the results presented here, the main feature is the elastic scattering of all formed jet partons, modelled in parallel.

\subsection{Medium background}\label{sec:medium}
The medium is simulated with the chain MC-EKRT $\to$ K\o{}MP\o{}ST $\to$ vHLLE, whose full description we defer to a separate publication. The initial state is built from the minijets of the Monte Carlo EKRT event generator MC-EKRT~\cite{Kuha:2024kmq}, based on the EKRT model of saturated minijet production~\cite{Eskola:1999fc,Niemi:2015qia} with EPS09 nuclear PDFs: the minijets stream freely to $\tau_{\rm fs}=0.2$~fm, are smeared with Gaussians in the transverse plane and in space-time rapidity into an
energy-momentum tensor, and this tensor is averaged over 500 events to obtain a smooth background. It is evolved to $\tau_0=1$~fm with the kinetic-theory pre-equilibrium propagator K\o{}MP\o{}ST~\cite{Kurkela:2018wud,Kurkela:2018vqr}, and from $\tau_0$ on with the 3+1D viscous hydrodynamic code vHLLE~\cite{Karpenko:2013wva}, which solves
\begin{equation}
  \partial_{;\nu}T^{\mu\nu}\eq0,\qquad
  T^{\mu\nu}\eq(\varepsilon+p+\Pi)\,u^\mu u^\nu-(p+\Pi)\,g^{\mu\nu}+\pi^{\mu\nu},
  \label{eq:hydro}
\end{equation}
with relaxation equations of the Israel-Stewart type for the bulk pressure $\Pi$ and the shear-stress tensor $\pi^{\mu\nu}$~\cite{Israel:1979wp,Denicol:2012cn}. The equation of state is the $n_f=2+1+1$ lattice-QCD equation of state of the Wuppertal-Budapest collaboration~\cite{Borsanyi:2016ksw}. The specific shear viscosity is piecewise linear in temperature, with a minimum $\eta/s=0.12$ at $T=0.2$~GeV, and the specific bulk viscosity is the asymmetric Lorentzian of Ref.~\cite{Hirvonen:2022xfv} with the parameters of the Bayesian analysis of Ref.~\cite{Auvinen:2026haf}. The temperature $T$ and the flow velocity $u^\mu$ of Eq.~(\ref{eq:hydro}) are the local medium properties used in the elastic scatterings (Sec.~\ref{sec:mc}). The fluid freezes out at the energy density $\varepsilon_{\rm crit}=0.515$~GeV/fm$^3$, which corresponds to $T=0.163$~GeV, and the same temperature is the critical temperature $T_c$ of the jet-medium interaction. A jet parton interacts with the medium only where $T>T_c$, and $T_c$ enters the running coupling of Eq.~(\ref{eq:alphas}).
Reference~\cite{Karpenko:2024fgg} fitted Eq.~(\ref{eq:alphas}) with $T_c=0.15$~GeV, which the static medium of Sec.~\ref{sec:brick} keeps; with $T_c=0.163$~GeV, $\alpha_s$ is about 5\,\% larger at a given $T$. The hottest cell of the averaged initial state has $T=0.41$~GeV. Before $\tau_0$, the jet partons evolve as in vacuum. The soft hadrons of this background, particlised at $\varepsilon_{\rm crit}$ and rescattered in SMASH~\cite{SMASH:2016zqf}, reproduce the charged-particle pseudorapidity density and the identified-hadron spectra measured by ALICE in 0--5\,\% Pb+Pb collisions, which is demonstrated in Appendix~\ref{app:soft}.

\section{Results}\label{sec:results}
\subsection{Parton in a static medium}\label{sec:brick}
We start from a simplified case of a static medium, which allows us to see the hierarchy of the medium effects more clearly. A single jet parton with initial energy $E_a$ is propagated along the $z$ axis through a static, uniform medium at $T=0.3$~GeV, without collective flow, in time steps $\dd\tau=0.01$~fm up to $\tau=5$~fm, with elastic scatterings only. Recoils are switched off, so the gluon fusion and annihilation channels are closed. A parton whose energy falls below the 80th percentile of the thermal distribution, Eq.~(\ref{eq:Erec}) with $P=0.8$, is no longer evolved and enters the
averages with its last momentum. At $T=0.3$~GeV, this threshold is $E\approx4.7\,T$ for a quark and $5.0\,T$ for a gluon with the thermal masses on, and $4.4\,T$ and $4.0\,T$ for massless medium partons. The parton is not dissolved in the medium: its energy is not deposited and stays in the averages. Each curve is an average over $10^5$ partons. The
transverse momentum $\Delta k_{\rm T}$ is taken with respect to the initial direction, and the energy loss is $\Delta E=E_a-E$.

The two regulator settings bracket the usual choices. $\kappa_g=1.0$, i.e., $\mu_g=m_D$, is the conventional Debye screening of the exchanged gluon. It goes back to the leading-logarithmic estimate of Bjorken~\cite{Bjorken:1982tu}, who cut off the $t$-channel integral at the Debye scale. Screening at the Debye scale has since been the common choice in Born-level transport, e.g., in BAMPS~\cite{Xu:2004mz}. Its prefactor, however, is not fixed from first principles~\cite{Gossiaux:2008jv,Uphoff:2011ad}: at leading order, $1/(\hat t-m_D^2)$ is exact only for static exchange, such as for a heavy quark at rest~\cite{Moore:2004tg} or a static scattering center~\cite{Gyulassy:1993hr}, whereas for a fast parton, the dynamically screened magnetic exchange makes the effective regulator smaller. $\kappa_g=1.0$ is close in spirit to the cut-off $|\hat t|\geq\mu_D^2$ of LBT~\cite{He:2015pra}, which uses the same $\mu_D^2=m_D^2$ and yields the same total elastic rate, $\propto 1/m_D^2$. For the energy loss and $\hat q$, however, the transfer is weighted by $|\hat t|$, and the integral becomes logarithmic: for $s^*\gg\mu^2$, $\int_0^{s^*}\dd|\hat t|\,|\hat t|/(|\hat t|+\mu^2)^2\simeq\ln(s^*/\mu^2)-1$, whereas a sharp cut-off at $\Lambda^2$ gives $\ln(s^*/\Lambda^2)$. The regulated propagator therefore acts like a sharp cut-off at $\Lambda^2=e\,\mu^2$~\cite{Gossiaux:2008jv}, with $e$ being Euler's number, so that $\kappa_g=1.0$ screens more strongly than the LBT cut-off, which corresponds to $\kappa_g=1/e\approx0.37$.
The same cut-off follows from the HTL-resummed exchange at leading logarithm. For a fast parton, the distribution of the transverse momentum transfer is $\propto m_D^2/[q_\perp^2(q_\perp^2+m_D^2)]$~\cite{Aurenche:2002pd}, and its $q_\perp^2$ moment up to $Q^2$ is $m_D^2\ln(1+Q^2/m_D^2)\simeq m_D^2\ln(Q^2/m_D^2)$, that of a sharp cut-off at $m_D$, without the $-1$ of the screened Born propagator. For $\hat q$, $\kappa_g=1.0$ therefore also screens more strongly than the HTL result, whose logarithm $\kappa_g=1/e$ reproduces. At $T=0.3$~GeV, where Eq.~(\ref{eq:alphas}) gives $m_D\approx3T$, $\kappa_g=1.0$ also coincides with the regulator $\mu_D=3T$ of the
propagator $1/(|\hat t|+\mu_D^2)^2$ in JEWEL~\cite{Zapp:2008gi,Zapp:2013vla}.
$\kappa_g=0.16$ is the value used in SUBA-jet~\cite{Karpenko:2024fgg}; it follows Ref.~\cite{Gossiaux:2008jv}, where the regulator of a Born cross-section was fixed by requiring that it reproduces the energy loss of the HTL-resummed calculation with hard matching, which gives $\kappa=1/(2e)\approx0.18$ in QED and $\kappa\simeq0.15$--0.2 in QCD.

The transport coefficient is computed as the rate of transverse momentum transfer,
\begin{equation}
  \hat q\eq\frac{1}{\Delta\tau}\Big\langle\sum_i q_{{\rm T},i}^2\Big\rangle ,
  \label{eq:qhat}
\end{equation}
where $q_{{\rm T},i}$ is the momentum transfer of the $i$th scattering in the time $\Delta\tau$, transverse to the direction of the parton before it. The parton is returned to its initial momentum and flavour before every time step, so that $\hat q$ is that of a parton of exactly $E_a$. Since the scatterings are sampled per unit time, $\hat q$
is the broadening per unit time. Per unit path length, it is $\hat q/v_a$, which differs only for heavy quarks of low energy, by 3\,\% or less for charm above 10~GeV and bottom above 20~GeV. For a massless parton with $E_a\gg T$, the small-angle $t$-channel exchange with the regulated propagator $1/(\hat t-\mu_g^2)^2$ and $q_{\rm T}^2=\hat t\hat u/\hat s$, integrated over $-\hat s<\hat t<0$, gives the analogue of
Eq.~(13) of Ref.~\cite{He:2015pra},
\begin{equation}
\begin{aligned}
  \hat q_a&\;\simeq\;C_a\,\frac{42\,\zeta(3)}{\pi}\,\alpha_s^2T^3\left[\left(1+\frac{2\mu_g^2}{s^*}\right)
  \ln\!\left(1+\frac{s^*}{\mu_g^2}\right)-2\right],\\
  s^*&\eq4\cdot2^{1/7}\,e^{\,1-\gamma_E+\zeta'(3)/\zeta(3)}\,E_aT\;\approx\;5.72\,E_aT,
\end{aligned}
\label{eq:qhat_estimate}
\end{equation}
with $C_g=C_A$, $C_q=C_F$, and $\ln s^*=\langle\ln\hat s\rangle$ averaged over the rate.

\begin{figure}
  \centering
  \figpanel[0.48]{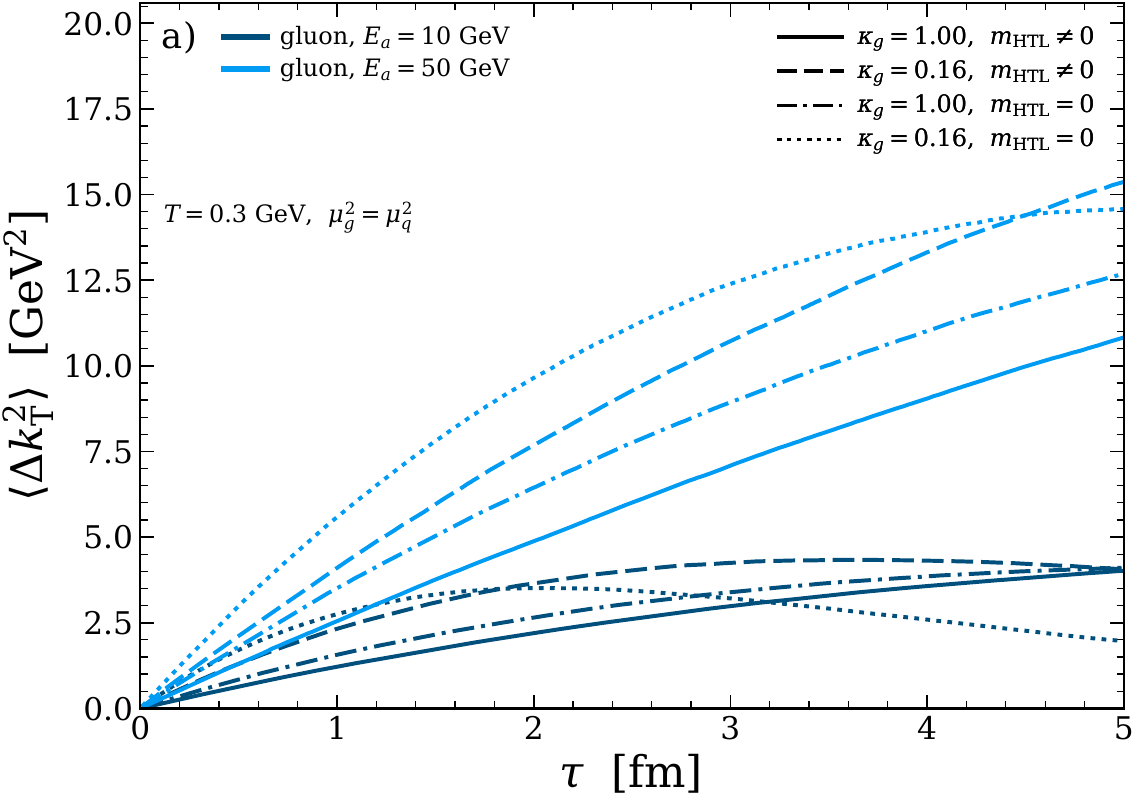}{a}\hfill
  \figpanel[0.48]{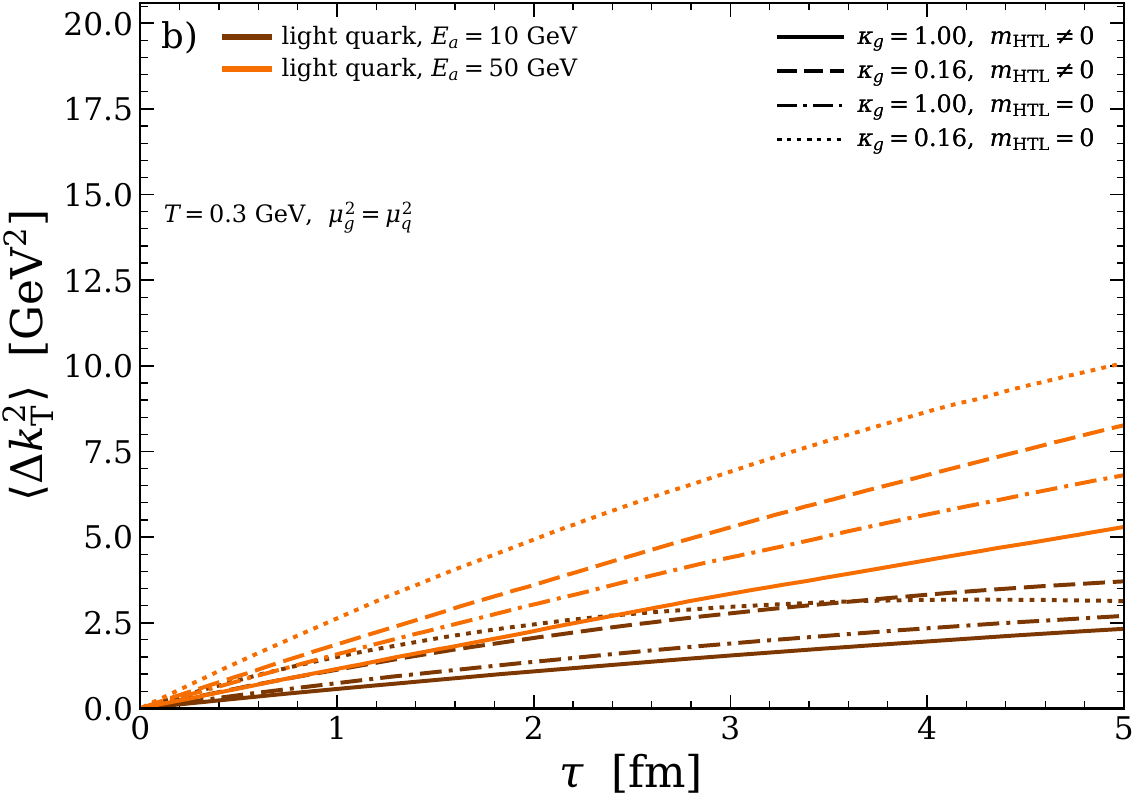}{b}\\[6pt]
  \figpanel[0.48]{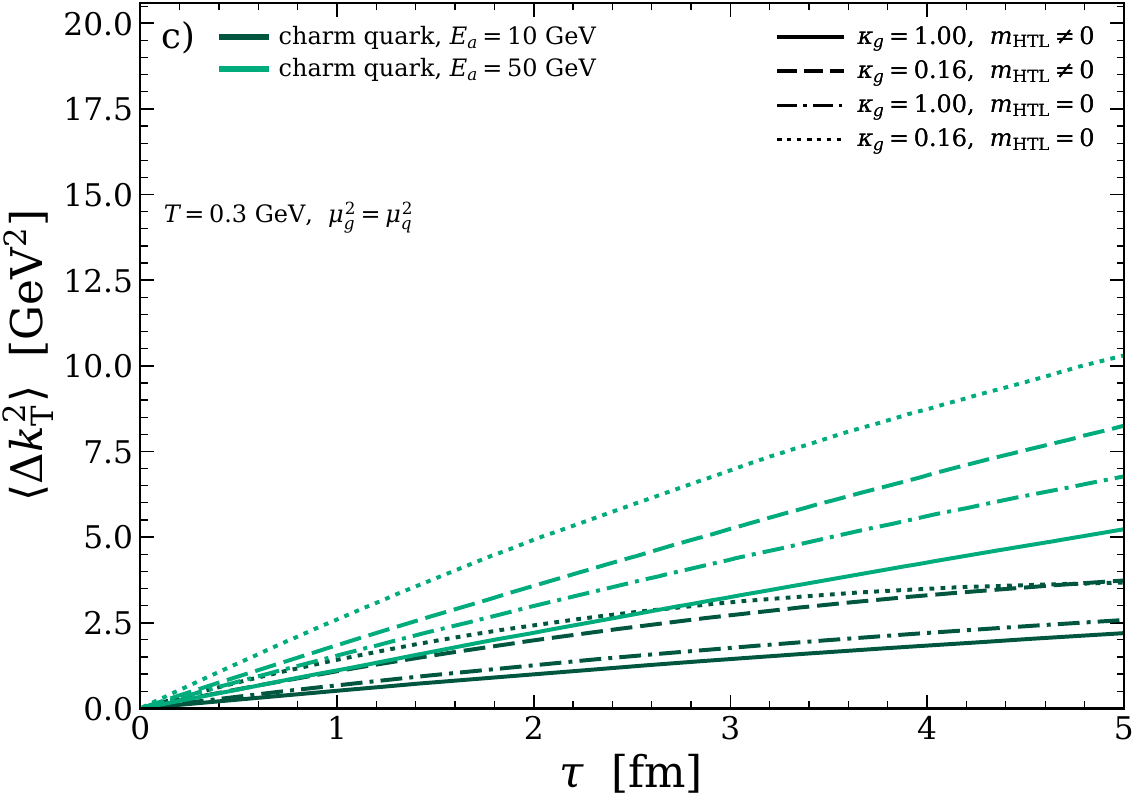}{c}\hfill
  \figpanel[0.48]{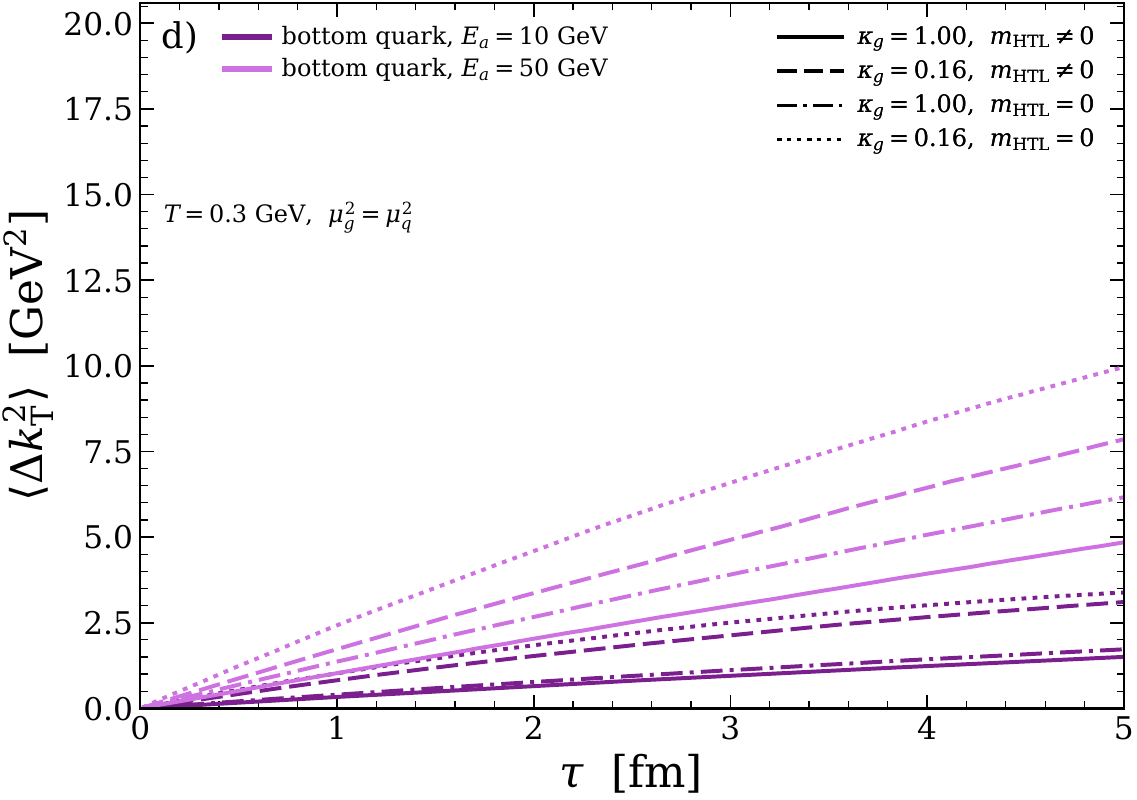}{d}
  \caption{\label{fig:brick_kt}Mean transverse momentum squared $\langle\Delta k_{\rm T}^2\rangle$ acquired with respect to
  the initial direction against the time $\tau$ in a static medium at $T=0.3$~GeV, for a gluon (a), light-quark (b), charm-quark (c) and bottom-quark (d) jet
  parton with initial energy $E_a=10$~GeV (dark) and 50~GeV (light). \cfgstyles}
\end{figure}

\paragraph{Transverse momentum broadening.}
Figure~\ref{fig:brick_kt} shows the mean squared transverse momentum $\langle\Delta k_{\rm T}^2\rangle$ acquired with respect to the initial direction of the parton. For a parton that keeps its energy and receives independent, small kicks, $\langle\Delta k_{\rm T}^2\rangle=\hat q\,\tau$ grows linearly in time, and the mean squared momentum transfer per unit time, not the mean momentum transfer, is the quantity that defines $\hat q$. The initial slopes of the curves agree with the $\hat q$ of Fig.~\ref{fig:qhat} within 10\,\%. They are slightly lower since $\Delta k_{\rm T}$ is taken with respect to the initial direction and the parton already loses some energy, whereas Eq.~(\ref{eq:qhat}) restores the energy at every step.

\begin{figure}
  \centering
  \figpanel[0.48]{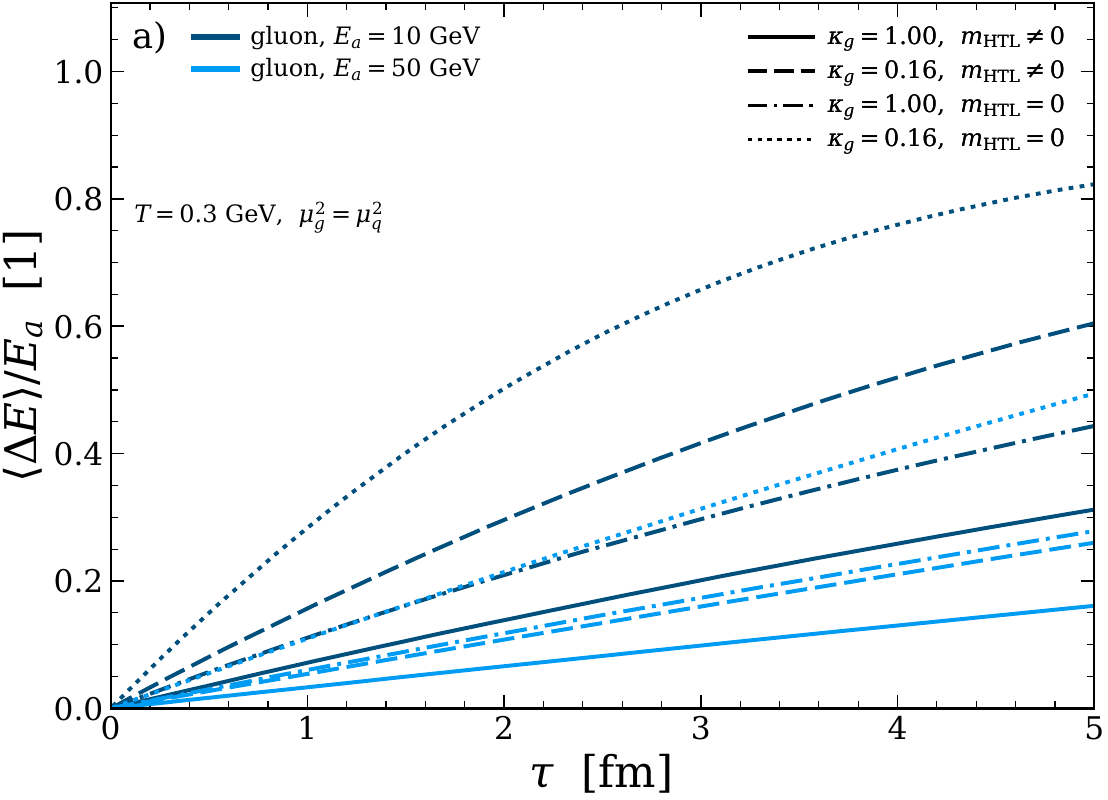}{a}\hfill
  \figpanel[0.48]{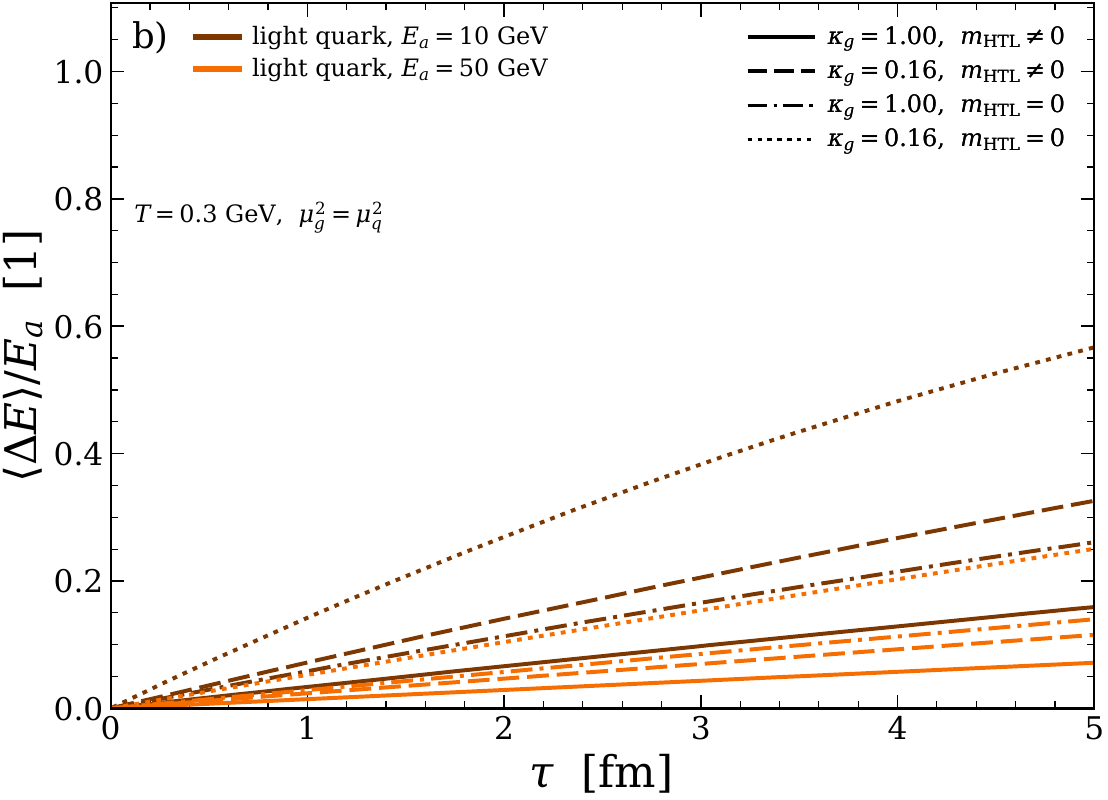}{b}\\[6pt]
  \figpanel[0.48]{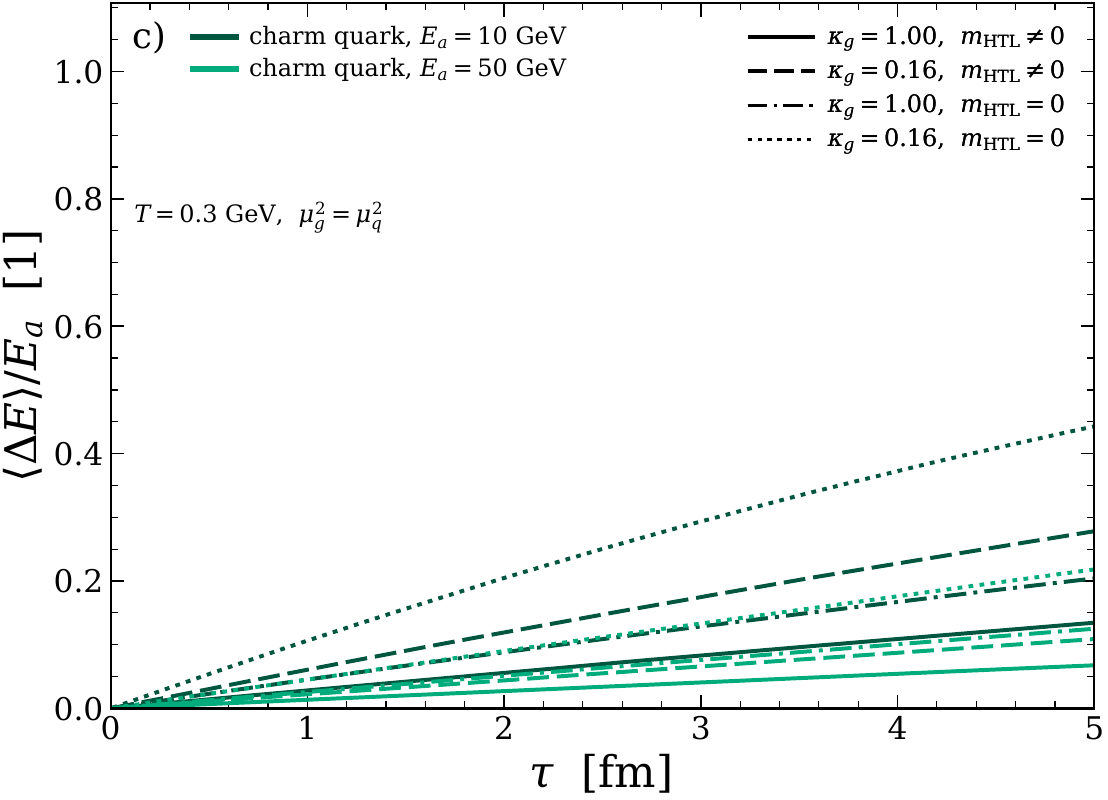}{c}\hfill
  \figpanel[0.48]{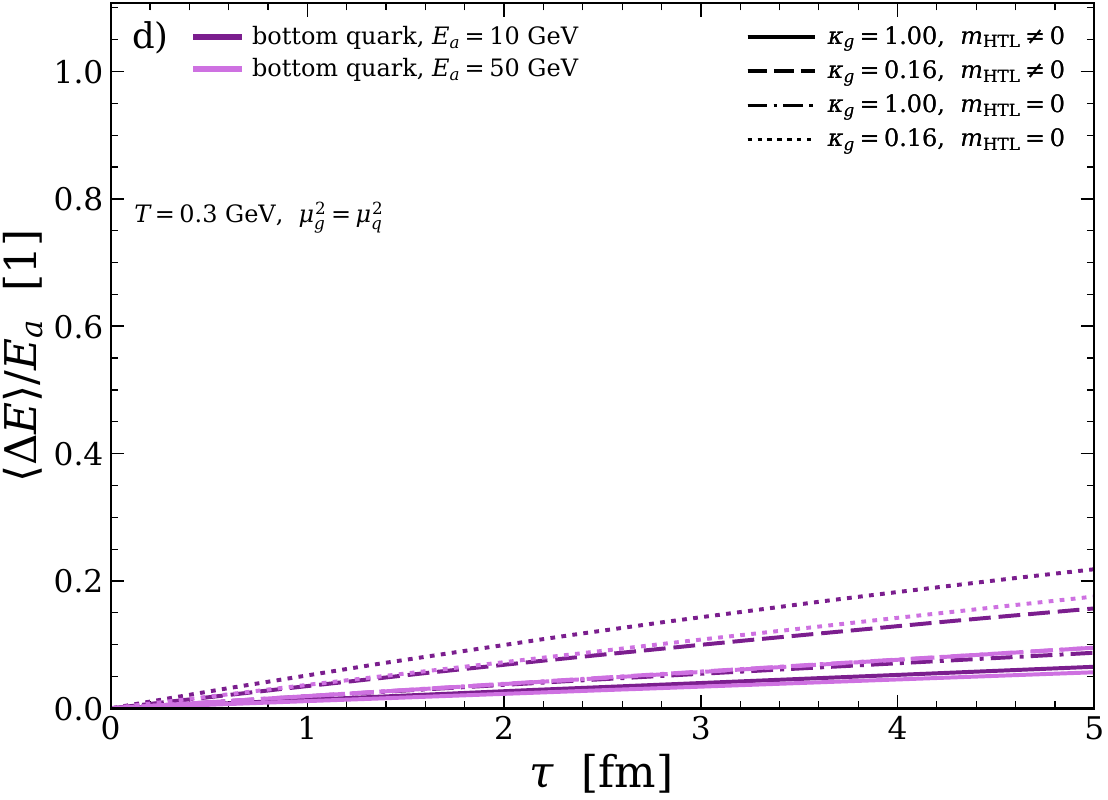}{d}
  \caption{\label{fig:brick_eloss}Mean fractional energy loss $\langle\Delta E\rangle/E_a$ against the time $\tau$
  in a static medium at $T=0.3$~GeV, for a gluon (a), light-quark (b), charm-quark (c) and bottom-quark (d) jet
  parton with initial energy $E_a=10$~GeV (dark) and 50~GeV (light). \cfgstyles}
\end{figure}

The growth stays close to linear as long as the parton keeps most of its energy, which is the case for quarks at 50~GeV. In some scenarios, it slows down at later times as the parton loses energy, since $\hat q$ decreases with the energy according to Eq.~(\ref{eq:qhat_estimate}). For a 10~GeV gluon with the $\kappa_g=0.16$ regulator, $\langle\Delta k_{\rm T}^2\rangle$ saturates with the thermal masses for medium partons, and for massless medium partons, it reaches a maximum around $\tau=2$~fm and then decreases. Such a parton loses most of its energy within 5~fm, as can be seen in the next plot (Fig.~\ref{fig:brick_eloss}): the picture of transverse kicks to a fast parton breaks down, the motion turns into a Brownian one, the direction of the parton is randomised, and its transverse momentum is bounded by its total momentum, which approaches the thermal scale.

The configurations are ordered according to the total elastic rates (Fig.~\ref{fig:rates}), but the differences are much smaller than in the rates. Lowering the regulator to $\kappa_g=0.16$ increases the rate by about six-fold, close to the $1/\mu_g^2$ of the high-energy estimate, but the broadening increases by less than a factor of 2 because the additional scatterings transfer little momentum. Switching the thermal masses off increases the rate by roughly 60\,\% and the broadening by 20--40\,\%. The gluon broadens about twice as fast as a light quark, in line with the Casimir factors $C_A/C_F=9/4$. The charm quark broadening is close to that of a light quark (within 10\,\%), as is the bottom quark at 50~GeV, whereas at 10~GeV its broadening is markedly smaller due to mass effects.

\begin{figure}
  \centering
  \figpanel[0.48]{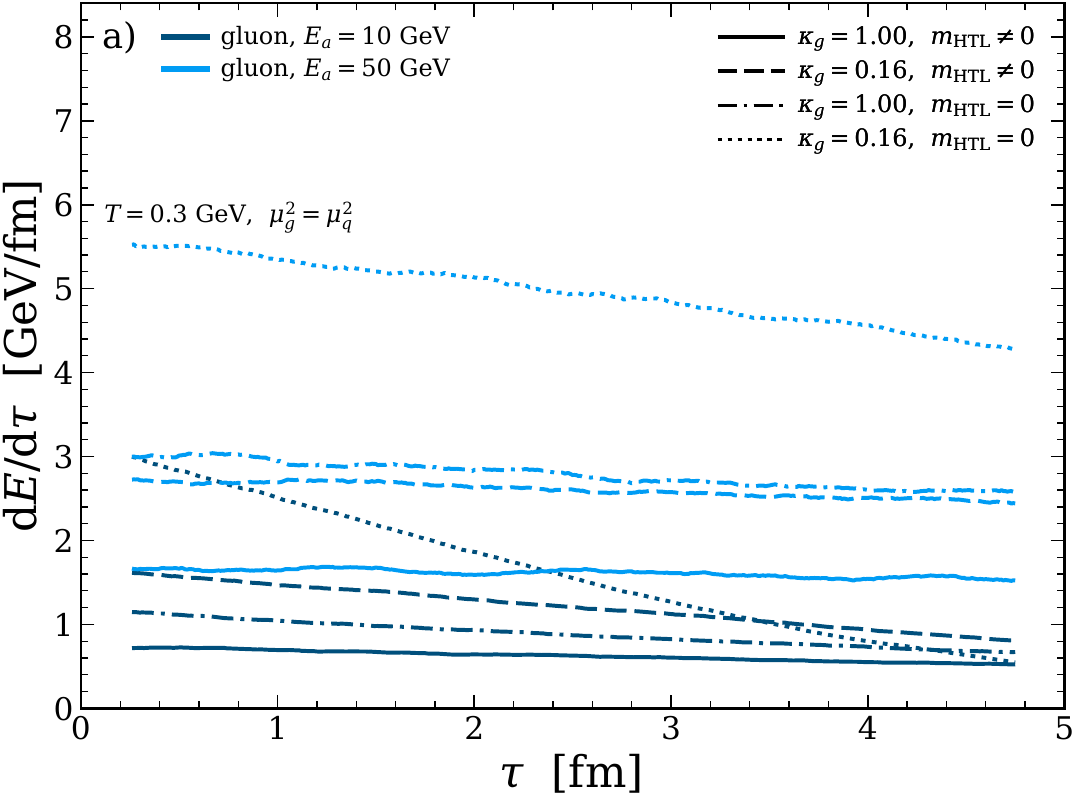}{a}\hfill
  \figpanel[0.48]{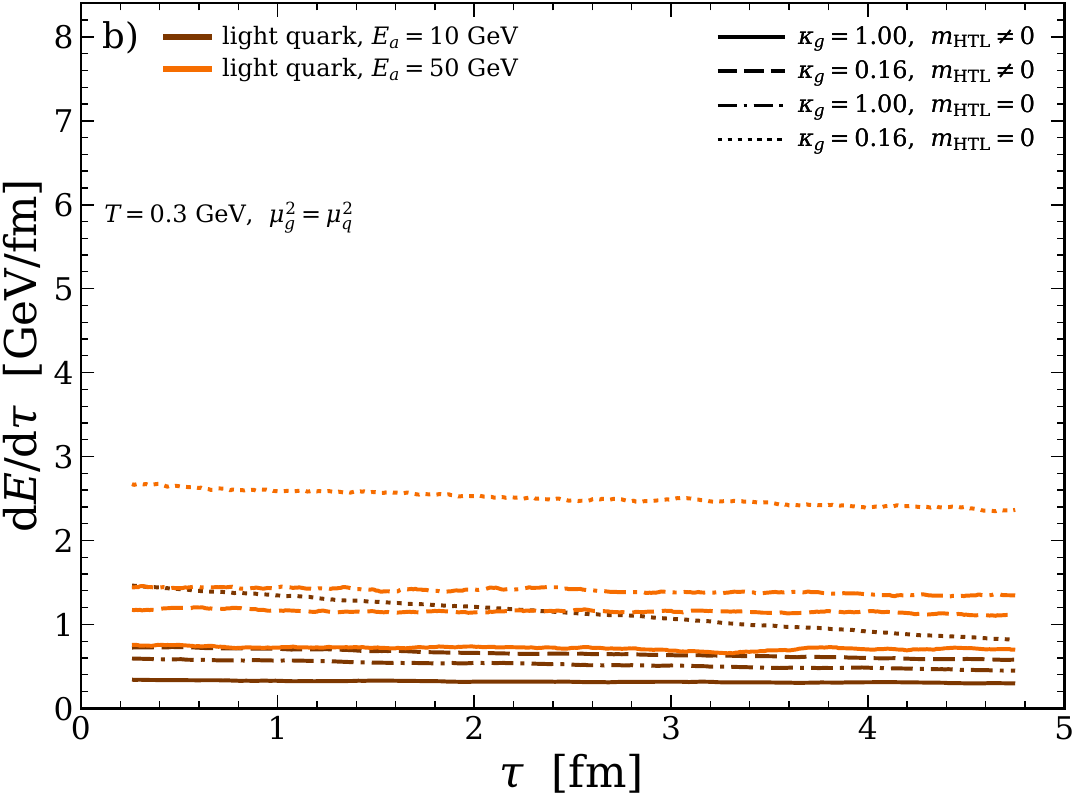}{b}\\[6pt]
  \figpanel[0.48]{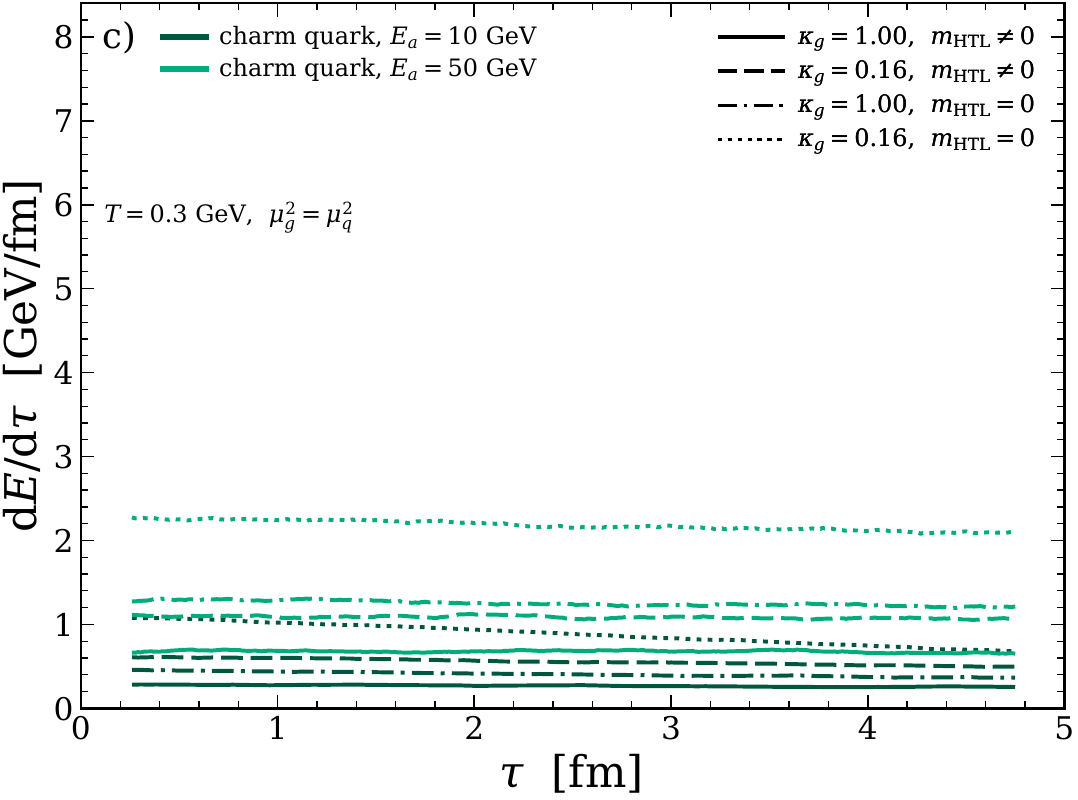}{c}\hfill
  \figpanel[0.48]{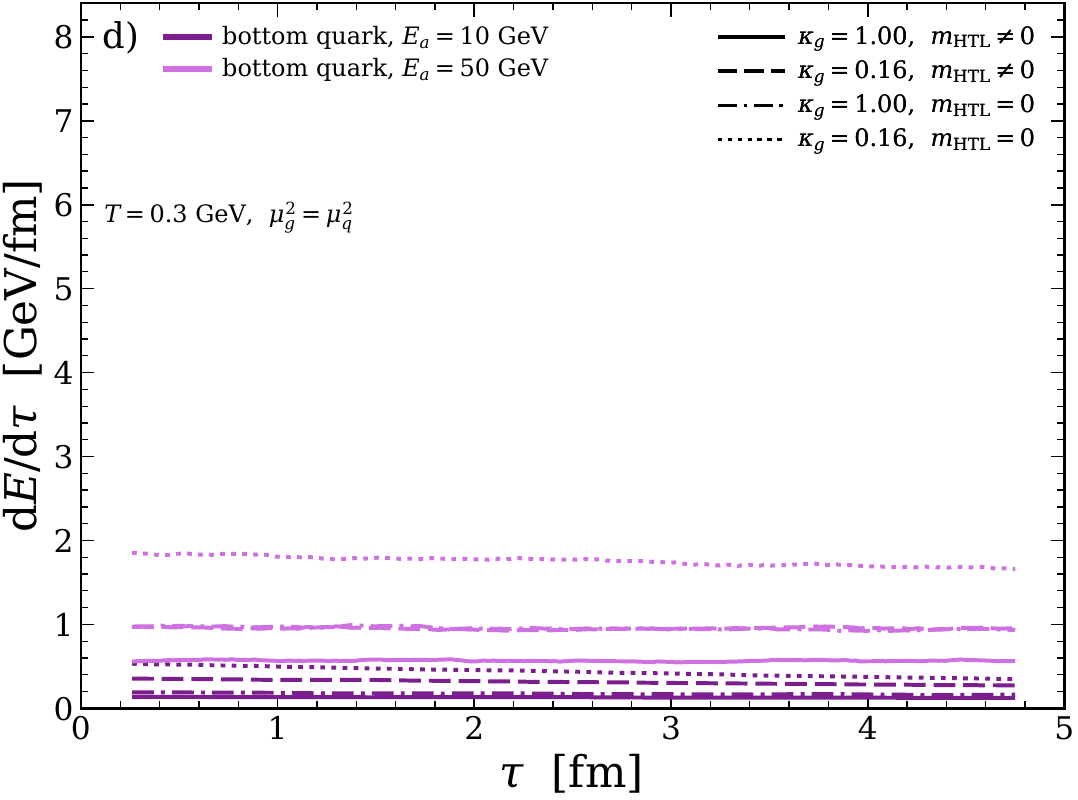}{d}
  \caption{\label{fig:brick_dedtau}Mean energy loss per unit time, $\dd E/\dd\tau$, against the time $\tau$
  in a static medium at $T=0.3$~GeV, for a gluon (a), light-quark (b), charm-quark (c) and bottom-quark (d) jet
  parton with initial energy $E_a=10$~GeV (dark) and 50~GeV (light). It is the central difference of the mean energy $\langle E\rangle(\tau)$ over $\pm0.25$~fm,
  and therefore starts at $\tau=0.25$~fm. \cfgstyles}
\end{figure}

\paragraph{Energy loss.}
The mean fractional energy loss is shown in Fig.~\ref{fig:brick_eloss}, and the energy loss per unit time is shown in Fig.~\ref{fig:brick_dedtau}. They demonstrate the principal parameter dependencies of the collisional energy loss:
\begin{itemize}
\item The regulator affects the energy loss in a qualitatively similar way to the momentum broadening. The smaller $\kappa_g=0.16$ enables many additional scatterings with small momentum transfer, and the energy loss becomes about two times larger than with $\kappa_g=1.0$ at $E_a=10$~GeV, in line with the factor of two found for the drag coefficient in Ref.~\cite{Gossiaux:2008jv}. The difference decreases with energy, since the regulator enters only the logarithm of Eq.~(\ref{eq:qhat_estimate}).
\item The thermal masses of the medium partons reduce the energy loss: without them, i.e., with massless medium partons (dash-dotted and dotted lines), the energy loss is larger by a factor between about 1.5 and 2. This is comparable to the increase of the rate, but clearly more than the increase of the broadening, whereas the regulator changes the broadening and the energy loss by similar factors. Per unit of transferred transverse momentum, massless collision partners therefore take more energy. As a result, the order of the two middle configurations depends on the energy: at $E_a=10$~GeV, $\kappa_g=0.16$ with thermal masses (dashed lines) gives a larger energy loss than $\kappa_g=1.0$ without them (dash-dotted lines), and at 50~GeV the order is reversed. Part of the effect is the lower density of scattering centres, Eqs.~(\ref{eq:nq}) and~(\ref{eq:ng}), which the thermal masses reduce by about one half for gluons and by 10--20\,\% for quarks; the density weighted by
the colour factors of gluon exchange, $n_q+\frac{9}{4}n_g$, which a jet parton sees, drops by 30--40\,\%. This reduces
the momentum and the energy transfer alike; the other part is the smaller energy taken by a heavier scattering centre, as discussed below. While the HTL masses of the medium partons are clearly the more realistic assumption, the size of this effect shows that the mass setting matters once one aims at precision studies of jet modifications in the QGP. Turning the latter argument around, the jet modifications specific to collisional energy loss are sensitive to the mass of the QGP quasi-particles.
\item The fractional energy loss is smaller for the more energetic parton, while the absolute energy loss grows with $E_a$, much slower than linearly: between $E_a=10$ and 50~GeV, it grows about as the logarithmic factor of Eq.~(\ref{eq:qhat_estimate}). This weak, logarithmic dependence on the energy is characteristic of elastic energy loss in other calculations~\cite{Bjorken:1982tu,Braaten:1991we}.
\item A gluon loses about $C_A/C_F$ times as much energy as a light quark. Where the energy loss is large, the ratio decreases with time, since the gluon runs out of energy first.
\end{itemize}

The scenarios with $\kappa_g=0.16$ lead to a substantial energy loss of light quarks and gluons at $E_a=10$~GeV: a gluon with $\kappa_g=0.16$ and massless medium partons loses about 80\,\% of its initial energy within 5~fm. In such cases, the energy loss per unit time, Fig.~\ref{fig:brick_dedtau}, is not constant. Since elastic scatterings are incoherent, and no coherence effect is implemented for them, $\dd E/\dd\tau$ should be constant as long as the energy loss is small compared to the energy itself, and it is: for the partons of 50~GeV with thermal masses, and for the heavy quarks of 10~GeV with $\kappa_g=1.0$, $\dd E/\dd\tau$ changes by about 10\,\% or less over the 5~fm. Where the parton loses a large fraction of its energy, $\dd E/\dd\tau$ decreases with time, roughly in proportion to the energy that remains, and for the 10~GeV gluon with $\kappa_g=0.16$ and massless medium partons, it falls to about a fifth of its initial value. For the 10~GeV bottom quark, the rate drops faster than its energy, since the quark slows down. These deviations from a constant energy loss rate signal the breakdown of the limit $\Delta E\ll E_a$, not a coherence effect.

\paragraph{Heavy quarks and the mass of the collision partners.}
The heavy quarks (Figs.~\ref{fig:brick_kt}--\ref{fig:brick_dedtau}, panels c and d) accumulate transverse momentum almost as fast as light quarks, but lose less energy, and progressively less for the heavier bottom quark. A charm quark loses somewhat less energy than a light quark at $E_a=10$~GeV and nearly as much at 50~GeV. A bottom quark of 10~GeV loses less than half of the energy of a light quark, while its broadening is reduced much less; at 50~GeV the difference is
smaller. The energy loss is thus suppressed more strongly than the broadening.

Part of this suppression comes from the rest energy of a heavy quark, which it cannot lose. Its fractional energy
loss is therefore bounded by $1-M_Q/E_a$, which is 0.52 for a bottom quark of 10~GeV. The fractional momentum loss
$\langle\Delta|\vec p|\rangle/|\vec p_a|$ (Fig.~\ref{fig:brick_ploss} in Appendix~\ref{app:momloss}) has no such bound, and it shows that the smaller reservoir does not account for the whole effect. With $\kappa_g=1.0$ and thermal
masses, a bottom quark of 10~GeV loses 9\,\% of its momentum within 5~fm, about half the fraction lost by a light
quark (0.46--0.66 of it in the four configurations), and even the fraction of its kinetic energy $E_a-M_Q$ that it
loses is a quarter smaller than for a light quark. At 50~GeV, where the rest energy is less than a tenth of the
energy, the bottom quark still loses about 20\,\% less energy and momentum than a light quark. The rest of the
suppression is due to kinematics.

The same kinematic mechanism governs the mass of the projectile and the mass of the scattering centres. As per classical mechanics~\cite{Landau-mechanics}, an elastic collision with a much heavier body exchanges momentum but little energy, and in the limit of an infinitely massive collision partner, the energy exchange vanishes. Relativistically, a scattering centre of mass $m_b$ initially at rest that receives the momentum transfer $q$, $\hat t=q^2<0$, takes the energy $-\hat t/(2m_b)$, which vanishes for $m_b\to\infty$ at fixed $\hat t$. This is why the thermal masses, which make the medium partons heavier collision partners, reduce the energy loss more than the momentum broadening. The argument works the other way round as well, for a heavy projectile, i.e., a single heavy jet parton, scattering off light medium partons: viewed in the rest frame of the projectile, it is the projectile that is the heavy, nearly static collision partner. When the invariant mass of the collision is dominated by the heavy quark mass, $2E_a\langle E_b\rangle\lesssim M_Q^2$, i.e., $E_a\lesssim M_Q^2/T$, the regime of slow heavy quarks of Ref.~\cite{Braaten:1991we}, the centre-of-mass frame of the collision is close to the rest frame of the heavy quark, where the light thermal parton is reflected as from a static wall: the heavy quark changes its momentum but keeps most of its energy. The kinematic limit illustrates it: in a head-on collision with a thermal parton, a light quark of 10~GeV can transfer almost all of its energy, but a bottom quark of the same energy can transfer only about half of it. With $M_Q^2/T\approx8$~GeV for charm and $\approx80$~GeV for bottom at $T=0.3$~GeV, the charm quark is close to the light-quark regime already at $E_a=10$~GeV, while the bottom quark is far from it even at 50~GeV, which is the ordering seen in Fig.~\ref{fig:brick_eloss}. The same reduction of the phase space limits the largest momentum transfer, $|\hat t|_{\max}=\hat s_{\rm red}^2/(M_Q^2+\hat
s_{\rm red})$ instead of $\hat s_{\rm red}$, which explains the smaller broadening of the 10~GeV bottom quark.

\begin{figure}
  \centering
  \figpanel[0.48]{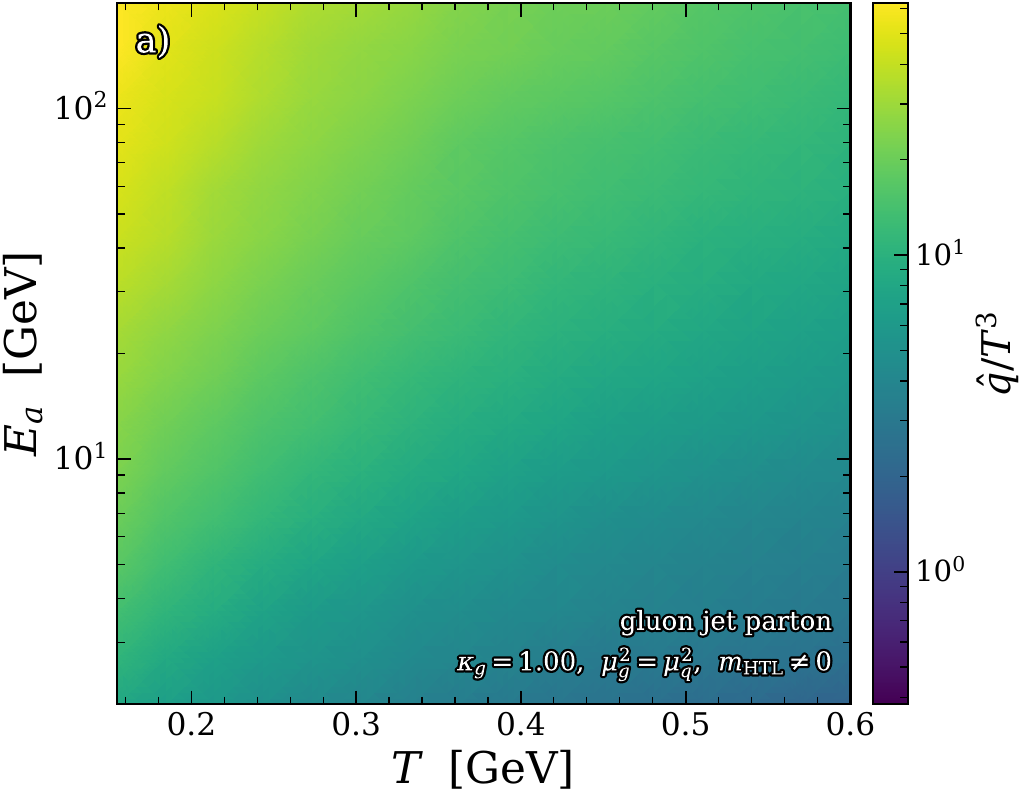}{a}\hfill
  \figpanel[0.48]{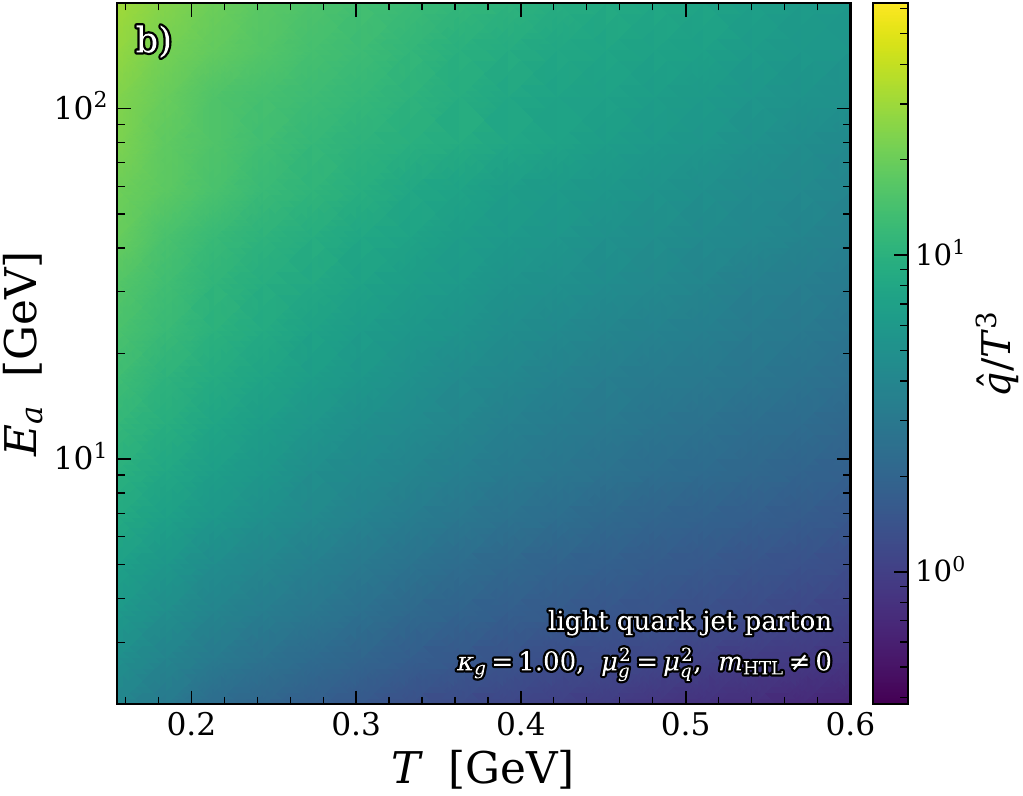}{b}\\[6pt]
  \figpanel[0.48]{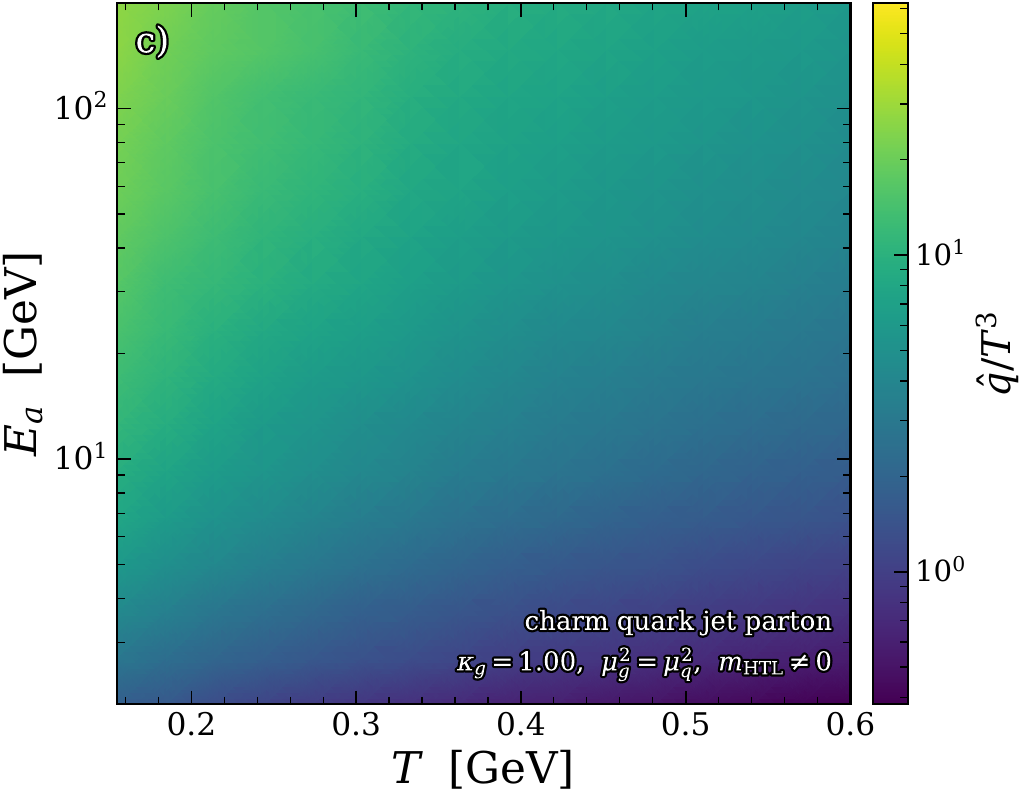}{c}\hfill
  \figpanel[0.48]{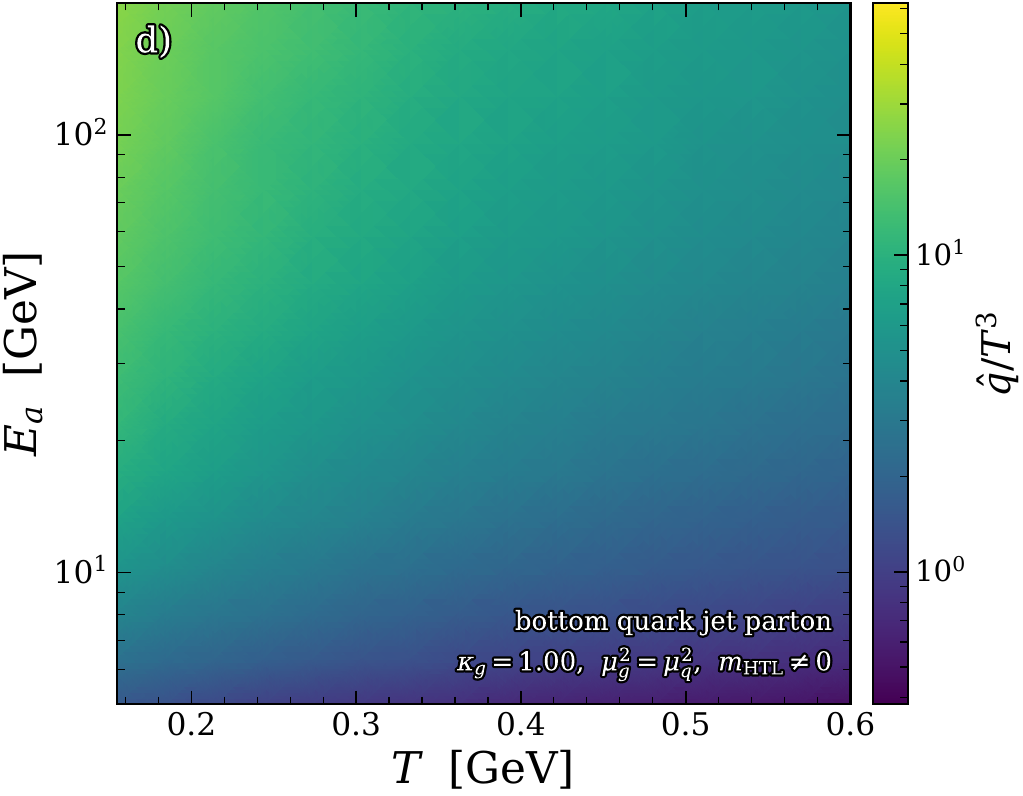}{d}
  \caption{\label{fig:qhat2d}Scaled transport coefficient $\hat q/T^3$ as a function of the
  temperature $T$ and the jet-parton energy $E_a$, for a gluon (a), light-quark (b), charm-quark (c) and
  bottom-quark (d) jet parton. $\kappa_g=1.0$, $\kappa_q=4.5$
  ($\mu_q^2=\mu_g^2$), thermal masses on.}
\end{figure}

\begin{figure}
  \centering
  \includegraphics[width=0.97\linewidth]{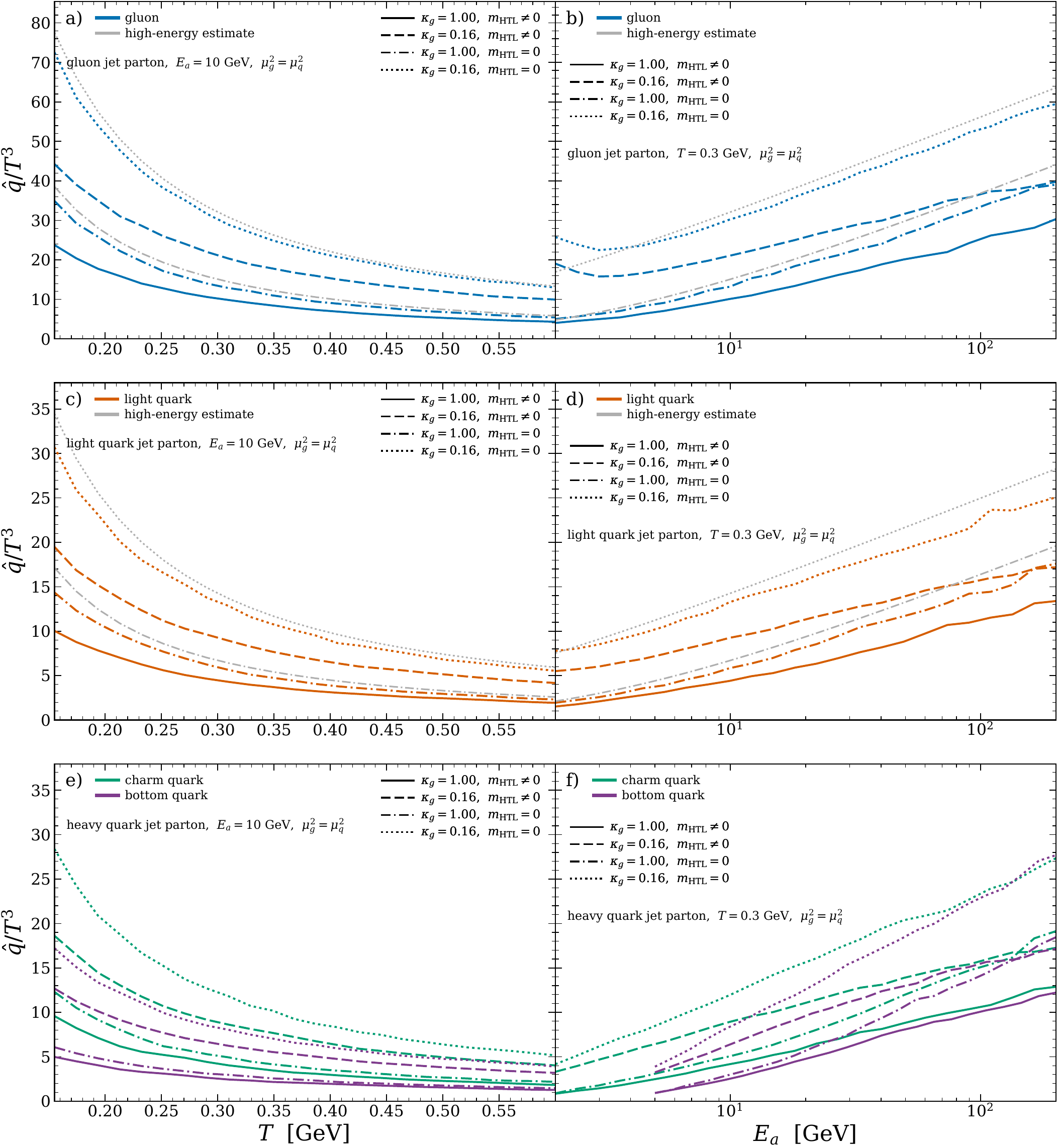}
  \caption{\label{fig:qhat}Scaled transport coefficient $\hat q/T^3$ of a gluon (a,\,b), a
  light-quark (c,\,d) and a heavy-quark (e,\,f) jet parton, against the temperature $T$ at $E_a=10$~GeV (a,\,c,\,e)
  and against the jet-parton energy $E_a$ at $T=0.3$~GeV (b,\,d,\,f). The grey lines are the massless high-energy
  estimate, Eq.~(\ref{eq:qhat_estimate}), in the two $m_{\rm HTL}=0$ line styles.
  \cfgstyles}
\end{figure}

\paragraph{The transport coefficient.}
The scaled transport coefficient $\hat q/T^3$ is shown in Fig.~\ref{fig:qhat2d} as a function of $T$ and $E_a$ for $\kappa_g=1.0$ with thermal masses, and in Fig.~\ref{fig:qhat} for all configurations along the lines of $E_a=10$~GeV and $T=0.3$~GeV. The scaled transport coefficient $\hat q/T^3$ decreases with temperature by about a factor of three between $T=0.2$ and 0.5~GeV, while $\hat q$ itself still increases. Most of the decrease of $\hat q/T^3$ comes from the running coupling: $\alpha_s^2$ alone falls by a factor of 2.9
between $T=0.2$ and $0.5$~GeV. Two effects of the same coupling partly compensate for it. The thermal masses,
$m_{\rm th}/T\propto\sqrt{\alpha_s}$, reduce the density of scattering centres $n/T^3$ less at higher $T$, by a factor of
about 0.85 over this range, and the regulator $\mu_g^2\propto\alpha_sT^2$ makes the argument of the logarithm,
$s^*/\mu_g^2\propto E_a/(\alpha_sT)$, fall more slowly with $T$ than $E_a/T$ alone, another factor of 0.8--0.9. With
$\alpha_s$ fixed, $n/T^3$ is constant and $\hat q/T^3$ depends on $T$ only through $E_a/T$; it then still decreases, by
a factor of 1.3--1.6, which is the logarithm of Eq.~(\ref{eq:qhat_estimate}). In total, the coupling accounts for about
two thirds of the decrease and the energy dependence of the logarithm for one third. With energy, $\hat q/T^3$ grows logarithmically, and the gluon-to-quark ratio is close to $C_A/C_F$ at all energies and temperatures. The configurations are ordered by energy loss, but the differences are smaller and decrease with energy, as the regulator enters only the logarithm: $\kappa_g=0.16$ gives about twice the $\hat q$ of $\kappa_g=1.0$ at $E_a=10$~GeV and about 1.5 times at 100~GeV. The thermal masses reduce $\hat q$ by a fifth to a third, slightly less than they reduce the colour-weighted density
$n_q+\frac{9}{4}n_g$, and less than they reduce the energy loss. For massless medium partons, the Monte Carlo reaches about 90\,\% of the analytic estimate of Eq.~(\ref{eq:qhat_estimate}) for $E_a\gtrsim10$~GeV; the remaining difference comes from the kinematic window and the final-state factors, which the estimate does not contain.

For the heavy quarks, the mass effects disappear with increasing energy. At $E_a=10$~GeV, the charm quark has nearly the same $\hat q$ as a light quark, while the $\hat q$ of the bottom quark is about 40\,\% lower for $\kappa_g=1.0$ and 30\,\% lower for $\kappa_g=0.16$,
as expected from the logarithmic factor with the reduced $|\hat t|_{\max}=\hat s_{\rm red}^2/(M_Q^2+\hat s_{\rm red})$
of a heavy projectile. The heavy quarks join the light-quark curve once $E_a$ is a few to ten times their mass, and at $E_a=100$--200~GeV, the three curves coincide within about 10\,\%, since the mass becomes irrelevant once $\hat s\gg M_Q^2$. At the lowest energies, the bottom quark moves with a momentum comparable to the thermal momenta: it is in the regime of Brownian motion, in which $\hat q$ approaches twice the momentum diffusion coefficient of a heavy quark at rest, as shown in Ref.~\cite{Moore:2004tg}.

These values can be compared with other calculations and with extractions from data. The closest analogue is the broadening per unit length of a single scattering in LBT, Fig.~7 of Ref.~\cite{He:2015pra}, obtained with the same complete set of $2\to2$ processes at fixed $\alpha_s=0.3$. At $T=0.3$~GeV, our values for $\kappa_g=1.0$ with thermal masses agree with it at
$E_a=10$~GeV and are 1.3--1.4 times larger at 100~GeV for both quarks and gluons. The larger coupling alone would make our $\hat q$ more than twice as large, even after accounting for the larger regulator that comes with it, $\mu_g^2=m_D^2\propto\alpha_s$, inside the logarithm.
This is largely compensated by three other effects: the regulated propagator instead of the sharp cut-off $|\hat t|\geq\mu_D^2$ of LBT, the kinematic window and final-state factors of the Monte Carlo, and the thermal masses. The $\hat q$ of the LBT model fitted to the hadron and D-meson $R_{\rm AA}$ with elastic and radiative processes~\cite{Cao:2017hhk} uses a fixed $\alpha_s=0.15$ at the vertex with the thermal parton and a running $\alpha_s(2ET)$ at the hard vertex. At $E_a=10$~GeV, our values are 1.3 times larger than these at $T=0.3$~GeV, by the same factor for light quarks, gluons, and charm quarks, since both calculations contain the same channels and colour factors. The ratio decreases from 1.7 at $T=0.2$~GeV to 0.9 at $T=0.5$~GeV: our coupling runs with $T$ at both vertices, so that our $\hat q/T^3$ falls about twice as fast with the temperature. The values extracted by the JET collaboration for a 10~GeV quark~\cite{JET:2013cls} match our $\kappa_g=1.0$ values with thermal masses within the
uncertainties, whereas our values for $\kappa_g=0.16$ lie above them. At $E_a=100$~GeV, the Bayesian analysis of JETSCAPE~\cite{JETSCAPE:2021ehl} gives values several times smaller than ours. This comparison should be taken with care: in JETSCAPE, $\hat q$ is the parameter of the medium-induced radiation, which dominates the energy loss there, so
that a smaller $\hat q$ describes the data than in a purely collisional model. The relative effect of the thermal masses agrees with that found for charm quarks in the perturbative QCD model with a running coupling of Ref.~\cite{Berrehrah:2014kba}, where the HTL masses of the medium partons reduce $\hat q$ by about a quarter, as in our calculation.

\subsection{Heavy-ion collisions}\label{sec:hic}
\newcommand{\hicjets}{(a)~Nuclear modification factor $R_{\rm AA}(p_{\rm T}^{\rm jet})$ of inclusive anti-$k_t$~\cite{Cacciari:2008gp,Cacciari:2011ma}
  $R=0.4$ jets with $|y^{\rm jet}|<2.8$, compared with ATLAS~\cite{ATLAS:2018gwx}; the boxes at $R_{\rm AA}=1$ are the
  normalisation uncertainties of the simulation. (b)~Jet fragmentation function $D(z)$ in five $p_{\rm T}^{\rm jet}$
  intervals between 126 and 398~GeV, $|y^{\rm jet}|<2.1$, scaled by the powers of ten given in the legend, compared
  with ATLAS~\cite{ATLAS:2018bvp}. The lower panels show the ratio of the simulation to the data, one panel per
  configuration.}
\newcommand{\hicshapes}{(a)~Charged-particle distribution $D(p_{\rm T}^{\rm trk},r)$ in seven
  $p_{\rm T}^{\rm trk}$ intervals against the distance $r$ from the axis of anti-$k_t$ $R=0.4$ jets with
  $251.2<p_{\rm T}^{\rm jet}<316.2$~GeV, $|y^{\rm jet}|<1.7$, compared with ATLAS~\cite{ATLAS:2019pid}. (b)~As (a) for
  $r<0.4$, for the jets matched to the baseline (Sec.~\ref{sec:hic}). The lower panels show in (a) the ratio of the
  simulation to the data, one panel per configuration, and in (b) the baseline over the data and the other
  configurations over the baseline.}
\newcommand{\hfDzero}{(a)~Nuclear modification factor $R_{\rm AA}(p_{\rm T}^{\rm ch\,jet})$ of charged-particle anti-$k_t$
  $R=0.3$ jets with $|\eta^{\rm jet}|<0.6$ that contain a prompt D$^0$ meson with $3<p_{\rm T,D}<36$~GeV, compared with
  ALICE in 0--10\,\% Pb+Pb collisions~\cite{ALICE:2024gqr}.}
\newcommand{\hfbjets}{anti-$k_t$ $R=0.2$ jets with $|y^{\rm jet}|<2.1$, a jet
  being tagged by a $b$ hadron with $p_{\rm T}>5$~GeV within $\Delta R<0.3$ of its axis, compared with ATLAS in
  0--20\,\% Pb+Pb collisions~\cite{ATLAS:2022agz}. The lower panels show the ratio of the simulation to the data, one
  panel per configuration.}
\newcommand{\hfpanels}{\hfDzero{} (b)~Ratio $R_{\rm AA}^{b\text{-jet}}/R_{\rm AA}^{\rm jet}$ of the
  nuclear modification factors of $b$-jets and inclusive jets, \hfbjets}
\newcommand{\hfpanelsRAA}{\hfDzero{} (b)~Nuclear modification factors $R_{\rm AA}(p_{\rm T}^{\rm jet})$ of $b$-jets and
  inclusive jets, \hfbjets}

We now embed the elastic scatterings in the full chain of Secs.~\ref{sec:recoils}--\ref{sec:medium}, with PYTHIA hard scatterings, the $k_{\rm T}$-ordered shower with added space-time picture, and an event-averaged hydrodynamic background of Pb+Pb collisions at $\sqrt{s_{\rm NN}}=5.02$~TeV, of the 0--10\,\% class for the inclusive and the D$^0$-tagged jets and of the 0--20\,\% class for the $b$-jets, as in the corresponding measurements. The medium-induced gluon radiation is switched off, so that every modification of the jets with respect to the vacuum shower comes from elastic scatterings. Since the background is a single averaged hydrodynamic evolution, there is no medium response, and the four-momentum handed to the medium below the recoil threshold is discarded (Sec.~\ref{sec:recoils}). The
simulated inclusive jets are compared with three ATLAS measurements with anti-$k_t$ $R=0.4$ jets, of the jet nuclear modification factor $R_{\rm AA}$~\cite{ATLAS:2018gwx}, of the jet fragmentation function $D(z)$ in five $p_{\rm T}^{\rm jet}$ intervals~\cite{ATLAS:2018bvp}, and of the distribution of charged particles $D(p_{\rm T}^{\rm trk},r)$ in the distance $r$ from the jet axis~\cite{ATLAS:2019pid}. $D(z)$ and $D(p_{\rm T}^{\rm trk},r)$ are normalised per jet, and the jets are selected in fixed intervals of the reconstructed $p_{\rm T}^{\rm jet}$, as in the data. A jet that loses energy therefore moves to a lower interval, and a change of these distributions combines the modification of the jets with a change of the selected jet population. To separate the two, $D(p_{\rm T}^{\rm trk},r)$ is also shown for matched jets. Each jet of a configuration is matched within $\Delta R<0.4$ to a jet of the baseline configuration, $\kappa_g=0.16$ with $\mu_q^2=\mu_g^2$, recoils off and thermal masses on, and the jets are selected by the $p_{\rm T}^{\rm jet}$ of the baseline jet, so that every configuration is compared on the same jets. The heavy-flavour jets are compared with the nuclear modification factor of D$^0$-tagged charged-particle jets measured by ALICE~\cite{ALICE:2024gqr} and with the ratio of the nuclear modification factors of $b$-jets and inclusive jets measured by ATLAS~\cite{ATLAS:2022agz}. Unless stated otherwise, the recoils are off and the thermal masses on. Along the jet paths, Eq.~(\ref{eq:alphas}) gives $\alpha_s$ between about 0.4 in the hottest region and 0.7 near $T_c$; the coupling is therefore considerably larger than the fixed $\alpha_s=0.3$ used with LO elastic rates e.g., in LBT~\cite{He:2015pra}.

\subsubsection{The effect of the infrared regulator}
\begin{figure}
  \centering
  \hicpanel{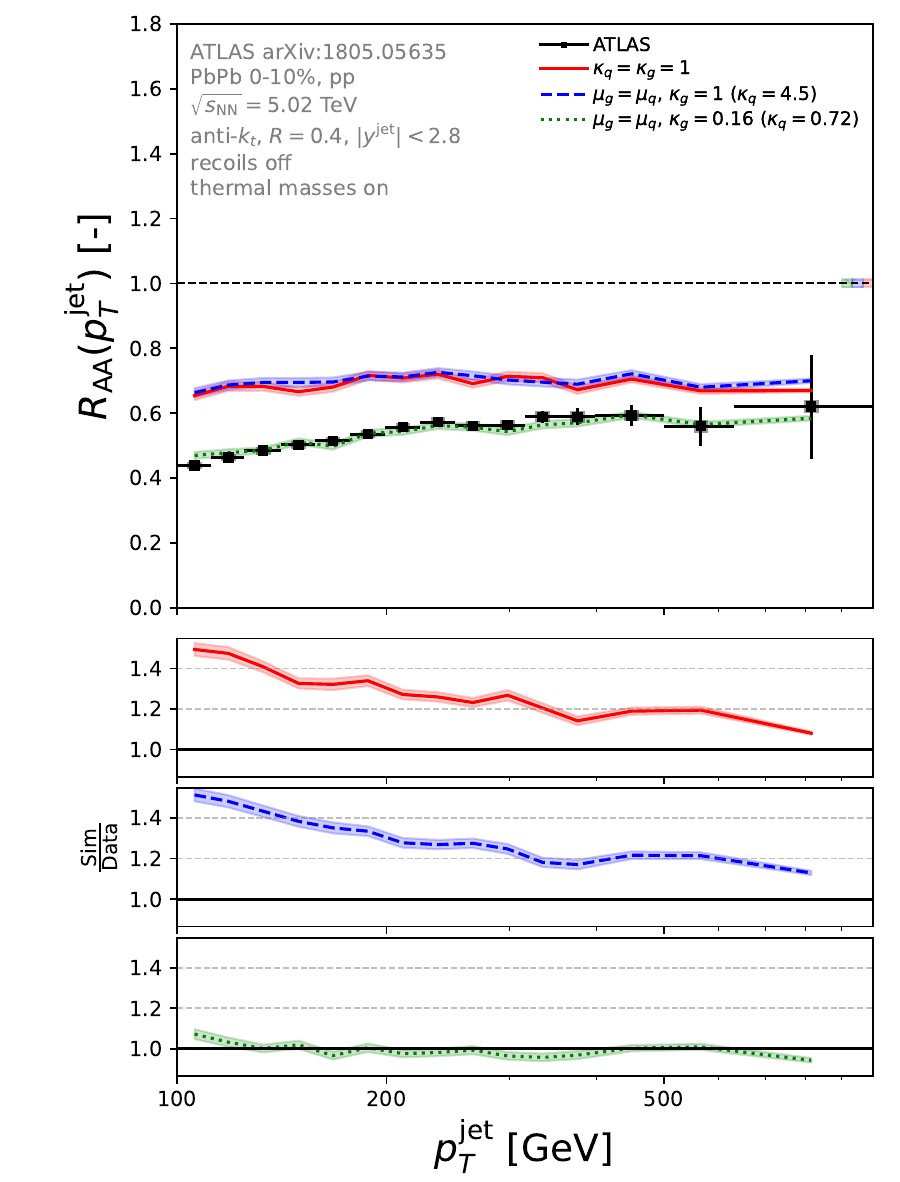}{a}\hfill
  \hicpanel{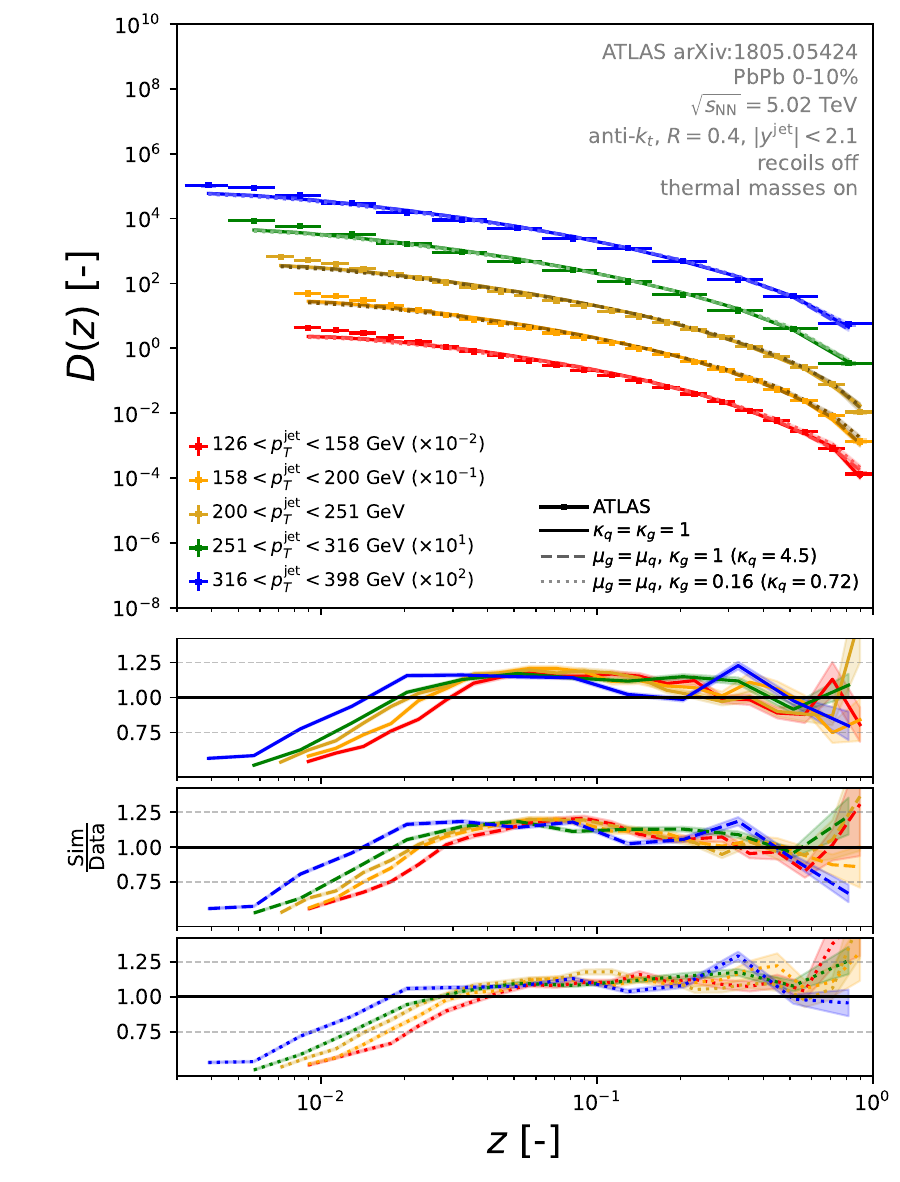}{b}
  \caption{\label{fig:hic_kappa}Jet observables in 0--10\,\% Pb+Pb collisions at $\sqrt{s_{\rm NN}}=5.02$~TeV for
  three choices of the IR regulators of the elastic scatterings: $\kappa_q=\kappa_g=1.0$, and $\mu_q^2=\mu_g^2$ with
  $\kappa_g=1.0$ and with $\kappa_g=0.16$. Recoils off, thermal masses on ($m_{\rm HTL}\neq0$). \hicjets}
\end{figure}

The difference between the energy losses with $\kappa_g=1.0$ and $0.16$ in the static medium (Fig.~\ref{fig:brick_eloss}) translates directly into $R_{\rm AA}$ in Fig.~\ref{fig:hic_kappa}(a). With $\kappa_g=1.0$, the simulated $R_{\rm AA}$ is almost flat, around 0.7, and lies above the data by about 50\,\% at the lowest $p_{\rm T}^{\rm jet}$ and by about 10\,\% at the highest. Somewhat surprisingly, we find that with $\kappa_g=0.16$, $R_{\rm AA}$ rises with $p_{\rm T}^{\rm jet}$ and reproduces the data within about 5\,\% up to 500~GeV, only falling slightly below (however still within the error bar of) the last data point at 800~GeV. A simple estimate gives an idea of the energy loss behind these numbers: for a constant fractional shift $\epsilon$ of the jet $p_{\rm T}$ and a power-law spectrum $\dd N/\dd p_{\rm T}\propto p_{\rm T}^{-n}$, $R_{\rm AA}=(1-\epsilon)^{n-1}$, so that, with the power $n=5$--6, the data correspond to $\epsilon\approx15$\,\% at $p_{\rm T}^{\rm jet}=150$~GeV, and the $\kappa_g=1.0$ configurations correspond to an almost two times smaller shift. The two configurations with $\kappa_g=1.0$ differ only in the regulator of the quark exchange, $\mu_q^2=m_{q,\infty}^2$ ($\kappa_q=1.0$) or $\mu_q^2=\mu_g^2$ ($\kappa_q=4.5$), and their $R_{\rm AA}$ agree within a few per cent. The channels with a quark exchange, in which the jet parton changes its identity, therefore play a very minor role in the suppression of jets.

The $R_{\rm AA}$ data are thus reproduced with collisional energy loss alone, over $p_{\rm T}^{\rm jet}=100$--800~GeV, with the regulator $\kappa_g=0.16$, the value that makes a Born cross-section with a screened propagator reproduce the HTL energy loss~\cite{Gossiaux:2008jv}. This, however, \textit{should not be interpreted as evidence that the energy loss of jets in realistic scenarios is mainly collisional}. First, the coupling of Eq.~(\ref{eq:alphas}) is larger compared to other setups (see the discussion above). Second, without recoils and without medium response, every four-momentum transferred to the medium leaves the jet for good, making the jet energy loss 
maximal for a given scattering rate. The recoils, discussed below, recover part of it. A similar observation was made with the multiphase transport model AMPT, whose parton cascade contained only elastic
scatterings: its jet $R_{\rm AA}$ in central Pb+Pb collisions at 5.02~TeV showed a significant
suppression~\cite{Luo:2021hoo}. When medium-induced radiation was added to AMPT~\cite{Maity:2025zvz}, the collisional
energy loss made up only 20--30\,\% of the parton energy loss, yet the jet $R_{\rm AA}$ with collisional loss alone was
nearly the same as with both mechanisms for jets with $p_{\rm T}^{\rm jet}\lesssim150$~GeV, because without radiation
the harder shower partons scatter medium partons out of the jet cone. The energy and momentum of the struck partons
that are not realised as recoils would enter the medium as a source term, a medium response complementary to the
recoils which is not studied here (Sec.~\ref{sec:recoils}). Furthermore, we expect that in a more advanced (and more realistic) energy loss model that would include the coherence effect when the medium does not resolve sufficiently collinear jet partons, the total energy loss of the jet will be smaller and thus the radiative energy loss mechanism will be needed in order to describe the experimental data on jet suppression.

The fragmentation functions, Fig.~\ref{fig:hic_kappa}(b), depend on the regulator much less than $R_{\rm AA}$ and have the same shape relative to the data in all configurations and $p_{\rm T}^{\rm jet}$ intervals: a deficit at small $z$, which reaches up to a factor of two, a moderate excess at intermediate $z$, and a high-$z$ part that depends on the configuration. The ratio to the data crosses unity at the same track momentum in all $p_{\rm T}^{\rm jet}$ intervals, $z\,p_{\rm T}^{\rm jet}\approx4$--6~GeV: the deficit at small $z$ is a deficit of soft particles, which would come from the medium response and from the recoils, both absent here. At $z>0.3$, the configuration with the stronger energy loss, $\kappa_g=0.16$, gives a larger $D(z)$ than the configurations with $\kappa_g=1.0$ in every $p_{\rm T}^{\rm jet}$ interval and a smaller $D(z)$ at small $z$.

This change at high $z$ is a consequence of the migration of jets between the $p_{\rm T}^{\rm jet}$ intervals, which are fixed, as in the data. A jet that loses energy in the medium enters a lower interval of the reconstructed $p_{\rm T}^{\rm jet}$, and a stronger energy loss means that the jets in a given interval originate from higher initial transverse momenta. Since every parton of the shower scatters independently, and the elastic scatterings are incoherent, the energy loss of a jet grows with its number of partons and with their colour charge: gluon jets and jets with a soft fragmentation, which have more constituents, lose more energy than quark jets and jets with a hard fragmentation, in which a single leading parton carries most of the momentum. The steeply falling spectrum amplifies these differences, and the jets which survive in a given interval are biased towards hard fragmentation and quark origins (initiating partons), the more so the stronger the energy loss. Since $D(z)$ is normalised per jet, this bias raises the high-$z$ part of $D(z)$ and lowers its low-$z$ part. An argument in the same spirit has been put forward in Ref.~\cite{Spousta:2015fca}, and its role in the interpretation of jet observables has been discussed in Refs.~\cite{Rajagopal:2016uip,Brewer:2018dfs}. Here it is seen as a systematic correlation between the energy loss of a configuration and the high-$z$ part of $D(z)$, which holds in every interval, for every pair of configurations of Figs.~\ref{fig:hic_kappa}, \ref{fig:hic_recoils} and~\ref{fig:hic_thermal_masses}. It is also quantitatively consistent with a simple estimate: if the jets of the configuration with the stronger energy loss have lost an additional fraction $\Delta\epsilon$ of their $p_{\rm T}$, estimated from $R_{\rm AA}$ as above, while their leading fragments kept their momentum, the $z$ of these fragments increases by $1/(1-\Delta\epsilon)$. With the slope of the measured $D(z)$ at high $z$, this accounts for most of the observed increase of $D(z)$, about 15\,\% between the two regulators. A change of the quark and gluon fractions in a given interval acts in the same direction, and the present observables do not separate the two.

\begin{figure}
  \centering
  \hicpanel{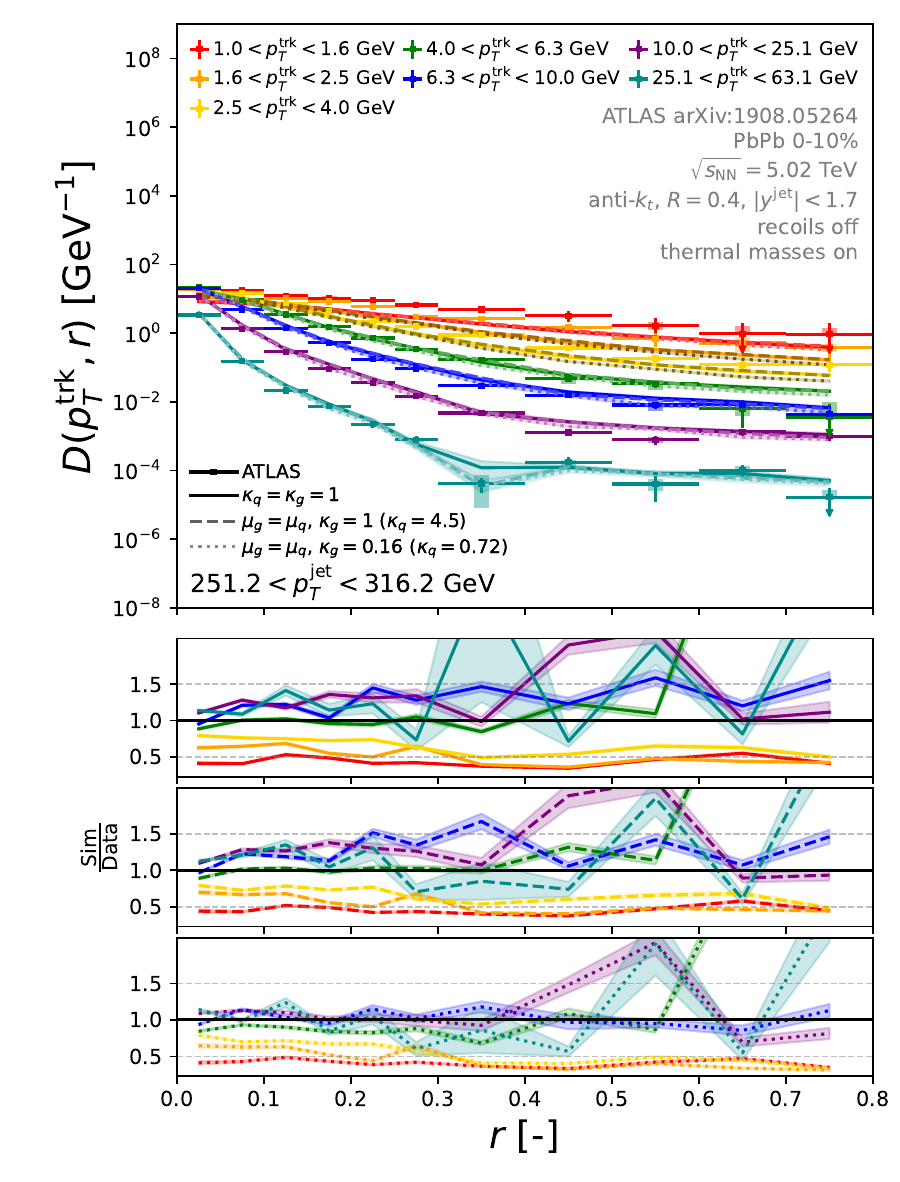}{a}\hfill
  \hicpanel{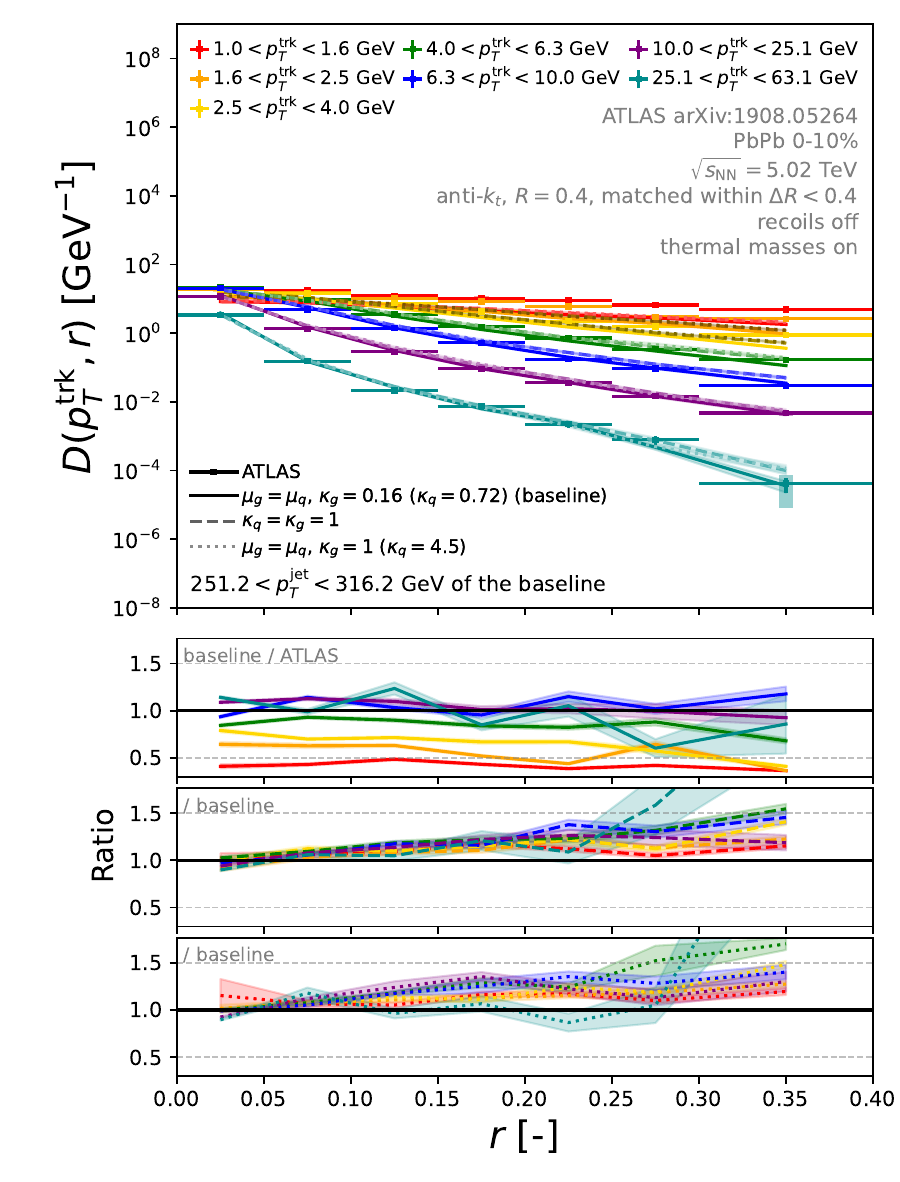}{b}
  \caption{\label{fig:hic_kappa_shape}Charged-particle distributions in jets in 0--10\,\% Pb+Pb collisions at
  $\sqrt{s_{\rm NN}}=5.02$~TeV for the configurations of Fig.~\ref{fig:hic_kappa}. \hicshapes}
\end{figure}

The charged-particle distributions, Fig.~\ref{fig:hic_kappa_shape}(a), show the same separation bin by bin in momentum. With the $\kappa_g=0.16$ setting, the simulation reproduces the measured $D(p_{\rm T}^{\rm trk},r)$ within about 10\,\% for $4<p_{\rm T}^{\rm trk}<10$~GeV close to the jet axis and slightly overshoots it for the harder particles, more so with $\kappa_g=1.0$. In all three configurations, the simulation gives only about half of the soft particles with $p_{\rm T}^{\rm trk}\lesssim2.5$~GeV, which is consistent with the depletion of $D(z)$ at small $z$ discussed above. For the same jets, Fig.~\ref{fig:hic_kappa_shape}(b), the two configurations with $\kappa_g=1.0$ agree with the baseline at the jet axis and have up to half more particles at $r\gtrsim0.2$, mostly for $4<p_{\rm T}^{\rm trk}<25$~GeV. The stronger elastic energy loss with $\kappa_g=0.16$ therefore depletes the periphery of the jets rather than their core.
\par
\begin{figure}
  \centering
  \hicpanel{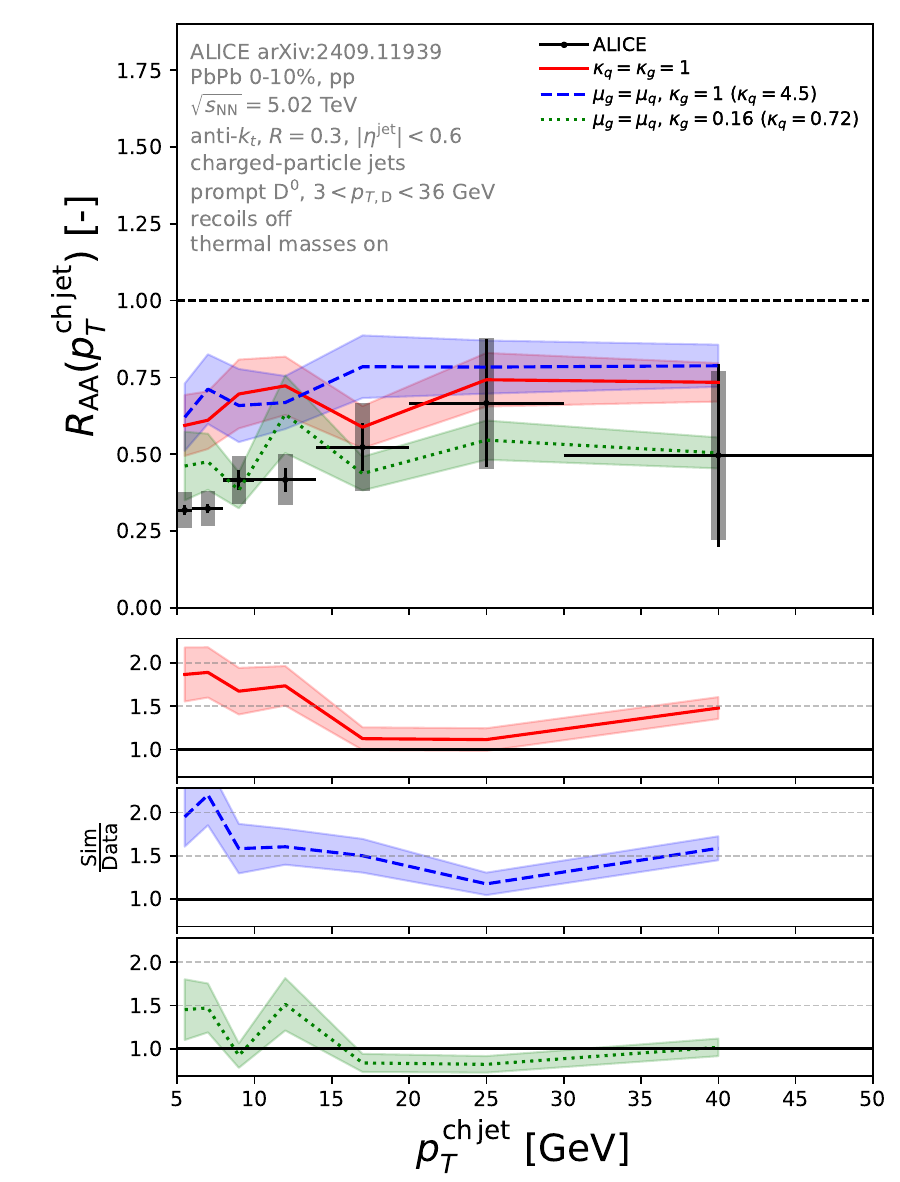}{a}\hfill
  \hicpanel{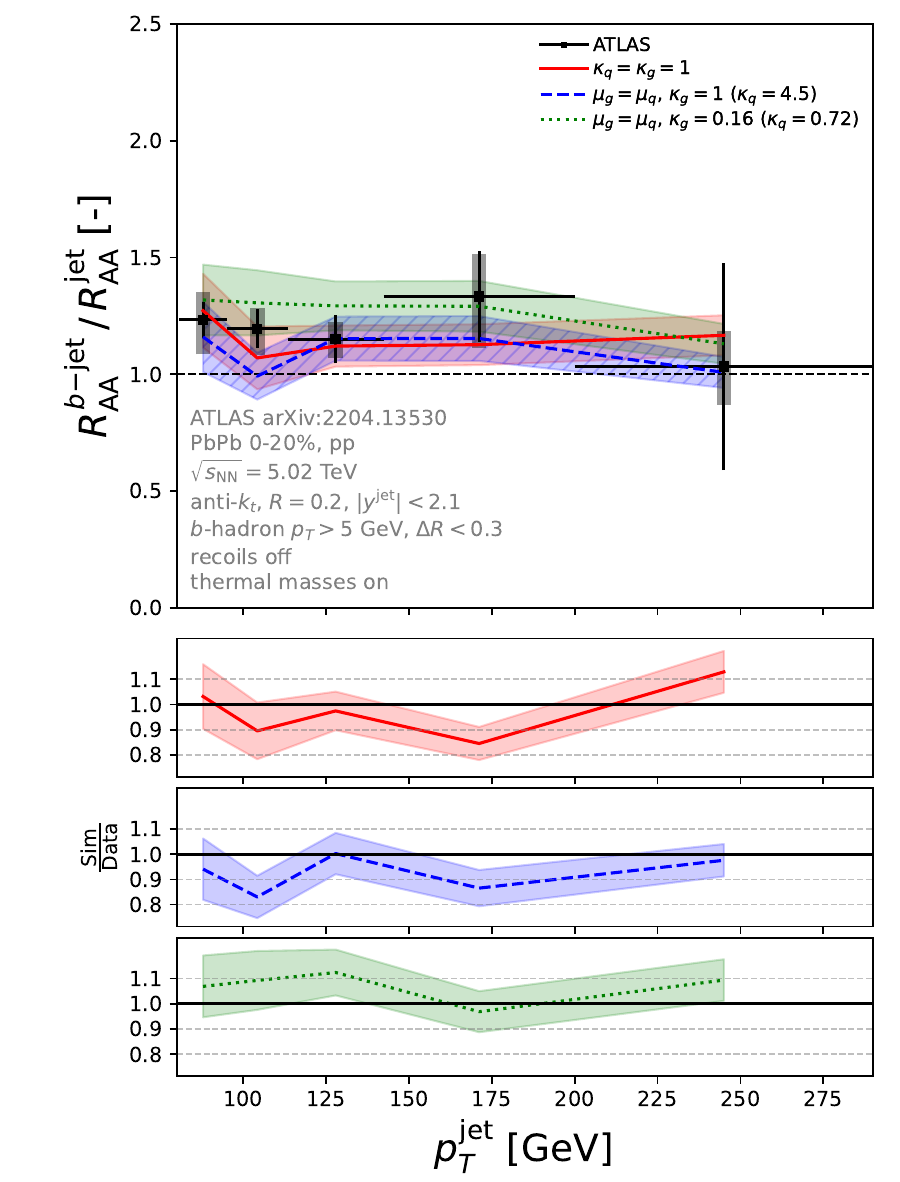}{b}
  \caption{\label{fig:hic_kappa_hf}Heavy-flavour jets in Pb+Pb collisions at $\sqrt{s_{\rm NN}}=5.02$~TeV for the regulator choices of Fig.~\ref{fig:hic_kappa}.
  \hfpanels}
\end{figure}

Finally, Fig.~\ref{fig:hic_kappa_hf} shows the nuclear modification factor $R_{\rm AA}$ of D$^0$-tagged jets and the
ratio of the $b$-jet to the inclusive-jet $R_{\rm AA}$, compared with the measurements by ALICE~\cite{ALICE:2024gqr} and
ATLAS~\cite{ATLAS:2022agz} in Pb+Pb collisions at $\sqrt{s_{\rm NN}}=5.02$~TeV. The simulated curves fluctuate somewhat
because of limited statistics, since the experimental selections were applied exactly to allow a like-for-like
comparison; the trends are nevertheless clear. D$^0$-tagged jets show the same dependence on $\kappa_g$ as inclusive
jets, and, as for inclusive jets, the data are consistent with the scenario with $\kappa_g=0.16$ and no recoils within
the experimental uncertainties (Fig.~\ref{fig:hic_kappa_hf}(a)).

The ratio $R_{\rm AA}^{b\text{-jet}}/R_{\rm AA}^{\rm jet}$, Fig.~\ref{fig:hic_kappa_hf}(b), is larger with $\kappa_g=0.16$,
about 1.3 up to $p_{\rm T}^{\rm jet}\approx170$~GeV, than with $\kappa_g=1.0$, about 1.1 on average, which might suggest
that the regulator acts differently on $b$-jets. However, this is not the case: the larger deviation from unity follows from how the ratio
is built. With the power-law estimate above, $\ln R_{\rm AA}\approx-(n-1)\epsilon$, so the logarithm of the ratio,
$(n-1)(\epsilon_{\rm jet}-\epsilon_{b})$, is proportional to the difference between the fractional energy losses of
inclusive jets and $b$-jets, not to their ratio. A regulator that scales the energy loss of all jets by a common factor
scales this difference by the same factor. The ratio therefore moves away from unity even when $b$-jets and inclusive
jets respond to the regulator in exactly the same way, and this is what the simulation shows. In the 0--20\,\% class,
lowering $\kappa_g$ from 1 to 0.16 increases $-\ln R_{\rm AA}$ by a factor of about 1.9 for both inclusive jets and $b$-jets
(the individual $R_{\rm AA}$ are not shown). The ratio of the logarithms,
$\rho\equiv\ln R_{\rm AA}^{b\text{-jet}}/\ln R_{\rm AA}^{\rm jet}\approx\epsilon_b/\epsilon_{\rm jet}$, the fractional energy loss of
a $b$-jet relative to an inclusive jet, is the same with both regulators within the statistical uncertainty of about
0.07, between 0.5 and 0.6, and $1.12^{1.9}\approx1.24$ is close to the
simulated ratio of about 1.27. The static medium leads to the same conclusion at the parton level. At $E_a=50$~GeV,
$\kappa_g=0.16$ increases the energy loss of gluons, light, charm and bottom quarks by the same factor of 1.6--1.7
(Fig.~\ref{fig:brick_eloss}). At 10~GeV the bottom quark is somewhat more sensitive, with a factor of 2.5 instead of 2.1,
because the regulator changes its smaller logarithm by the same amount. That would pull the ratio towards unity, not
away from it. The ratio $R_{\rm AA}^{b\text{-jet}}/R_{\rm AA}^{\rm jet}$ thus reflects a regulator-independent smaller energy
loss of $b$-jets, while its distance from unity grows with the overall energy loss. Within their uncertainties, the data
do not distinguish between the two regulator settings.

\subsubsection{The effect of recoils}
\begin{figure}
  \centering
  \hicpanel{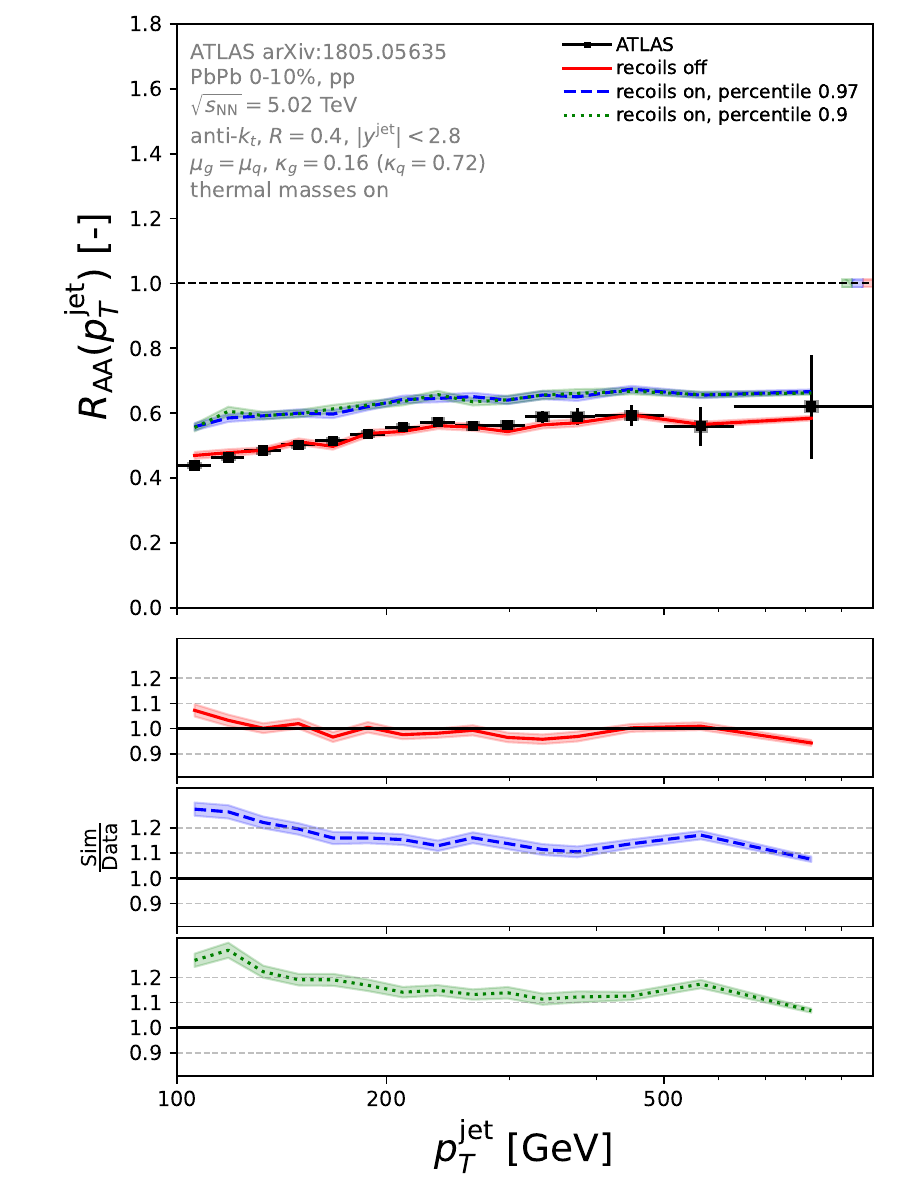}{a}\hfill
  \hicpanel{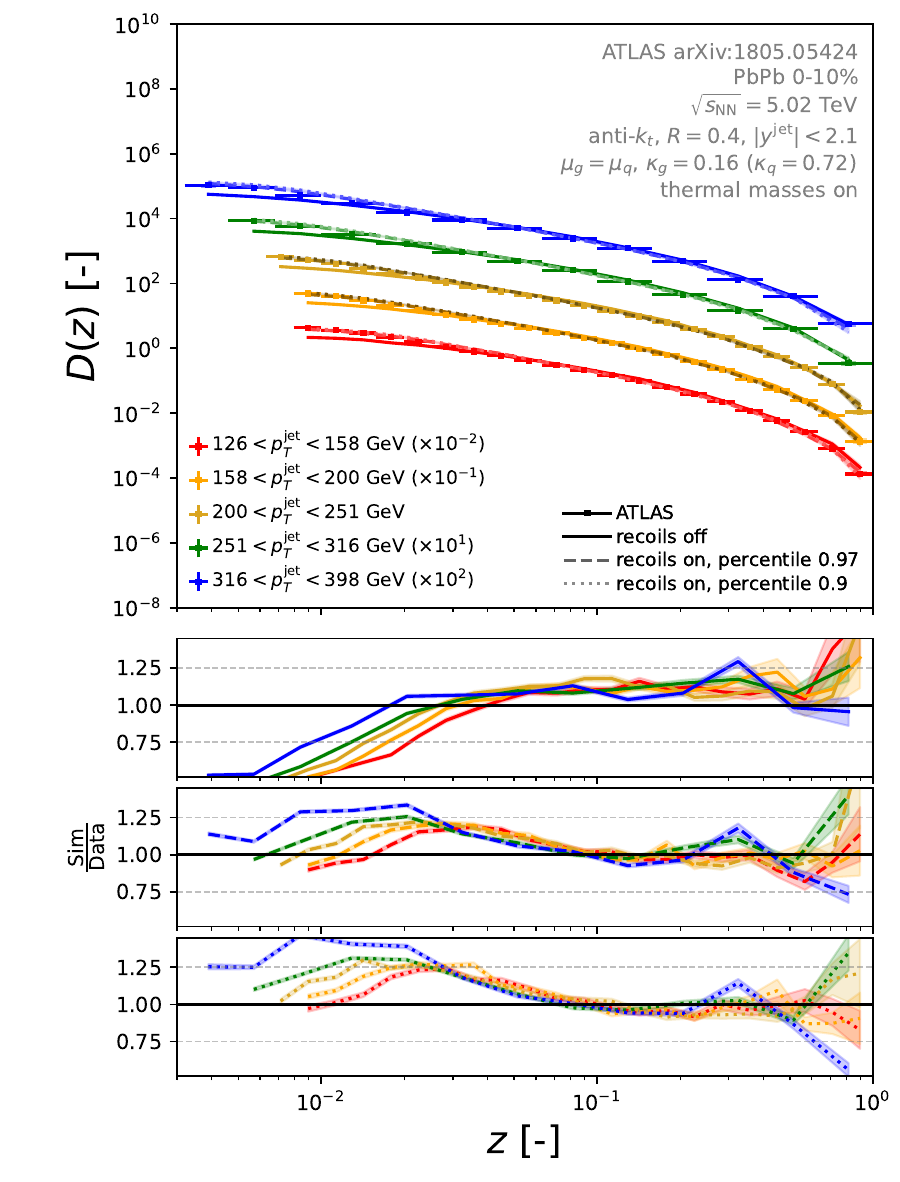}{b}
  \caption{\label{fig:hic_recoils}Jet observables in 0--10\,\% Pb+Pb collisions at $\sqrt{s_{\rm NN}}=5.02$~TeV
  without recoils and with recoils freed above the percentile $P_{\rm rec}=0.97$ and $P_{\rm rec}=0.9$ of the
  thermal distribution, Eq.~(\ref{eq:Erec}). $\kappa_g=0.16$ with $\mu_q^2=\mu_g^2$, thermal masses on
  ($m_{\rm HTL}\neq0$). \hicjets}
\end{figure}

When the recoils are switched on, the medium partons struck above the threshold $E_{\rm rec}$ join the jet, together with the thermal neutralisers, while the holes are subtracted (Sec.~\ref{sec:recoils}). Hard elastic scatterings produce recoil partons with momenta typically above the thermal scale, and as long as their products stay inside the jet cone, the four-momentum transferred in these scatterings is not lost by the jet. Correspondingly, $R_{\rm AA}$ increases by about 15--20\,\%, Fig.~\ref{fig:hic_recoils}(a), and now lies above the data at all $p_{\rm T}^{\rm jet}$. The energy and momentum given to soft medium partons, below the threshold, remain lost, because the event-averaged medium is not modified by the jets. Lowering the threshold from $P_{\rm rec}=0.97$ to $0.9$ frees more, softer recoils, but leaves $R_{\rm AA}$ practically unchanged, as the additional recoils carry little momentum and the threshold is visible only in the soft part of the fragmentation.

Unlike the change in regulator setting, the introduction of recoils does change the fragmentation functions as one can see in Fig.~\ref{fig:hic_recoils}(b). The recoil partons are by construction harder than the medium ones, but much softer than the leading partons of the jet. After hadronisation, the corresponding hadrons populate the small-$z$ part of $D(z)$. The deficit at small $z$ thus turns into an excess. At the same time, $D(z)$ at $z>0.3$ decreases by about 10\,\%. Part of this is the normalisation per jet, since the recoils add particles that share the momentum of the jet. With the recoils included, the reconstructed $p_{\rm T}^{\rm jet}$ is larger, and the effect of the jet migration discussed above and the corresponding bias towards hard fragmentation becomes weaker.

\begin{figure}
  \centering
  \hicpanel{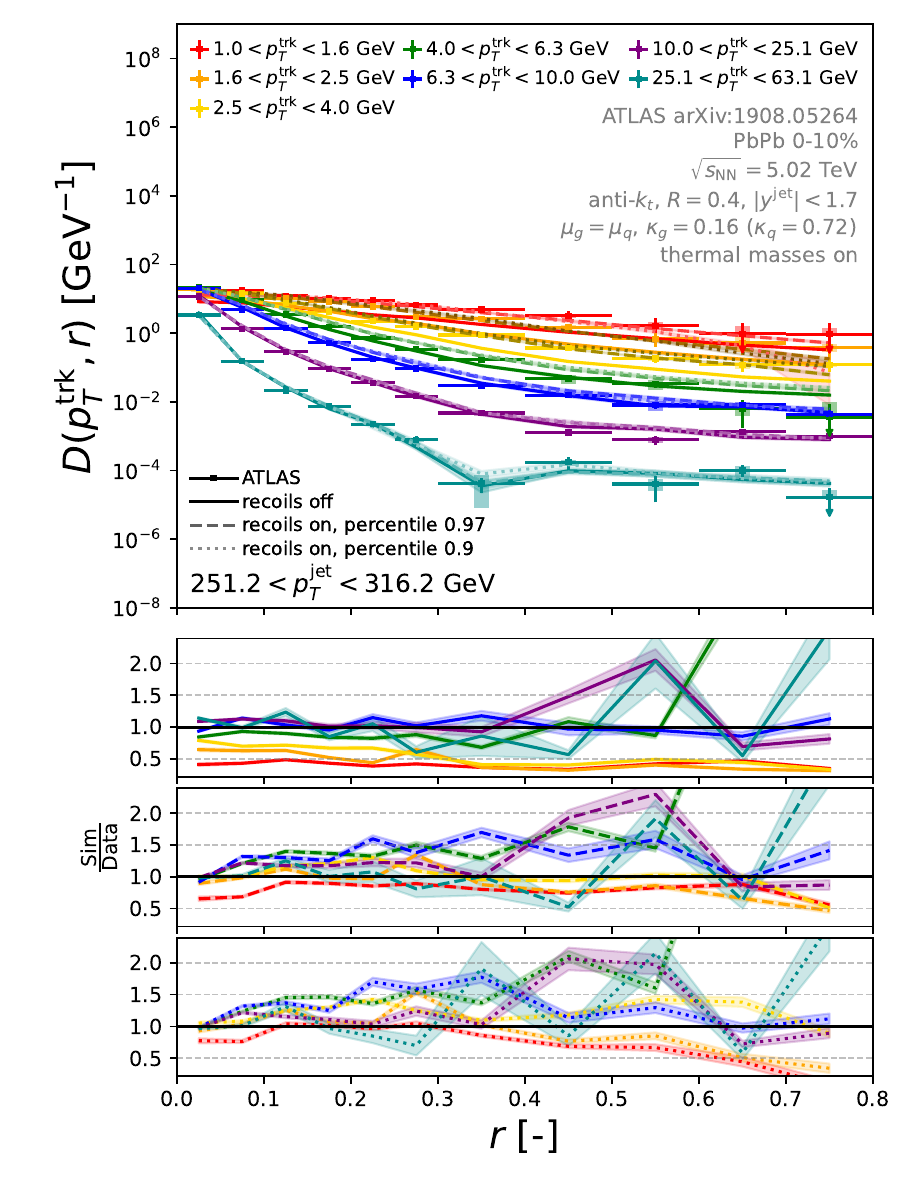}{a}\hfill
  \hicpanel{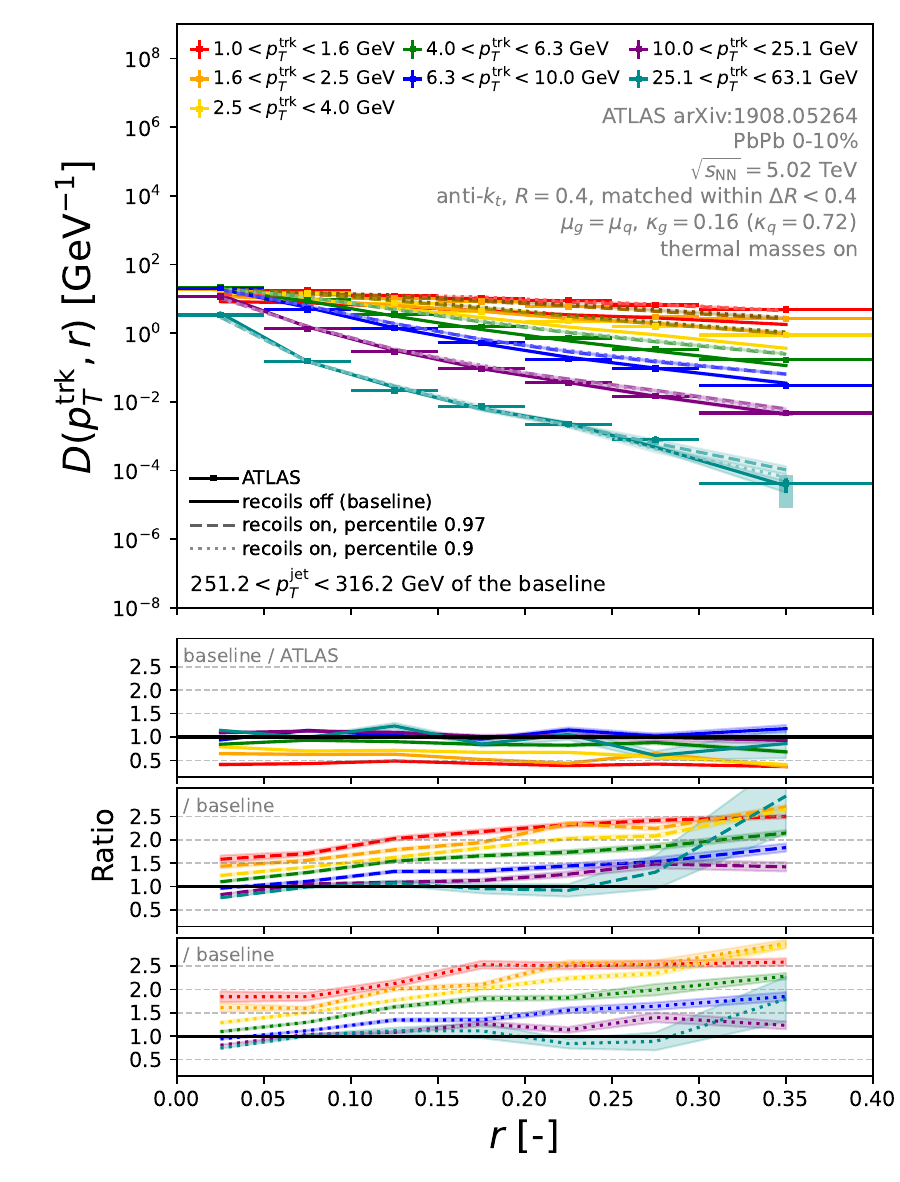}{b}
  \caption{\label{fig:hic_recoils_shape}Charged-particle distributions in jets in 0--10\,\% Pb+Pb collisions at
  $\sqrt{s_{\rm NN}}=5.02$~TeV for the configurations of Fig.~\ref{fig:hic_recoils}. \hicshapes}
\end{figure}

In the same way, the recoils fill the deficit of soft particles in $D(p_{\rm T}^{\rm trk},r)$, as one can see in
Fig.~\ref{fig:hic_recoils_shape}(a). For $1.6<p_{\rm T}^{\rm trk}<4$~GeV, the distributions come close to the data,
while for $4<p_{\rm T}^{\rm trk}<10$~GeV the simulation with recoils overshoots it. The excess over the configuration
without recoils, Fig.~\ref{fig:hic_recoils_shape}(b), decreases steadily with $p_{\rm T}^{\rm trk}$, from a factor of
1.5--2.5 below 2.5~GeV to 1.2--1.4 for $10<p_{\rm T}^{\rm trk}<25$~GeV, where it remains only away from the jet axis,
which identifies it as a direct signature of the soft recoil partons. In the jet core, the particles with
$p_{\rm T}^{\rm trk}>10$~GeV decrease by 15--25\,\%, which mirrors the decrease of $D(z)$ at high $z$. The recoils add their particles preferentially at larger $r$, but the soft particles at large $r$ remain below the data, which is expected without the response of the medium. This is qualitatively the pattern found in other calculations with elastic energy loss and recoils: in LBT, already with elastic processes alone, the recoils soften the fragmentation function and broaden the jet profile~\cite{He:2015pra}, and in AMPT the elastic scatterings move soft particles to large angles~\cite{Luo:2021hoo,Maity:2025zvz}.

\subsubsection{The effect of thermal masses of external legs}
\begin{figure}
  \centering
  \hicpanel{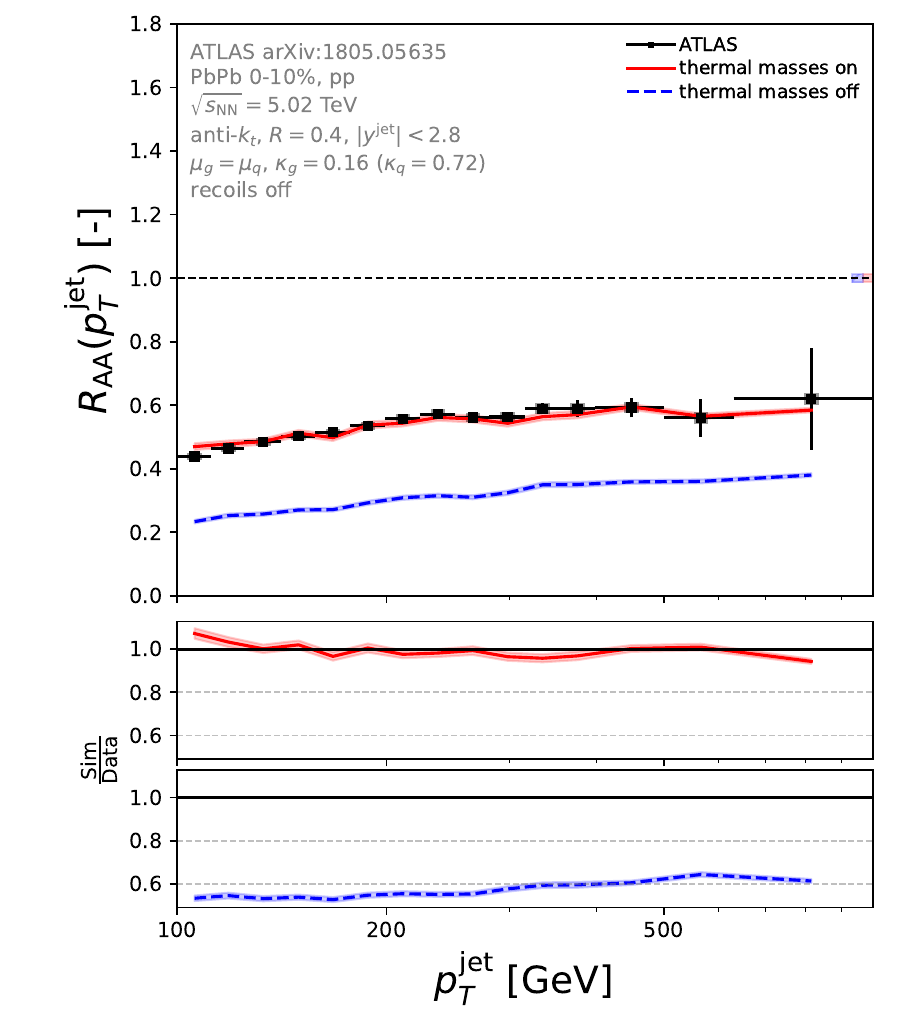}{a}\hfill
  \hicpanel{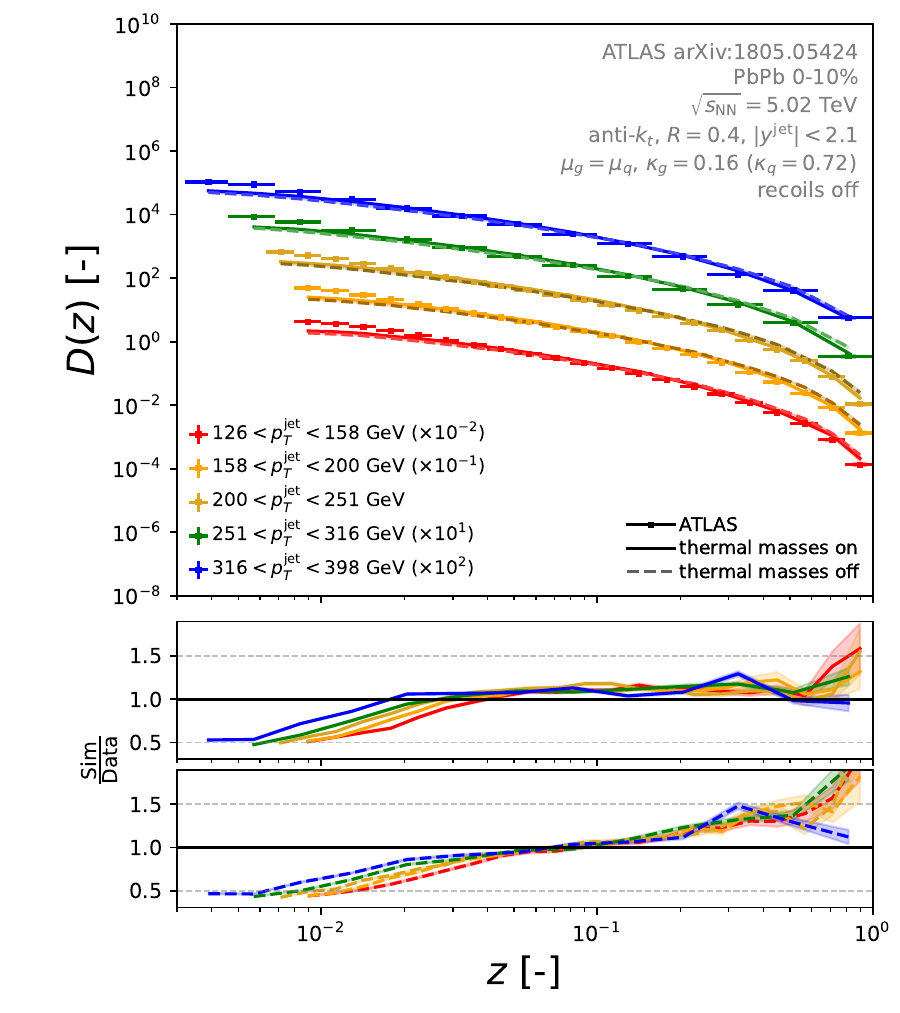}{b}
  \caption{\label{fig:hic_thermal_masses}Jet observables in 0--10\,\% Pb+Pb collisions at
  $\sqrt{s_{\rm NN}}=5.02$~TeV with the thermal masses on ($m_{\rm HTL}\neq0$) and off ($m_{\rm HTL}=0$).
  $\kappa_g=0.16$ with $\mu_q^2=\mu_g^2$, recoils off. \hicjets}
\end{figure}

The thermal masses fix how heavy the scattering centres are, and, as in the static medium benchmark of the previous subsection, they strongly affect the energy loss. With the assumption of massless medium partons, $R_{\rm AA}$ drops by a third to a half with respect to its value with the massive medium partons, as one can see in Fig.~\ref{fig:hic_thermal_masses}(a), below the experimental data points; the equivalent fractional shift of the jet $p_{\rm T}$ nearly doubles. The kinematic reason is the one given for the static medium (Sec.~\ref{sec:brick}): a heavier collision partner takes less energy for the same momentum transfer~\cite{Landau-mechanics}, while massless medium partons absorb more of the energy of the jet partons. In addition to that, non-vanishing masses reduce the density of the scattering centres at the same energy density or temperature, as shown in Eqs.~(\ref{eq:nq}) and~(\ref{eq:ng}). We note at this point that the equation of state used in the fluid-dynamic description of the medium, from which the medium temperature is taken, does not change correspondingly, which introduces some inconsistency. We acknowledge the difficulty of showing the effects of massless medium partons because rebuilding the equation of state of the medium is a tedious task.

\begin{figure}
  \centering
  \hicpanel{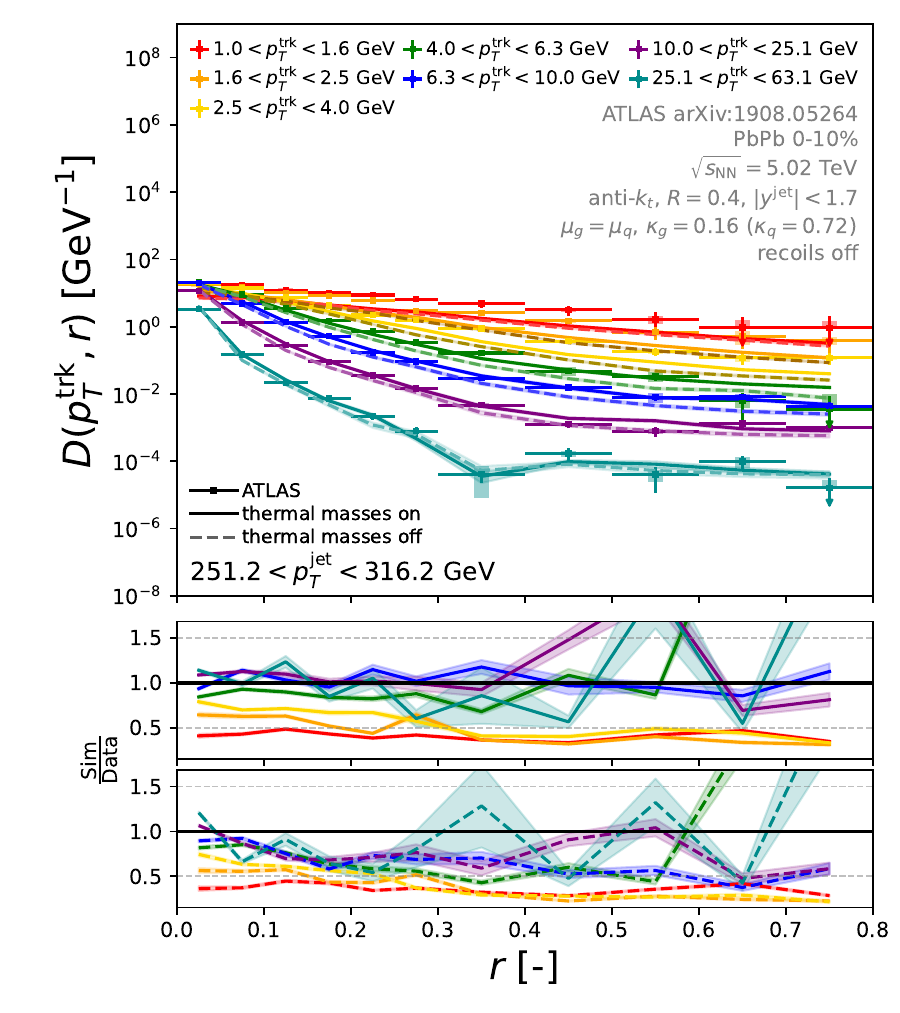}{a}\hfill
  \hicpanel{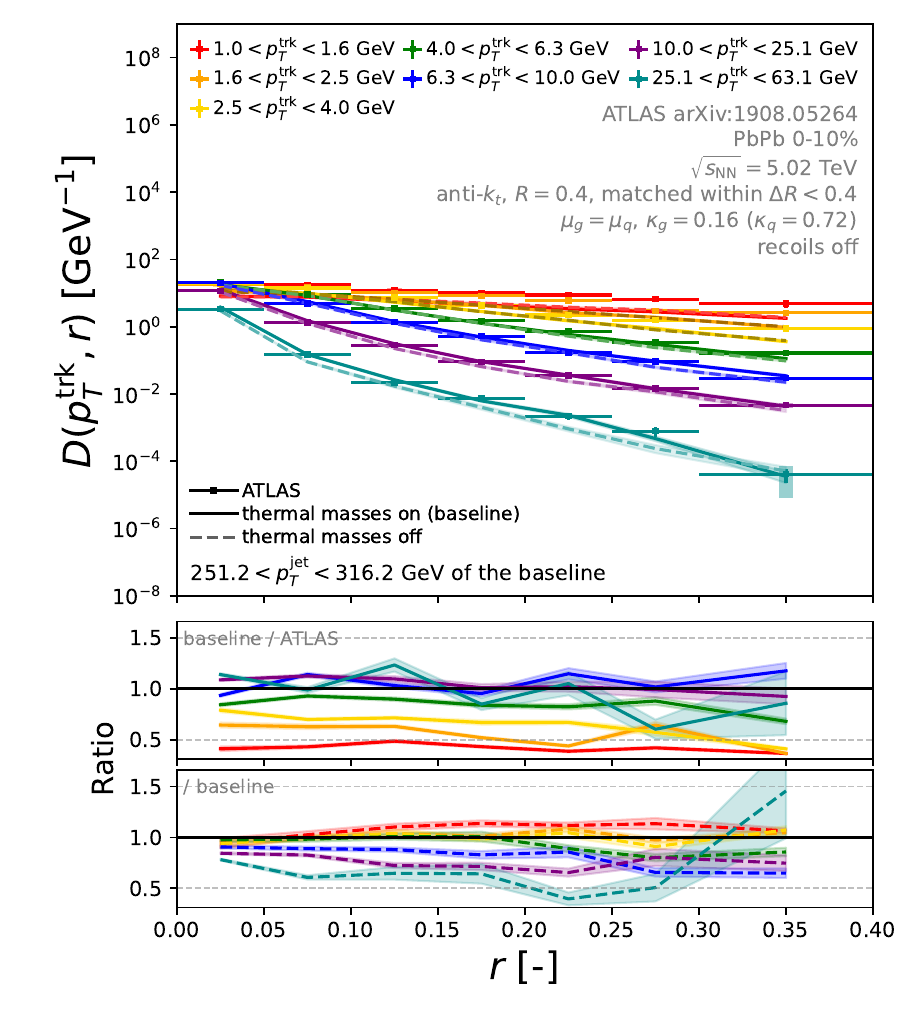}{b}
  \caption{\label{fig:hic_thermal_masses_shape}Charged-particle distributions in jets in 0--10\,\% Pb+Pb collisions at $\sqrt{s_{\rm NN}}=5.02$~TeV for the configurations of Fig.~\ref{fig:hic_thermal_masses}. \hicshapes}
\end{figure}

The fragmentation functions, Fig.~\ref{fig:hic_thermal_masses}(b), follow the migration pattern described above: with the stronger energy loss, $D(z)$ at $z>0.3$ overshoots the data by about a third, and $D(z)$ at small $z$ is smaller in all five $p_{\rm T}^{\rm jet}$ intervals. The estimate of the migration given above accounts for this increase as well. The charged-particle distributions decrease in all $p_{\rm T}^{\rm trk}$ intervals, Fig.~\ref{fig:hic_thermal_masses_shape}(a), little in the jet core and more at larger $r$ and for harder particles. This is the trend opposite to that of the recoils, and it is consistent with the selection of narrower, harder-fragmenting jets by the stronger energy loss. One can see that for the same jets - Fig.~\ref{fig:hic_thermal_masses_shape}(b) - the particles with $p_{\rm T}^{\rm trk}<4$~GeV change by less than 15\,\%, while those with $6.3<p_{\rm T}^{\rm trk}<25$~GeV decrease by about 10\,\% at the jet axis and somewhat more at larger $r$. The decrease of the soft particles in Fig.~\ref{fig:hic_thermal_masses_shape}(a) is therefore due to the selection of different jets, while the hard particles are lost from the jets themselves.

Overall, with massless medium partons, the elastic energy loss is too strong at the same regulator setting and running coupling. This hints that the thermal masses, which are part of the HTL picture of the plasma, are needed for a consistent description.
\begin{figure}
  \centering
  \hicpanel{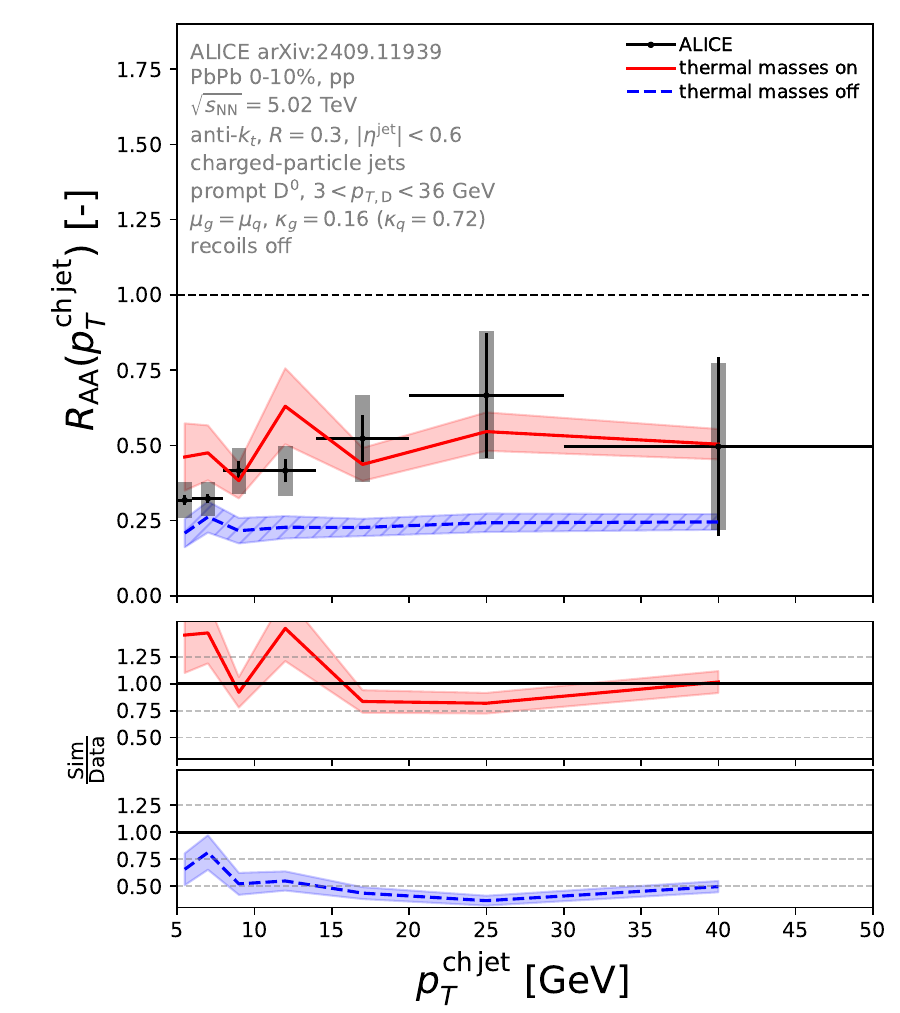}{a}\hfill
  \hicpanel{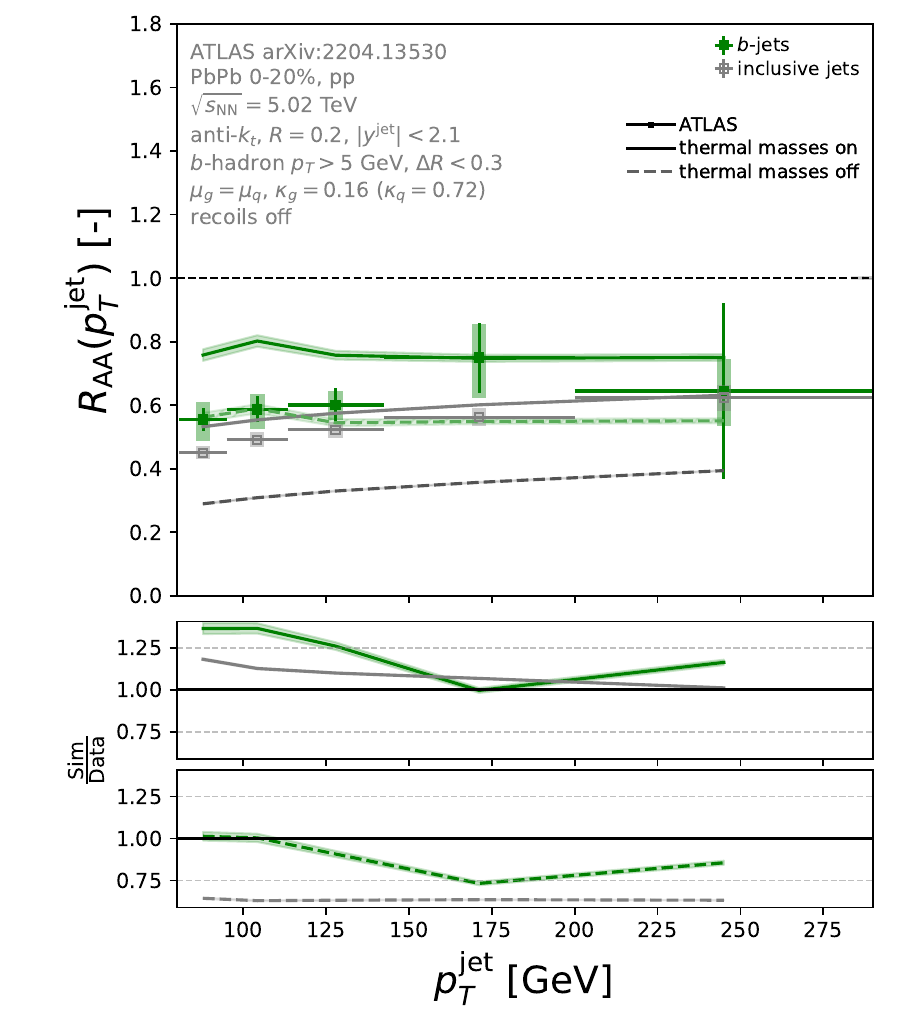}{b}
  \caption{\label{fig:hic_thermal_masses_hf}Heavy-flavour jets in Pb+Pb collisions at $\sqrt{s_{\rm NN}}=5.02$~TeV with the thermal masses on and off, as in Fig.~\ref{fig:hic_thermal_masses}.
  \hfpanelsRAA}
\end{figure}

For the suppression of D$^0$-jets and $b$-jets, as shown in Fig.~\ref{fig:hic_thermal_masses_hf}, we see the same dependence on
the mass of the medium partons (scattering centres). The reason is the same as for the energetic light-flavour
projectiles discussed above. With massless medium partons, energetic projectiles (gluons as well as light and heavy
quarks) lose more energy for two reasons. First, the density of scattering centres is higher at the same temperature,
so collisions are more frequent. Second, one can show that for a given momentum transfer $q_{\rm T}$, the energy passed
to the struck parton is, on average, $q_{\rm T}^2/(2\langle E_{\rm med}\rangle)$. At the same medium temperature (with
the same note as above), massless partons carry less average energy; therefore, each collision costs the projectile
more energy. The first effect increases both the rate and $\hat q$, whereas the second acts only on the energy loss.

Fig.~\ref{fig:hic_thermal_masses_hf}(b) shows the nuclear modification factors of $b$-jets and inclusive jets
themselves. Without the thermal masses, $R_{\rm AA}^{b\text{-jet}}$ decreases from 0.75--0.80 to 0.54--0.59 and
$R_{\rm AA}^{\rm jet}$ from 0.53--0.63 to 0.29--0.39. With the thermal masses, the $R_{\rm AA}^{\rm jet}$ of the $R=0.2$ inclusive jets lies above the ATLAS data at low $p_{\rm T}^{\rm jet}$ and reaches agreement at $p_{\rm T}^{\rm jet}\approx250$~GeV, whereas the $R=0.4$ jets in 0--10\,\% collisions (Fig.~\ref{fig:hic_thermal_masses}(a)) agree with the data from $p_{\rm T}^{\rm jet}=100$~GeV on. The ratio $R_{\rm AA}^{b\text{-jet}}/R_{\rm AA}^{\rm jet}$ grows from 1.2--1.45 to
1.4--1.95, which, as for the regulator, reflects mostly the larger overall energy loss. The response specific to $b$-jets is measured by $\rho\equiv\ln R_{\rm AA}^{b\text{-jet}}/\ln R_{\rm AA}^{\rm jet}\approx\epsilon_b/\epsilon_{\rm jet}$, previously introduced for regulator comparison.
When averaged over the five $p_{\rm T}^{\rm jet}$ intervals, $\rho$ is 0.50 with the
thermal masses and increases by $0.031\pm0.014$ without them. Switching
the thermal masses off increases $-\ln R_{\rm AA}$ by a factor of about 2.1 for $b$-jets and 2.0 for inclusive jets.
The $b$-jets thus respond slightly more to the thermal masses than inclusive jets, and not less, as the almost unchanged
mass of the $b$ quark might suggest (Fig.~\ref{fig:masses}: the asymptotic mass shifts the mass of a $b$ quark by only about 1\,\%). The flavour of the leading parton alone does not explain this. In the static medium, switching the thermal masses off
increases the initial energy-loss rate of a bottom quark by a factor of 1.5 at $E_a=10$~GeV, 2.0 at 100~GeV, and 2.1 at
200~GeV, but this factor always stays below that of the gluon and the light quark. If the jets lost energy as their leading partons do, $\rho$ would therefore decrease without the thermal masses, $\Delta\rho<0$, opposite to the simulation. The factor, however, grows with
 energy for all partons, and the energy loss of a $b$-jet is concentrated on the energetic $b$ quark, whose shower
is suppressed by the dead cone, while an inclusive jet loses a larger part of its energy through the softer partons of
its shower, for which the factor is smaller. Neither the ratio $R_{\rm AA}^{b\text{-jet}}/R_{\rm AA}^{\rm jet}$ nor the ratio of the logarithms $\rho$ therefore reflects the energy loss of the leading parton alone; both depend on the parton composition of the whole jet.

\section{Conclusions}\label{sec:conclusion}

We have presented a Monte Carlo procedure for collisional energy loss of gluons, light, and heavy quarks in the QGP medium, built as one of the blocks of a jet energy loss framework. The complete set of LO $2\to2$ processes is evaluated with regularised massless matrix elements, which makes it possible to sample the scatterings ``on the fly'', without precalculated rate tables, and with the exact kinematics of the thermal masses of the plasma partons, the asymptotic masses of the jet partons, and the vacuum masses of the heavy quarks. The scatterings are interleaved with a $k_{\rm T}$-ordered vacuum-like shower evolved in space-time, and the struck medium partons are followed as recoils, with exact four-momentum conservation through the bookkeeping of holes and thermal neutralisers.

For a single parton in a static medium at $T=0.3$~GeV, the model shows the expected features of incoherent elastic energy loss: a constant energy loss rate as long as the parton keeps most of its energy; a mean squared transverse momentum that grows linearly in time, with the slope given by $\hat q$; an absolute energy loss that grows only logarithmically with energy; and the colour factor $C_A/C_F$ between gluons and quarks. The regulator is the largest source of uncertainty, with the energy loss changing by a factor of about 2 between the $\kappa_g=0.16$ and $\kappa_g=1.0$ settings. Heavy quarks broaden almost like light quarks while losing less energy, a bottom quark of 10~GeV losing less than half of the energy of a light quark. Both observations have the same origin, already contained in the non-relativistic kinematics of elastic collisions: a heavy collision partner exchanges momentum but little energy. The values of $\hat q/T^3$ for $\kappa_g=1.0$ with thermal masses are consistent with those extracted by the JET collaboration at $E_a=10$~GeV, and somewhat above those of the elastic part of LBT; at 100~GeV the elastic $\hat q$, with its logarithmic growth, manages to exceed the values extracted with radiative energy-loss models.

In Pb+Pb collisions at $\sqrt{s_{\rm NN}}=5.02$~TeV, the jet $R_{\rm AA}$ measured by ATLAS is reproduced for $p_{\rm T}^{\rm jet}=100$--800~GeV in one scenario by collisional energy loss \textit{alone}, with $\kappa_g=0.16$ thermal masses of medium partons and no medium recoils. This result has to be read together with its conditions: a running coupling in the plasma which can become large ($\alpha_s$ ranging from 0.4 up to 0.7 at $T_c$), and no medium response, so that all energy given to the medium is lost by the jet. The recoils raise $R_{\rm AA}$ by about 15--20\,\%, and with massless medium partons, the suppression becomes too strong. Similar observations were made in the transport model AMPT with elastic scatterings~\cite{Luo:2021hoo} and with elastic and radiative processes~\cite{Maity:2025zvz}. The substructure observables, and fragmentation functions in particular, are more selective. Their high-$z$ part follows, in every $p_{\rm T}^{\rm jet}$ interval and for every pair of configurations, the energy loss of the configuration, which we interpret as the migration of jets between the fixed $p_{\rm T}^{\rm jet}$ intervals together with the selection of jets with a hard fragmentation, in line with Ref.~\cite{Spousta:2015fca}. Without recoils, the simulation underestimates the soft particles in both the fragmentation functions and the radial
distributions of charged particles: the deficit sets in below $p_{\rm T}\approx4$--6~GeV and reaches about half for
$p_{\rm T}\lesssim2.5$~GeV. The recoil partons fill this deficit, mostly at larger distances from the jet axis, which is the signature of elastic scatterings with recoils seen also in LBT~\cite{He:2015pra} and AMPT~\cite{Luo:2021hoo,Maity:2025zvz}; calculations in which the collisional energy loss is a drag without recoils instead find a narrowing of the jets~\cite{Chang:2016gjp}. The soft particles at large distances that remain missing call for the response of the medium, which requires event-by-event hydrodynamics with the jet energy loss as a source.

Heavy-flavour-tagged jets follow the same pattern. D$^0$-tagged jets depend on the regulator and the thermal masses in the same way as inclusive jets, and the ALICE data are again consistent with $\kappa_g=0.16$ without recoils. The $b$-jets are less suppressed than inclusive jets in every configuration. Their ratio $R_{\rm AA}^{b\text{-jet}}/R_{\rm AA}^{\rm jet}$ moves further from unity whenever the overall energy loss grows because its logarithm is proportional to the difference of the fractional energy losses, whereas the ratio of the logarithms $\rho$ does not change with the regulator and grows only slightly without the thermal masses. This difference is set by the parton composition of the whole jet, not by the flavour of the leading parton alone.

Calculations of reconstructed-jet observables with only collisional energy loss are scarce, and for heavy-flavour-tagged jets, the collisional energy loss has so far been shown only as one component of models that include radiation, for the suppression of $b$-tagged jets reconstructed from partons~\cite{Senzel:2016qau} or for the distributions of heavy-flavour hadrons and splittings in jets~\cite{Wang:2019xey,Liu:2022kzv}. A recent calculation of $b$-jet suppression without medium-induced radiation uses strongly coupled, holographic energy loss instead of perturbative scatterings~\cite{Beraudo:2025nvq}. Since the present model treats gluons, light, and heavy quarks with the same matrix elements, inside the same shower and with the same recoils, it can provide the collisional energy loss baseline for heavy-flavour-tagged jets as well, and the analytic estimate that the collisional energy loss outside a wide jet cone may exceed the radiative one~\cite{Djordjevic:2026udm} makes such a baseline quite relevant for jet observables. The next steps are medium-induced radiation, built on the same time steps as the elastic scatterings and the shower, which will be presented in an upcoming publication, and the response of the medium in event-by-event hydrodynamics.

\acknowledgments{The authors were supported by the Czech Science Foundation, under contract No.~25-16877S. Computational resources were provided by the e-INFRA CZ project (ID: 90254), supported by the Ministry of Education, Youth and Sports of the Czech Republic.}

\appendix
\section{Mass scales}\label{app:masses}
\begin{figure}
  \centering
  \figpanel[0.6]{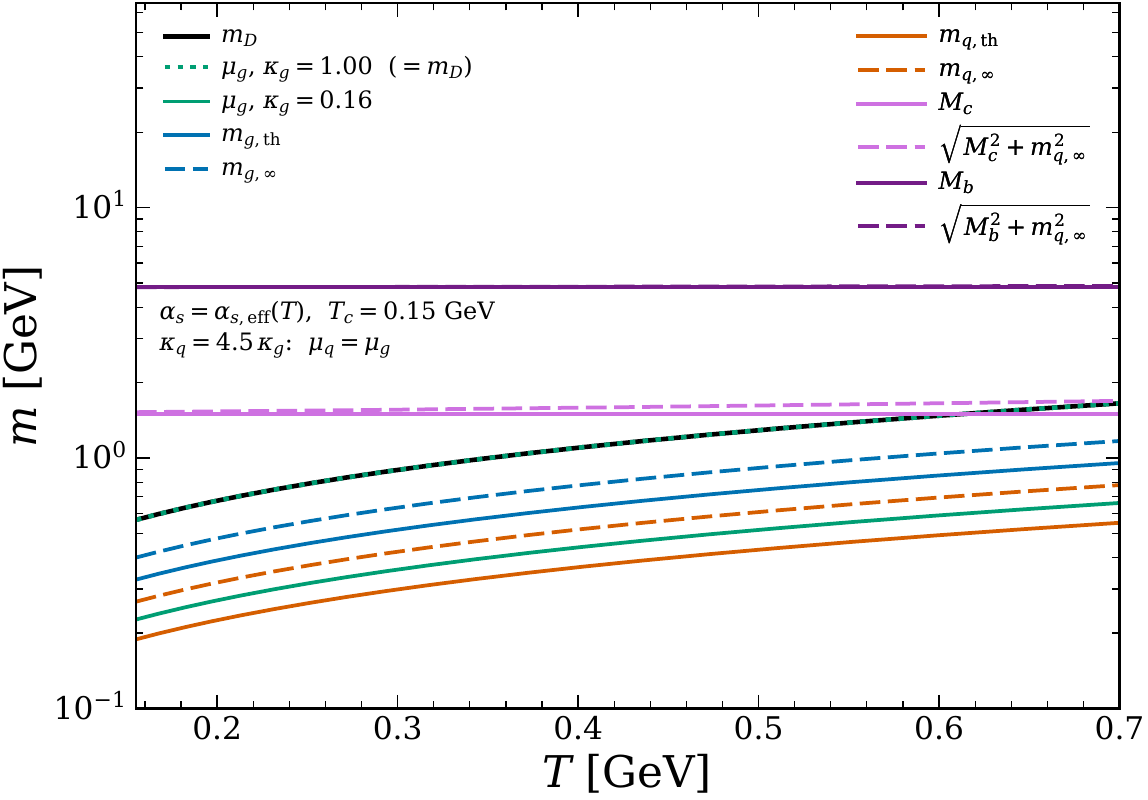}{}
  \caption{\label{fig:masses}The mass scales of the model as functions of $T$: the Debye mass $m_D$,
  Eq.~(\ref{eq:debye}), the thermal masses $m_{q,\rm th}$ and $m_{g,\rm th}$, Eqs.~(\ref{eq:mqth})
  and~(\ref{eq:mgth}), the asymptotic masses $m_{q,\infty}$ and $m_{g,\infty}$, Eqs.~(\ref{eq:mqasym})
  and~(\ref{eq:mgasym}), the vacuum heavy-quark masses $M_c$ and $M_b$ together with the masses
  $\sqrt{M_Q^2+m_{q,\infty}^2}$ the heavy jet partons carry, and the gluon regulator $\mu_g$, Eq.~(\ref{eq:mug}), for
  $\kappa_g=1.0$ (where $\mu_g=m_D$) and $\kappa_g=0.16$. With $\kappa_q=4.5\,\kappa_g$, $\mu_q=\mu_g$.
  $\alpha_s$ is that of Eq.~(\ref{eq:alphas}) with $T_c=0.15$~GeV.}
\end{figure}

Figure~\ref{fig:masses} shows the mass scales of Sec.~\ref{sec:masses} as functions of the temperature, with the
running coupling of Eq.~(\ref{eq:alphas}). The thermal and asymptotic masses are of the same order as the regulator
$\mu_g$, so both the in-medium masses and the regulator shape the soft region of the scatterings. For a charm quark, the asymptotic
mass raises the mass by up to $13\,\%$ at $T=0.7$~GeV; for a bottom quark, the
shift is about $1\,\%$.

\section{Squared matrix elements}\label{app:mesq}
\begin{table}
\caption{\label{tab:mesq}Spin- and colour-averaged squared matrix elements
for the $2\to2$ partonic processes, with $g_s^4=16\pi^2\alpha_s^2$. For the light processes all legs are massless and
$\hat s+\hat t+\hat u=0$~\cite{Combridge:1977dm,Cutler:1977qm}. For the heavy-quark pair processes the incoming legs are massless,
$\tau_1=(M_Q^2-\hat t)/\hat s$, $\tau_2=(M_Q^2-\hat u)/\hat s$ and $\rho=4M_Q^2/\hat s$~\cite{Combridge:1978kx}.
The scattering of a heavy quark, $Qg\to Qg$ and $Qq\to Qq$, is related to these by crossing and is given with its
regulators in Appendices~\ref{app:QgQg} and~\ref{app:QqQq}.}
\begin{ruledtabular}
\begin{tabular}{ll}
$ab\to cd$ & $\overline{|\mathcal{M}|^2}_{ab\to cd}$ \\ \hline
$gg\to gg$ &
$\frac{9}{2} g_s^4\left(3-\frac{\hat{u}\hat{t}}{\hat{s}^2}-\frac{\hat{u}\hat{s}}{\hat{t}^2}-\frac{\hat{s}\hat{t}}{\hat{u}^2}\right)$ \\[4pt]
$gg\to q\bar{q}$ &
$\frac{3}{8} g_s^4\left(\frac{4}{9} \frac{\hat{t}^2+\hat{u}^2}{\hat{t}\hat{u}}-\frac{\hat{t}^2+\hat{u}^2}{\hat{s}^2}\right)$ \\[4pt]
$gq\to gq$, $g\bar{q}\to g\bar{q}$ &
$g_s^4\left(\frac{\hat{s}^2+\hat{u}^2}{\hat{t}^2}-\frac{4}{9} \frac{\hat{s}^2+\hat{u}^2}{\hat{s}\hat{u}}\right)$ \\[4pt]
$q_iq_j\to q_iq_j$, $q_i\bar{q}_j\to q_i\bar{q}_j$, $\bar{q}_iq_j \to \bar{q}_iq_j$, $\bar{q}_i\bar{q}_j\to \bar{q}_i\bar{q}_j$ &
$\frac{4}{9} g_s^4 \frac{\hat{s}^2+\hat{u}^2}{\hat{t}^2}$ \\[4pt]
$q_iq_i\to q_iq_i$, $\bar{q}_i\bar{q}_i\to \bar{q}_i\bar{q}_i$ &
$\frac{4}{9} g_s^4\left(\frac{\hat{s}^2+\hat{u}^2}{\hat{t}^2}+\frac{\hat{s}^2+\hat{t}^2}{\hat{u}^2}-\frac{2}{3} \frac{\hat{s}^2}{\hat{t}\hat{u}}\right)$ \\[4pt]
$q_i\bar{q}_i\to q_j\bar{q}_j$ &
$\frac{4}{9} g_s^4 \frac{\hat{t}^2+\hat{u}^2}{\hat{s}^2}$ \\[4pt]
$q_i\bar{q}_i\to q_i\bar{q}_i$ &
$\frac{4}{9} g_s^4\left(\frac{\hat{s}^2+\hat{u}^2}{\hat{t}^2}+\frac{\hat{t}^2+\hat{u}^2}{\hat{s}^2}-\frac{2}{3} \frac{\hat{u}^2}{\hat{s}\hat{t}}\right)$ \\[4pt]
$q_i\bar{q}_i\to gg$ &
$\frac{8}{3} g_s^4\left(\frac{4}{9} \frac{\hat{t}^2+\hat{u}^2}{\hat{t}\hat{u}}-\frac{\hat{t}^2+\hat{u}^2}{\hat{s}^2}\right)$ \\[4pt]
$gg\to Q\bar{Q}$ &
$g_s^4\left(\frac{1}{6\tau_1\tau_2}-\frac{3}{8}\right)\left(\tau_1^2+\tau_2^2+\rho-\frac{\rho^2}{4\tau_1\tau_2}\right)$ \\[4pt]
$q_i\bar{q}_i\to Q\bar{Q}$ &
$\frac{4}{9} g_s^4\left(\tau_1^2+\tau_2^2+\frac{\rho}{2}\right)$ \\
\end{tabular}
\end{ruledtabular}
\end{table}
\section{Regularised matrix elements, cross-sections and \texorpdfstring{$J$}{J} functions}\label{app:closedforms}
\allowdisplaybreaks
For every process the regularised squared matrix element is written as a constant times a function of the
Mandelstam variables,
\begin{equation}
  \Msqreg^{\,ab\to cd}(\hat s,\hat t)\eq P^{ab\to cd}\,\alpha_s^{2}\,F^{ab\to cd}(\hat s,\hat t) ,
  \label{eq:MPF}
\end{equation}
and we give $F$, its indefinite $\hat t$ integral and the indefinite $\hat s$ integral, with the measure $\dd\hat s/\hat s$, of its difference across the
massless window,
\begin{align}
  S^{ab\to cd}(\hat s,\hat t)&\eq\int\!\dd\hat t\;F^{ab\to cd}(\hat s,\hat t) ,\label{eq:S}\\
  \mathcal{G}^{ab\to cd}(\hat s)&\eq\int\!\frac{\dd\hat s}{\hat s}\,
  \Bigl[S^{ab\to cd}(\hat s,0)-S^{ab\to cd}(\hat s,-\hat s)\Bigr] .
  \label{eq:SG}
\end{align}
The cross-section of Eq.~(\ref{eq:sigmadef}) of the heavy-flavour processes and the function $J$ of
Eq.~(\ref{eq:Jmassless}) are then
\begin{align}
  \hat\sigma^{ab\to cd}(\hat s)&\eq\frac{P^{ab\to cd}\,\alpha_s^{2}}{16\pi\,\lambda(\hat s,m_a^{2},m_b^{2})}
  \Bigl[S^{ab\to cd}(\hat s,\hat t_+)-S^{ab\to cd}(\hat s,\hat t_-)\Bigr] ,
  \label{eq:sigmaS}\\
  J^{ab\to cd}&\eq\frac{P^{ab\to cd}\,\alpha_s^{2}}{(\dcd)\,16\pi}
  \Bigl[\mathcal{G}^{ab\to cd}(\hat s_+)-\mathcal{G}^{ab\to cd}(\hat s_-)\Bigr] .
  \label{eq:JG}
\end{align}
$J$ keeps the symmetry factor: for identical outgoing partons, $\Msqreg$ is symmetric under $\hat t\leftrightarrow\hat u$,
so that with $g(x)+g(1-x)=1$ the single copy of Eq.~(\ref{eq:sigmadef}) integrates to half of $\Msqreg$ in the massless
limit.
For the processes with massless external legs, Eq.~(\ref{eq:sigmadef}) also requires the antiderivative of the first
term of Eq.~(\ref{eq:copies}), $S_g^{ab\to cd}(\hat s,\hat t)=\int\dd\hat t\,F^{ab\to cd}(\hat s,\hat t)\,g(-\hat t/\hat s)$. Its
integrand is $F$ multiplied by a cubic polynomial in $\hat t$, i.e., a polynomial in $\hat t$ plus single and double poles at
the propagators of $F$, so $S_g$ contains only powers and logarithms; its coefficients are generated from $F$ and are not
listed here. The second term integrates to $S-S_g$, and
\begin{equation}
  \hat\sigma^{ab\to cd}(\hat s)\eq\frac{P^{ab\to cd}\,\alpha_s^{2}}{16\pi\,\lambda(\hat s,m_a^{2},m_b^{2})}
  \Bigl[S_g\Big|_{\hat t_{t,-}}^{\hat t_{t,+}}+(1-\delta_{cd})\,\bigl(S-S_g\bigr)\Big|_{\hat t_{u,-}}^{\hat t_{u,+}}\Bigr] ,
  \label{eq:sigmaSg}
\end{equation}
where $S$ and $S_g$ are evaluated at $\hat s_{\rm red}$, $\hat t_{t,\pm}$ and $\hat t_{u,\pm}$ are the boundaries $\hat t_\pm$ shifted according to
Eq.~(\ref{eq:tu}), and both intervals are restricted to $[-\hat s_{\rm red},0]$.
The massless $F$, $S$ and $\mathcal G$ below are written in $\hat s$; in the simulation, they are evaluated at
$\hat s_{\rm red}$ of Eq.~(\ref{eq:sred}), and the $\hat s_\pm$ of $J$ are replaced by $\hat s_{{\rm red},\pm}$. $Qg\to Qg$ and $Qq\to Qq$ are evaluated at $\hat s-m_b^2$, and the pair processes of
Appendices~\ref{app:ggQQ} and~\ref{app:iiQQ} at $\hat s_{\rm red}$, as described there.
We abbreviate the sums of the two regularised propagators of a process,
\begin{equation}
  W_g\eq2\mu_g^2+\hat s ,\qquad W_q\eq2\mu_q^2+\hat s ,\qquad W_{gq}\eq\mu_g^2+\mu_q^2+\hat s ,
  \label{eq:W}
\end{equation}
and write $d_A\equiv C_A^2-1$ for the number of gluon colours.

\subsection{\texorpdfstring{$gg\to gg$}{gg -> gg}}
\begin{equation}
  P^{gg\to gg}\eq\frac{8\pi^{2}C_A^{2}}{d_A^{2}} ,\qquad \delta_{cd}\eq1 ,
\end{equation}
\begin{align}
  F^{gg\to gg}(\hat s,\hat t)&\eq\frac{1}{\hat s^{2}\bigl(\mu_g^2-\hat t\bigr)^{2}\bigl(\mu_g^2+\hat s+\hat t\bigr)^{2}}
  \Bigl[2C_AC_F\bigl(8\hat s^{6}+24\hat s^{5}\hat t+47\hat s^{4}\hat t^{2}+120\hat s^{3}\hat t^{3} \notag\\
  &\qquad+233\hat s^{2}\hat t^{4}+198\hat s\hat t^{5}+62\hat t^{6}\bigr) \notag\\
  &\qquad+d_A\,\hat t^{2}(\hat s+\hat t)^{2}\bigl(\hat s^{2}-66\hat s\hat t-54\hat t^{2}\bigr)\Bigr] ,
  \label{eq:gggg_F}
\end{align}
\begin{align}
  S^{gg\to gg}(\hat s,\hat t)&\eq-\frac{24}{\hat s}\bigl[d_A-2C_AC_F\bigr]\mu_g^2\bigl(\mu_g^2+\hat s\bigr)
  \ln\bigl(\mu_g^2+\hat s+\hat t\bigr) \notag\\
  &\quad-\frac{2}{\hat s^{2}W_g^{3}}\ln\!\left(\frac{\mu_g^2-\hat t}{\mu_g^2+\hat s+\hat t}\right)
  \Bigl[10\bigl(27d_A-62C_AC_F\bigr)\mu_g^{12} \notag\\
  &\qquad+6\bigl(143d_A-326C_AC_F\bigr)\hat s\mu_g^{10}
  +6\bigl(165d_A-398C_AC_F\bigr)\hat s^2\mu_g^8 \notag\\
  &\qquad+2\bigl(249d_A-706C_AC_F\bigr)\hat s^3\mu_g^6
  +\bigl(95d_A-454C_AC_F\bigr)\hat s^4\mu_g^4 \notag\\
  &\qquad-\bigl(d_A+94C_AC_F\bigr)\hat s^5\mu_g^2-8C_AC_F\hat s^6\Bigr] \notag\\
  &\quad+\frac{1}{3\hat s^{2}W_g^{2}\bigl(\mu_g^2-\hat t\bigr)\bigl(\mu_g^2+\hat s+\hat t\bigr)}
  \Bigl\{W_g^{2}\Bigl[2\bigl(27d_A-62C_AC_F\bigr)\hat t^5 \notag\\
  &\qquad+\bigl(153d_A-346C_AC_F\bigr)\hat s\hat t^4
  +2\Bigl(3d_A\bigl(45\mu_g^4+45\hat s\mu_g^2+16\hat s^2\bigr) \notag\\
  &\qquad-10C_AC_F\bigl(31\mu_g^4+31\hat s\mu_g^2+18\hat s^2\bigr)\Bigr)\hat t^3
  +3\hat s\Bigl(d_A\bigl(75\mu_g^4+75\hat s\mu_g^2-\hat s^2\bigr) \notag\\
  &\qquad-2C_AC_F\bigl(87\mu_g^4+87\hat s\mu_g^2+23\hat s^2\bigr)\Bigr)\hat t^2\Bigr]
  -3\hat t\Bigl[d_A\bigl(540\mu_g^{12}+1620\hat s\mu_g^{10} \notag\\
  &\qquad+1710\hat s^2\mu_g^8+720\hat s^3\mu_g^6+89\hat s^4\mu_g^4-\hat s^5\mu_g^2\bigr) \notag\\
  &\qquad-2C_AC_F\bigl(620\mu_g^{12}+1860\hat s\mu_g^{10}+2110\hat s^2\mu_g^8+1120\hat s^3\mu_g^6 \notag\\
  &\qquad+321\hat s^4\mu_g^4+71\hat s^5\mu_g^2+16\hat s^6\bigr)\Bigr] \notag\\
  &\qquad-3\hat s\Bigl[d_A\bigl(78\mu_g^{12}+234\hat s\mu_g^{10}+233\hat s^2\mu_g^8+76\hat s^3\mu_g^6
  -\hat s^4\mu_g^4\bigr) \notag\\
  &\qquad-2C_AC_F\bigl(86\mu_g^{12}+258\hat s\mu_g^{10}+281\hat s^2\mu_g^8+132\hat s^3\mu_g^6
  +47\hat s^4\mu_g^4 \notag\\
  &\qquad+24\hat s^5\mu_g^2+8\hat s^6\bigr)\Bigr]\Bigr\} ,
  \label{eq:gggg_S}
\end{align}
\begin{align}
  \mathcal{G}^{gg\to gg}(\hat s)&\eq-6\bigl[5d_A-24C_AC_F\bigr]\mu_g^2\Li\!\left(-\frac{\hat s}{\mu_g^2}\right) \notag\\
  &\quad-2\bigl[29d_A-4C_AC_F\bigr]\mu_g^2\left[\Li\!\left(-1-\frac{\hat s}{\mu_g^2}\right)
  +\ln\!\left(1+\frac{\hat s}{\mu_g^2}\right)\ln\!\left(2+\frac{\hat s}{\mu_g^2}\right)\right] \notag\\
  &\quad+\frac{1}{3\hat s\mu_g^2W_g}\Bigl[15\bigl(27d_A-62C_AC_F\bigr)\mu_g^8 \notag\\
  &\qquad+6\Bigl((5\pi^2+44)d_A-(24\pi^2+44)C_AC_F\Bigr)\hat s\mu_g^6 \notag\\
  &\qquad+\Bigl((15\pi^2+96)d_A-(72\pi^2+112)C_AC_F\Bigr)\hat s^2\mu_g^4 \notag\\
  &\qquad+8\bigl(6d_A+5C_AC_F\bigr)\hat s^3\mu_g^2+48C_AC_F\hat s^4\Bigr] \notag\\
  &\quad-\frac{2}{\hat s^{2}W_g^{2}}\ln\!\left(1+\frac{\hat s}{\mu_g^2}\right)
  \Bigl[5\bigl(27d_A-62C_AC_F\bigr)\mu_g^8\bigl(\mu_g^2+4\hat s\bigr) \notag\\
  &\qquad+6\bigl(113d_A-288C_AC_F\bigr)\hat s^2\mu_g^6
  +4\bigl(80d_A-239C_AC_F\bigr)\hat s^3\mu_g^4 \notag\\
  &\qquad+\bigl(47d_A-158C_AC_F\bigr)\hat s^4\mu_g^2+16C_AC_F\hat s^5\Bigr] .
  \label{eq:gggg_G}
\end{align}

\subsection{\texorpdfstring{$gq\to gq$}{gq -> gq}}
\begin{equation}
  P^{gq\to gq}\eq\frac{8\pi^{2}}{C_A^{2}} ,\qquad \delta_{cd}\eq0 ,
\end{equation}
\begin{equation}
  F^{gq\to gq}(\hat s,\hat t)\eq\frac{\bigl(2\hat s^2+2\hat s\hat t+\hat t^2\bigr)
  \bigl[C_A^2\bigl(2\hat s^2+2\hat s\hat t+\hat t^2\bigr)-\hat t^2\bigr]}
  {\hat s\bigl(\mu_g^2-\hat t\bigr)^{2}\bigl(\mu_q^2+\hat s+\hat t\bigr)} ,
  \label{eq:qgqg_F}
\end{equation}
\begin{align}
  S^{gq\to gq}(\hat s,\hat t)&\eq\frac{1}{2\hat s\bigl(\mu_g^2-\hat t\bigr)W_{gq}}
  \Bigl\{-d_AW_{gq}\hat t^3 \notag\\
  &\qquad-W_{gq}\bigl[d_A\bigl(3\mu_g^2-2\mu_q^2+6\hat s\bigr)+4\hat s\bigr]\hat t^2 \notag\\
  &\qquad+2\mu_g^2W_{gq}\bigl[d_A\bigl(2\mu_g^2-\mu_q^2+3\hat s\bigr)+2\hat s\bigr]\hat t \notag\\
  &\qquad+2\bigl(\mu_g^4+2\hat s\mu_g^2+2\hat s^2\bigr)
  \bigl[d_A\bigl(\mu_g^4+2\hat s\mu_g^2+2\hat s^2\bigr)+2\hat s\bigl(\mu_g^2+\hat s\bigr)\bigr]\Bigr\} \notag\\
  &\quad+\frac{1}{\hat s}\Bigl[d_A\bigl(3\mu_g^4-2\mu_g^2\mu_q^2+\mu_q^4+6\hat s\mu_g^2-2\hat s\mu_q^2+5\hat s^2\bigr) \notag\\
  &\qquad+2\hat s\bigl(2\mu_g^2-\mu_q^2+2\hat s\bigr)\Bigr]\ln\bigl(\mu_q^2+\hat s+\hat t\bigr)
  +\frac{1}{\hat sW_{gq}^{2}}\ln\!\left(\frac{\mu_g^2-\hat t}{\mu_q^2+\hat s+\hat t}\right) \notag\\
  &\qquad\times\Bigl[d_A\bigl(\mu_g^4+2\hat s\mu_g^2+2\hat s^2\bigr)
  \bigl(3\mu_g^4+4\mu_g^2\mu_q^2+6\hat s\mu_g^2+4\hat s\mu_q^2+2\hat s^2\bigr) \notag\\
  &\qquad+2\hat s\bigl(2\mu_g^6+3\mu_g^4\mu_q^2+6\hat s\mu_g^4+6\hat s\mu_g^2\mu_q^2+6\hat s^2\mu_g^2
  +4\hat s^2\mu_q^2+2\hat s^3\bigr)\Bigr] ,
  \label{eq:qgqg_S}
\end{align}
\begin{align}
  \mathcal{G}^{gq\to gq}(\hat s)&\eq\frac{2\mu_q^6\bigl(\mu_g^2+C_A^2\mu_q^2\bigr)}{\bigl(\mu_g^2+\mu_q^2\bigr)^3}
  \Li\!\left(-\frac{\hat s}{\mu_q^2}\right) \notag\\
  &\quad+\frac{2\mu_g^4}{\bigl(\mu_g^2+\mu_q^2\bigr)^3}\Li\!\left(-\frac{\hat s}{\mu_g^2}\right)
  \Bigl[d_A\bigl(3\mu_g^4+8\mu_g^2\mu_q^2+6\mu_q^4\bigr) \notag\\
  &\qquad+\bigl(\mu_g^2+\mu_q^2\bigr)\bigl(2\mu_g^2+3\mu_q^2\bigr)\Bigr] \notag\\
  &\quad-\frac{2\mu_g^2\bigl(\mu_g^2+2\mu_q^2\bigr)}{\bigl(\mu_g^2+\mu_q^2\bigr)^3}
  \Bigl[d_A\bigl(\mu_g^4+2\mu_g^2\mu_q^2+2\mu_q^4\bigr)+\mu_q^2\bigl(\mu_g^2+\mu_q^2\bigr)\Bigr] \notag\\
  &\qquad\times\Biggl[\Li\!\left(-\frac{\mu_g^2+\hat s}{\mu_q^2}\right)+\Li\!\left(-\frac{\mu_q^2+\hat s}{\mu_g^2}\right)
  +\ln\!\left(\frac{\mu_g^2}{\mu_q^2}\right)\ln\!\left(\frac{\bigl(\mu_g^2+\hat s\bigr)W_{gq}}{\mu_g^4}\right) \notag\\
  &\qquad+\ln\!\left(\frac{W_{gq}}{\mu_g^2}\right)
  \ln\!\left(\frac{\bigl(\mu_g^2+\hat s\bigr)\bigl(\mu_q^2+\hat s\bigr)}{\mu_g^4}\right)\Biggr] \notag\\
  &\quad+\frac{\hat s}{2\mu_g^2}\Bigl[C_A^2\bigl(11\mu_g^2-8\mu_q^2+4\hat s\bigr)+\mu_g^2\Bigr] \notag\\
  &\quad+\frac{d_A}{\hat s\bigl(\mu_g^2+\mu_q^2\bigr)^{2}W_{gq}}\ln\!\left(1+\frac{\hat s}{\mu_g^2}\right)
  \Bigl[3\mu_g^{10}+\bigl(7\mu_q^2+3\hat s\bigr)\mu_g^8 \notag\\
  &\qquad+\bigl(4\mu_q^4+4\hat s\mu_q^2-3\hat s^2\bigr)\mu_g^6
  -\hat s\bigl(\mu_q^4+9\hat s\mu_q^2+4\hat s^2\bigr)\mu_g^4 \notag\\
  &\qquad-8\hat s^2\mu_q^2\bigl(\mu_q^2+\hat s\bigr)\mu_g^2-4\hat s^3\mu_q^4\Bigr]
  -\frac{2\bigl(\mu_g^2+\hat s\bigr)}{\bigl(\mu_g^2+\mu_q^2\bigr)W_{gq}}\ln\!\left(1+\frac{\hat s}{\mu_g^2}\right) \notag\\
  &\qquad\times\Bigl[\mu_g^4+2\mu_g^2\mu_q^2+2\hat s\mu_g^2+2\hat s\mu_q^2\Bigr]
  +\frac{d_A}{\hat s\mu_g^2\bigl(\mu_g^2+\mu_q^2\bigr)^{2}W_{gq}}
  \ln\!\left(\frac{\mu_g^4}{\mu_q^2\bigl(\mu_q^2+\hat s\bigr)}\right) \notag\\
  &\qquad\times\Bigl[\hat s\mu_g^{10}+\hat s\bigl(3\hat s+10\mu_q^2\bigr)\mu_g^8
  +\hat s\bigl(\hat s^2+15\hat s\mu_q^2+26\mu_q^4\bigr)\mu_g^6 \notag\\
  &\qquad+\bigl(2\hat s^3\mu_q^2+25\hat s^2\mu_q^4+30\hat s\mu_q^6-\mu_q^8\bigr)\mu_g^4 \notag\\
  &\qquad+\bigl(\hat s^3\mu_q^4+17\hat s^2\mu_q^6+15\hat s\mu_q^8-\mu_q^{10}\bigr)\mu_g^2 \notag\\
  &\qquad+4\hat s\mu_q^8\bigl(\hat s+\mu_q^2\bigr)\Bigr]
  -\frac{2}{\mu_g^2\bigl(\mu_g^2+\mu_q^2\bigr)W_{gq}}\ln\!\left(\frac{\mu_g^4}{\mu_q^2\bigl(\mu_q^2+\hat s\bigr)}\right) \notag\\
  &\qquad\times\Bigl[\mu_g^8+\hat s\mu_g^6-\mu_q^2\mu_g^6-3\hat s\mu_q^2\mu_g^4-7\mu_q^4\mu_g^4
  -6\hat s\mu_q^4\mu_g^2 \notag\\
  &\qquad-6\mu_q^6\mu_g^2-2\hat s\mu_q^6-2\mu_q^8\Bigr] \notag\\
  &\quad+\frac{d_A}{\hat s\mu_g^2\bigl(\mu_g^2+\mu_q^2\bigr)^{2}W_{gq}}\ln\!\left(\frac{\mu_q^2+\hat s}{\mu_g^2}\right) \notag\\
  &\qquad\times\Bigl[\hat s\mu_g^{10}+\hat s\bigl(5\hat s+12\mu_q^2\bigr)\mu_g^8 \notag\\
  &\qquad+\hat s\bigl(2\hat s^2+23\hat s\mu_q^2+33\mu_q^4\bigr)\mu_g^6
  +\bigl(4\hat s^3\mu_q^2+38\hat s^2\mu_q^4+40\hat s\mu_q^6-2\mu_q^8\bigr)\mu_g^4 \notag\\
  &\qquad+\bigl(2\hat s^3\mu_q^4+26\hat s^2\mu_q^6+22\hat s\mu_q^8-2\mu_q^{10}\bigr)\mu_g^2
  +8\hat s\mu_q^8\bigl(\hat s+\mu_q^2\bigr)\Bigr] \notag\\
  &\quad-\frac{2}{\mu_g^2\bigl(\mu_g^2+\mu_q^2\bigr)W_{gq}}\ln\!\left(\frac{\mu_q^2+\hat s}{\mu_g^2}\right)
  \Bigl[\mu_g^8+\hat s\mu_g^6-\mu_q^2\mu_g^6 \notag\\
  &\qquad-4\hat s\mu_q^2\mu_g^4-8\mu_q^4\mu_g^4-8\hat s\mu_q^4\mu_g^2-8\mu_q^6\mu_g^2-4\hat s\mu_q^6-4\mu_q^8\Bigr] .
  \label{eq:qgqg_G}
\end{align}

\subsection{\texorpdfstring{$q\bar{q}\to gg$, $gg\to q\bar{q}$}{q qbar -> gg, gg -> q qbar}}
The two processes share $F$, $S$ and $\mathcal{G}$ and differ in $P$ and $\delta_{cd}$,
\begin{equation}
  P^{q\bar q\to gg}\eq\frac{16\pi^{2}C_F}{C_A^{2}} ,\qquad \delta_{cd}\eq1 ;\qquad\qquad
  P^{gg\to q\bar q}\eq\frac{4\pi^{2}}{C_A^{2}C_F} ,\qquad \delta_{cd}\eq0 ,
\end{equation}
\begin{equation}
  F^{q\bar q\leftrightarrow gg}(\hat s,\hat t)\eq\frac{\bigl(\hat s^2+2\hat s\hat t+2\hat t^2\bigr)
  \bigl[C_A^2\bigl(\hat s^2+2\hat s\hat t+2\hat t^2\bigr)-\hat s^2\bigr]}
  {\hat s^{2}\bigl(\mu_q^2-\hat t\bigr)\bigl(\mu_q^2+\hat s+\hat t\bigr)} ,
  \label{eq:qqgg_F}
\end{equation}
\begin{align}
  S^{q\bar q\leftrightarrow gg}(\hat s,\hat t)&\eq-\frac{2\hat t}{3\hat s^{2}}
  \Bigl[C_A^2\bigl(6\mu_q^4+6\hat s\mu_q^2+6\hat s^2+3\hat s\hat t+2\hat t^2\bigr)-3\hat s^2\Bigr] \notag\\
  &\quad-\frac{2\mu_q^4+2\hat s\mu_q^2+\hat s^2}{\hat s^{2}W_q}
  \Bigl[C_A^2\bigl(2\mu_q^4+2\hat s\mu_q^2+\hat s^2\bigr)-\hat s^2\Bigr]
  \ln\!\left(\frac{\mu_q^2-\hat t}{\mu_q^2+\hat s+\hat t}\right) ,
  \label{eq:qqgg_S}
\end{align}
\begin{align}
  \mathcal{G}^{q\bar q\leftrightarrow gg}(\hat s)&\eq\bigl(2-5C_A^2\bigr)\mu_q^2\Li\!\left(-\frac{\hat s}{\mu_q^2}\right)
  +\frac{2}{3\hat s}\Bigl[3C_A^2\mu_q^4-2\bigl(4C_A^2-3\bigr)\hat s^2\Bigr] \notag\\
  &\quad-\bigl(C_A^2-2\bigr)\mu_q^2\left[\Li\!\left(-1-\frac{\hat s}{\mu_q^2}\right)
  +\ln\!\left(1+\frac{\hat s}{\mu_q^2}\right)\ln\!\left(2+\frac{\hat s}{\mu_q^2}\right)\right] \notag\\
  &\quad-\frac{2\bigl(\mu_q^2+\hat s\bigr)}{\hat s^{2}}\Bigl[C_A^2\bigl(\mu_q^4+2\hat s\mu_q^2-\hat s^2\bigr)+\hat s^2\Bigr]
  \ln\!\left(1+\frac{\hat s}{\mu_q^2}\right) .
  \label{eq:qqgg_G}
\end{align}

\subsection{\texorpdfstring{$q_iq_j\to q_iq_j$, $q_i\bar q_j\to q_i\bar q_j$, $\bar q_iq_j\to\bar q_iq_j$, $\bar q_i\bar q_j\to \bar q_i\bar q_j$}{qi qj -> qi qj, qi qjbar -> qi qjbar, qibar qj -> qibar qj, qibar qjbar -> qibar qjbar}}
\begin{equation}
  P^{q_iq_j\to q_iq_j}\eq16\pi^{2}(C_A-2C_F)\,C_F ,\qquad \delta_{cd}\eq0 ,
\end{equation}
\begin{equation}
  F^{q_iq_j\to q_iq_j}(\hat s,\hat t)\eq\frac{2\hat s^{2}+2\hat s\hat t+\hat t^{2}}{\bigl(\mu_g^2-\hat t\bigr)^{2}} ,
  \label{eq:ijij_F}
\end{equation}
\begin{equation}
  S^{q_iq_j\to q_iq_j}(\hat s,\hat t)\eq\frac{\mu_g^4+2\hat s\mu_g^2+2\hat s^2}{\mu_g^2-\hat t}+\hat t
  +2\bigl(\mu_g^2+\hat s\bigr)\ln\bigl(\mu_g^2-\hat t\bigr) ,
  \label{eq:ijij_S}
\end{equation}
\begin{equation}
  \mathcal{G}^{q_iq_j\to q_iq_j}(\hat s)\eq\frac{\hat s^{2}}{\mu_g^2}+3\hat s
  -\bigl(\mu_g^2+2\hat s\bigr)\ln\!\left(1+\frac{\hat s}{\mu_g^2}\right)+2\mu_g^2\Li\!\left(-\frac{\hat s}{\mu_g^2}\right) .
  \label{eq:ijij_G}
\end{equation}

\subsection{\texorpdfstring{$q_iq_i\to q_iq_i$, $\bar q_i\bar q_i\to \bar q_i\bar q_i$}{qi qi -> qi qi, qibar qibar -> qibar qibar}}
\begin{equation}
  P^{qq\to qq}\eq\frac{32\pi^{2}C_F}{C_A^{2}} ,\qquad \delta_{cd}\eq1 ,
\end{equation}
\begin{equation}
  F^{qq\to qq}(\hat s,\hat t)\eq\frac{C_A\bigl(\hat s^4+3\hat s^3\hat t+4\hat s^2\hat t^2+2\hat s\hat t^3+\hat t^4\bigr)
  +\hat s^2\hat t\bigl(\hat s+\hat t\bigr)}{\bigl(\mu_g^2-\hat t\bigr)^{2}\bigl(\mu_g^2+\hat s+\hat t\bigr)^{2}} ,
  \label{eq:qqqq_F}
\end{equation}
\begin{align}
  S^{qq\to qq}(\hat s,\hat t)&\eq\frac{1}{W_g^{2}\bigl(\mu_g^2-\hat t\bigr)\bigl(\mu_g^2+\hat s+\hat t\bigr)}
  \Bigl\{C_A\Bigl[\mu_g^8\bigl(\hat s+6\hat t\bigr)+2\hat s\mu_g^6\bigl(\hat s+6\hat t\bigr) \notag\\
  &\qquad+\mu_g^4\bigl(4\hat s^3+13\hat s^2\hat t-4\hat s\hat t^2-4\hat t^3\bigr)
  +\hat s\mu_g^2\bigl(3\hat s^3+7\hat s^2\hat t-4\hat s\hat t^2-4\hat t^3\bigr) \notag\\
  &\qquad+\hat s^2\bigl(\hat s^3+2\hat s^2\hat t-\hat s\hat t^2-\hat t^3\bigr)\Bigr]
  +\hat s^2\mu_g^2\bigl(\mu_g^2+\hat s\bigr)\bigl(\hat s+2\hat t\bigr)\Bigr\} \notag\\
  &\quad+\frac{1}{W_g^{3}}\ln\!\left(\frac{\mu_g^2-\hat t}{\mu_g^2+\hat s+\hat t}\right)
  \Bigl[C_A\bigl(6\mu_g^8+12\hat s\mu_g^6+14\hat s^2\mu_g^4+8\hat s^3\mu_g^2+\hat s^4\bigr) \notag\\
  &\qquad+\hat s^2\bigl(2\mu_g^4+2\hat s\mu_g^2+\hat s^2\bigr)\Bigr] ,
  \label{eq:qqqq_S}
\end{align}
\begin{align}
  \mathcal{G}^{qq\to qq}(\hat s)&\eq\frac{3}{2}C_A\mu_g^2\Li\!\left(-\frac{\hat s}{\mu_g^2}\right) \notag\\
  &\quad+\frac{1}{2}\bigl(16-5C_A\bigr)\mu_g^2\left[\Li\!\left(-1-\frac{\hat s}{\mu_g^2}\right)
  +\ln\!\left(1+\frac{\hat s}{\mu_g^2}\right)\ln\!\left(2+\frac{\hat s}{\mu_g^2}\right)\right] \notag\\
  &\quad+\frac{1}{\mu_g^2W_g}\Bigl[\bigl(5C_A-4\bigr)\mu_g^6-2\bigl(C_A-4\bigr)\hat s\mu_g^4
  +\bigl(C_A+4\bigr)\hat s^2\mu_g^2+C_A\hat s^3\Bigr] \notag\\
  &\quad+\frac{1}{W_g^{2}}\ln\!\left(1+\frac{\hat s}{\mu_g^2}\right)
  \Bigl[5\bigl(3C_A-4\bigr)\mu_g^6+\bigl(17C_A-36\bigr)\hat s\mu_g^4 \notag\\
  &\qquad+2\bigl(C_A-9\bigr)\hat s^2\mu_g^2-2\bigl(C_A+1\bigr)\hat s^3\Bigr] .
  \label{eq:qqqq_G}
\end{align}

\subsection{\texorpdfstring{$q_i\bar q_i\to q_i\bar q_i$}{qi qibar -> qi qibar}}
\begin{equation}
  P^{q\bar q\to q\bar q}\eq\frac{32\pi^{2}C_F}{C_A^{2}} ,\qquad \delta_{cd}\eq0 ,
\end{equation}
\begin{equation}
  F^{q\bar q\to q\bar q}(\hat s,\hat t)\eq\frac{C_A\bigl(\hat s^4+\hat s^3\hat t+\hat s^2\hat t^2+\hat s\hat t^3+\hat t^4\bigr)
  -\hat s\hat t\bigl(\hat s+\hat t\bigr)^{2}}{\hat s^{2}\bigl(\mu_g^2-\hat t\bigr)^{2}} ,
  \label{eq:qaqa_F}
\end{equation}
\begin{align}
  S^{q\bar q\to q\bar q}(\hat s,\hat t)&\eq\frac{1}{6\hat s^{2}\bigl(\mu_g^2-\hat t\bigr)}
  \Bigl\{C_A\Bigl[6\mu_g^8+6\mu_g^6\bigl(\hat s+3\hat t\bigr)+6\mu_g^4\bigl(\hat s^2+2\hat s\hat t-2\hat t^2\bigr) \notag\\
  &\qquad+\mu_g^2\bigl(6\hat s^3+6\hat s^2\hat t-9\hat s\hat t^2-4\hat t^3\bigr)
  +6\hat s^4-6\hat s^2\hat t^2-3\hat s\hat t^3-2\hat t^4\Bigr] \notag\\
  &\qquad-3\hat s\Bigl[2\mu_g^6+4\mu_g^4\bigl(\hat s+\hat t\bigr)+\mu_g^2\bigl(2\hat s^2+4\hat s\hat t-3\hat t^2\bigr)
  -\hat t^2\bigl(4\hat s+\hat t\bigr)\Bigr]\Bigr\} \notag\\
  &\quad+\frac{1}{\hat s^{2}}\Bigl[C_A\bigl(4\mu_g^6+3\hat s\mu_g^4+2\hat s^2\mu_g^2+\hat s^3\bigr)
  -\hat s\bigl(\mu_g^2+\hat s\bigr)\bigl(3\mu_g^2+\hat s\bigr)\Bigr]\ln\bigl(\mu_g^2-\hat t\bigr) ,
  \label{eq:qaqa_S}
\end{align}
\begin{align}
  \mathcal{G}^{q\bar q\to q\bar q}(\hat s)&\eq2\bigl(C_A-2\bigr)\mu_g^2\Li\!\left(-\frac{\hat s}{\mu_g^2}\right) \notag\\
  &\quad+\frac{1}{6\hat s\mu_g^2}\Bigl[3C_A\hat s^3+\bigl(11C_A-21\bigr)\hat s^2\mu_g^2-12C_A\mu_g^6\Bigr] \notag\\
  &\quad+\frac{1}{\hat s^{2}}\ln\!\left(1+\frac{\hat s}{\mu_g^2}\right)
  \Bigl[2C_A\mu_g^6+3\bigl(C_A-1\bigr)\hat s\mu_g^4 \notag\\
  &\qquad+\bigl(C_A-2\bigr)\hat s^2\mu_g^2-\bigl(C_A-1\bigr)\hat s^3\Bigr] .
  \label{eq:qaqa_G}
\end{align}

\subsection{\texorpdfstring{$q_i\bar q_i\to q_j\bar q_j$}{qi qibar -> qj qjbar}}
\begin{equation}
  P^{q_i\bar q_i\to q_j\bar q_j}\eq16\pi^{2}(C_A-2C_F)\,C_F ,\qquad \delta_{cd}\eq0 ,
\end{equation}
\begin{equation}
  F^{q_i\bar q_i\to q_j\bar q_j}(\hat s,\hat t)\eq\frac{\hat s^2+2\hat s\hat t+2\hat t^2}{\hat s^2} ,\qquad
  S^{q_i\bar q_i\to q_j\bar q_j}(\hat s,\hat t)\eq\frac{\hat t\bigl(3\hat s^2+3\hat s\hat t+2\hat t^2\bigr)}{3\hat s^2} ,
  \label{eq:iijj_FS}
\end{equation}
\begin{equation}
  \mathcal{G}^{q_i\bar q_i\to q_j\bar q_j}(\hat s)\eq\frac{2\hat s}{3} .
  \label{eq:iijj_G}
\end{equation}

\subsection{\texorpdfstring{$gg\to Q\bar Q$}{gg -> Q Qbar}}\label{app:ggQQ}
The heavy-quark pair processes keep the heavy-quark mass $M_Q$ in the matrix element and treat the incoming legs
as massless. We write
\begin{equation}
  \hat t_1\eq\hat t-M_Q^2 ,\qquad \hat u_1\eq\hat u-M_Q^2\eq-\hat s-\hat t_1 ,\qquad
  \beta\eq\sqrt{1-\frac{4M_Q^2}{\hat s}} .
  \label{eq:QQvars}
\end{equation}
For massless incoming legs $\hat t$ runs over $\hat t_\pm=M_Q^2-\hat s\left(1\mp\beta\right)/2$, which replaces
$[-\hat s,0]$ in $\mathcal{G}$ of Eq.~(\ref{eq:SG}), and $\hat s\geq4M_Q^2$. In the simulation $F$ and $S$ are
evaluated at $\hat s_{\rm red}$, Eq.~(\ref{eq:sred}), with $M_Q^2=m_c^2-(m_a^2+m_b^2)/4$, $m_c=m_d$ the mass of the outgoing heavy
quarks, so that this window opens exactly at the physical threshold $\hat s=4m_c^2$; it is cut to the part
inside the exact boundaries of Eq.~(\ref{eq:tbounds}). Both exchanged partons are quarks. As in $gg\to q\bar q$, the
numerator carries $\hat t_1\hat u_1$ at $M_Q=0$, so one power of each propagator is screened by $\mu_q^2$; the other is
bounded by $|\hat t_1|,|\hat u_1|\geq M_Q^2$ on the window. Then
\begin{equation}
  P^{gg\to Q\bar Q}\eq\frac{4\pi^{2}}{C_A^{2}C_F} ,\qquad \delta_{cd}\eq0 ,
\end{equation}
\begin{equation}
  F^{gg\to Q\bar Q}(\hat s,\hat t)\eq
  \frac{\Bigl[\hat t_1\hat u_1\bigl(\hat t_1^2+\hat u_1^2+4M_Q^2\hat s\bigr)-4M_Q^4\hat s^2\Bigr]
        \Bigl[C_A^2\bigl(\hat t_1^2+\hat u_1^2\bigr)-\hat s^2\Bigr]}
       {\hat s^{2}\,\hat t_1\bigl(\hat t_1-\mu_q^2\bigr)\,\hat u_1\bigl(\hat u_1-\mu_q^2\bigr)} .
  \label{eq:ggQQ_F}
\end{equation}
For $\mu_q\to0$ this is the result of Ref.~\cite{Combridge:1978kx}, and for $M_Q\to0$ it reduces to
$F^{q\bar q\leftrightarrow gg}$ of Eq.~(\ref{eq:qqgg_F}). The indefinite $\hat t$ integral is
\begin{align}
  S^{gg\to Q\bar Q}(\hat s,\hat t)&\eq c_1\hat t_1-\frac{2C_A^2\hat t_1^2}{\hat s}-\frac{4C_A^2\hat t_1^3}{3\hat s^2}
  +\frac{1}{\hat s^2}\left[K_0\ln\frac{\hat t_1}{\hat u_1}
  +K_\mu\ln\!\left(\frac{\mu_q^2-\hat u_1}{\mu_q^2-\hat t_1}\right)\right] ,
  \label{eq:ggQQ_S}
\end{align}
with
\begin{align}
  c_1&\eq2-\frac{4C_A^2}{\hat s^2}\bigl(\mu_q^4+\hat s\mu_q^2+2M_Q^2\hat s+\hat s^2\bigr) , \qquad
  K_0\eq\frac{4d_AM_Q^4\hat s^3}{\mu_q^2\bigl(\mu_q^2+\hat s\bigr)} , \notag\\
  K_\mu&\eq\frac{C_A^2\bigl(2\mu_q^4+2\hat s\mu_q^2+\hat s^2\bigr)-\hat s^2}
  {\mu_q^2\bigl(\mu_q^2+\hat s\bigr)\bigl(2\mu_q^2+\hat s\bigr)} \notag\\
  &\qquad\times\Bigl[2\mu_q^8+4\hat s\mu_q^6+\hat s\bigl(4M_Q^2+3\hat s\bigr)\mu_q^4
  +\hat s^2\bigl(4M_Q^2+\hat s\bigr)\mu_q^2+4M_Q^4\hat s^2\Bigr] .
  \label{eq:ggQQ_cAB}
\end{align}
$K_0$ and $K_\mu$ are each $\mathcal O(1/\mu_q^2)$; these parts cancel for $\mu_q\to0$, where the poles at
$\hat t_1=0$ and $\hat u_1=0$ become double.
For $\mu_q\to0$, Eq.~(\ref{eq:sigmaS}) on the full pair window reproduces
\begin{equation}
  \hat\sigma^{gg\to Q\bar Q}(\hat s)\eq\frac{\pi\alpha_s^2}{3\hat s}
  \left[\left(1+\rho+\frac{\rho^2}{16}\right)\ln\!\left(\frac{1+\beta}{1-\beta}\right)
  -\beta\left(\frac{7}{4}+\frac{31}{16}\rho\right)\right] ,\qquad \rho\eq\frac{4M_Q^2}{\hat s}
\end{equation}
of Ref.~\cite{Combridge:1978kx}. The antiderivative $\mathcal{G}^{gg\to Q\bar Q}$ exists in closed form but is
too long to be useful, so $J^{gg\to Q\bar Q}$ of Eq.~(\ref{eq:JG}) is evaluated as
\begin{equation}
  J^{gg\to Q\bar Q}\eq\frac{P^{gg\to Q\bar Q}\,\alpha_s^{2}}{16\pi}
  \int_{\max(\hat s_-,\,4M_Q^2)}^{\hat s_+}\frac{\dd\hat s}{\hat s}
  \Bigl[S^{gg\to Q\bar Q}(\hat s,\hat t_+)-S^{gg\to Q\bar Q}(\hat s,\hat t_-)\Bigr]
  \label{eq:ggQQ_J}
\end{equation}
by Gauss-Legendre quadrature in $y=\sqrt{\hat s-4M_Q^2}$, which absorbs the square-root threshold, on six panels
graded towards the threshold.

\subsection{\texorpdfstring{$q_i\bar q_i\to Q\bar Q$}{qi qibar -> Q Qbar}}\label{app:iiQQ}
With the variables and windows of Appendix~\ref{app:ggQQ}, the pure $s$-channel matrix element needs no
regulator,
\begin{equation}
  P^{q_i\bar q_i\to Q\bar Q}\eq16\pi^{2}(C_A-2C_F)\,C_F ,\qquad \delta_{cd}\eq0 ,
\end{equation}
\begin{equation}
  F^{q_i\bar q_i\to Q\bar Q}(\hat s,\hat t)\eq\frac{\hat t_1^2+\hat u_1^2+2M_Q^2\hat s}{\hat s^{2}} ,\qquad
  S^{q_i\bar q_i\to Q\bar Q}(\hat s,\hat t)\eq\frac{\hat t_1^3+\left(\hat s+\hat t_1\right)^3}{3\hat s^2}
  +\frac{2M_Q^2\hat t_1}{\hat s} ,
  \label{eq:iiQQ_FS}
\end{equation}
which reduce to $q_i\bar q_i\to q_j\bar q_j$ for $M_Q\to0$. On the full pair window and for massless legs,
\begin{equation}
  \hat\sigma^{q_i\bar q_i\to Q\bar Q}(\hat s)\eq\frac{2\pi(C_A-2C_F)\,C_F\,\alpha_s^{2}}{3\hat s}\,
  \beta\left(1+\frac{2M_Q^2}{\hat s}\right) ,
  \label{eq:iiQQ_sigma}
\end{equation}
and with the $\hat s$ integral starting at the threshold,
\begin{equation}
  \mathcal{G}^{q_i\bar q_i\to Q\bar Q}(\hat s)\eq\frac{2}{3}\,\frac{\bigl(\hat s-4M_Q^2\bigr)^{3/2}}{\hat s^{1/2}} ,
  \label{eq:iiQQ_G}
\end{equation}
\begin{equation}
  J^{q_i\bar q_i\to Q\bar Q}\eq\frac{P^{q_i\bar q_i\to Q\bar Q}\,\alpha_s^{2}}{16\pi}
  \Bigl[\mathcal{G}^{q_i\bar q_i\to Q\bar Q}(\hat s_+)
  -\mathcal{G}^{q_i\bar q_i\to Q\bar Q}\bigl(\max(\hat s_-,4M_Q^2)\bigr)\Bigr] .
  \label{eq:iiQQ_J}
\end{equation}

\subsection{\texorpdfstring{$Qg\to Qg$}{Qg -> Qg}}\label{app:QgQg}
The heavy quark keeps its mass on both sides of the vertex, $m_a=m_c=M_Q$, and the thermal parton is massless, so
that $\hat u=2M_Q^2-\hat s-\hat t$. In the simulation $M_Q^2$ is the squared mass of the incoming heavy quark itself,
$m_a^2$, its thermal part included, and $F$ and $S$ are evaluated at $\hat s-m_b^2$. We write
\begin{equation}
  \hat s_1\eq\hat s-M_Q^2 ,\qquad a\eq\hat s_1+\hat t\eq M_Q^2-\hat u ,
  \label{eq:Qvars}
\end{equation}
$a$ being the heavy-quark propagator. The numerator below is proportional to $\hat s(\hat s+\hat t)$ at $M_Q=0$, so the
pole in $\hat u$ is single there, as in $gq\to gq$; one power of $a$ is regularised, and the other is bounded by
$a\geq M_Q^2\hat s_1/\hat s$ on the window. Then
\begin{equation}
  P^{Qg\to Qg}\eq\frac{8\pi^{2}}{C_A^{2}} ,\qquad \delta_{cd}\eq0 ,
\end{equation}
\begin{equation}
  F^{Qg\to Qg}(\hat s,\hat t)\eq\frac{N(\hat s,\hat t)}
  {\hat s_1^{2}\bigl(\mu_g^2-\hat t\bigr)^{2}\,a\,\bigl(a+\mu_q^2\bigr)} ,\qquad
  N(\hat s,\hat t)\eq P_Q(\hat s,\hat t)\,R_Q(\hat s,\hat t) ,
  \label{eq:QgQg_F}
\end{equation}
with
\begin{align}
  P_Q(\hat s,\hat t)&\eq2\hat s_1^4+4\hat s\hat s_1^2\hat t+\bigl(3\hat s^2-2M_Q^2\hat s+3M_Q^4\bigr)\hat t^2
  +\hat s_1\hat t^3 ,\label{eq:QgQg_P}\\
  R_Q(\hat s,\hat t)&\eq2C_A^2\hat s_1^2+2C_A^2\hat s_1\hat t+d_A\hat t^2 .\label{eq:QgQg_R}
\end{align}
For $M_Q\to0$ this is $F^{gq\to gq}$. The partial fractions at the double gluon pole $\hat t=\mu_g^2$ and at the single
heavy-quark poles $a=0$ and $a=-\mu_q^2$ give
\begin{align}
  S^{Qg\to Qg}(\hat s,\hat t)&\eq\frac{1}{\hat s_1^{2}}\Biggl[\frac{d_A\hat s_1}{2}\hat t^2+q_0\hat t
  +\frac{R_0}{\mu_g^2-\hat t}+R_1\ln\bigl(\mu_g^2-\hat t\bigr)
  +h_0\ln a+h_\mu\ln\bigl(a+\mu_q^2\bigr)\Biggr] ,
  \label{eq:QgQg_S}
\end{align}
where, with $a_g\equiv\mu_g^2+\hat s_1$ the value of $a$ at the gluon pole and $D_g\equiv a_g(a_g+\mu_q^2)$,
\begin{align}
  R_0&\eq\frac{N_g}{D_g} , & R_1&\eq\frac{N_g'}{D_g}-\frac{N_g\bigl(2a_g+\mu_q^2\bigr)}{D_g^2} , \notag\\
  h_0&\eq\frac{N(\hat s,-\hat s_1)}{a_g^2\,\mu_q^2} , &
  h_\mu&\eq-\frac{N\bigl(\hat s,-\hat s_1-\mu_q^2\bigr)}{\bigl(a_g+\mu_q^2\bigr)^2\mu_q^2} ,
  \label{eq:QgQg_N}
\end{align}
with $N_g\equiv N(\hat s,\mu_g^2)$ and $N_g'\equiv\partial_{\hat t}N(\hat s,\hat t)\big|_{\hat t=\mu_g^2}$, and
\begin{equation}
  q_0\eq\bigl(3C_A^2-1\bigr)\bigl(\hat s^2+M_Q^4\bigr)-2\bigl(1+C_A^2\bigr)M_Q^2\hat s+d_A\hat s_1\bigl(2\mu_g^2-\mu_q^2\bigr) .
  \label{eq:QgQg_q0}
\end{equation}
$h_0$ and $h_\mu$ are each $\mathcal O(1/\mu_q^2)$ while $h_0+h_\mu$ stays finite; for $\mu_q\to0$ the two logarithms
merge into the double pole at $a=0$.
The energy $E_b$ is drawn with the massless $\mathcal{G}^{gq\to gq}$ of Eq.~(\ref{eq:qgqg_G}) in place of
$\mathcal{G}^{Qg\to Qg}$, whose closed form needs $\Li$ at complex arguments; the heavy-quark mass enters $J$
only through $\hat s_\pm$, and the rate, Eq.~(\ref{eq:sigmaS}), keeps it in full.

\subsection{\texorpdfstring{$Qq\to Qq$}{Qq -> Qq}}\label{app:QqQq}
With the conventions of Appendix~\ref{app:QgQg}, the only diagram is the regularised $t$-channel gluon exchange,
\begin{equation}
  P^{Qq\to Qq}\eq16\pi^{2}(C_A-2C_F)\,C_F ,\qquad \delta_{cd}\eq0 ,
\end{equation}
\begin{equation}
  F^{Qq\to Qq}(\hat s,\hat t)\eq\frac{2\hat s_1^{2}+2\hat s\hat t+\hat t^{2}}{\bigl(\mu_g^2-\hat t\bigr)^{2}} ,
  \label{eq:QqQq_F}
\end{equation}
\begin{equation}
  S^{Qq\to Qq}(\hat s,\hat t)\eq\frac{\mu_g^4+2\hat s\mu_g^2+2\hat s_1^2}{\mu_g^2-\hat t}+\hat t
  +2\bigl(\mu_g^2+\hat s\bigr)\ln\bigl(\mu_g^2-\hat t\bigr) ,
  \label{eq:QqQq_S}
\end{equation}
which reduces to $q_iq_j\to q_iq_j$ for $M_Q\to0$. As for $Qg\to Qg$, $E_b$ is drawn with the massless
$\mathcal{G}^{q_iq_j\to q_iq_j}$ of Eq.~(\ref{eq:ijij_G}).
\section{Distributions entering the sampling}\label{app:distributions}
\begin{figure}
  \centering
  \figpanel{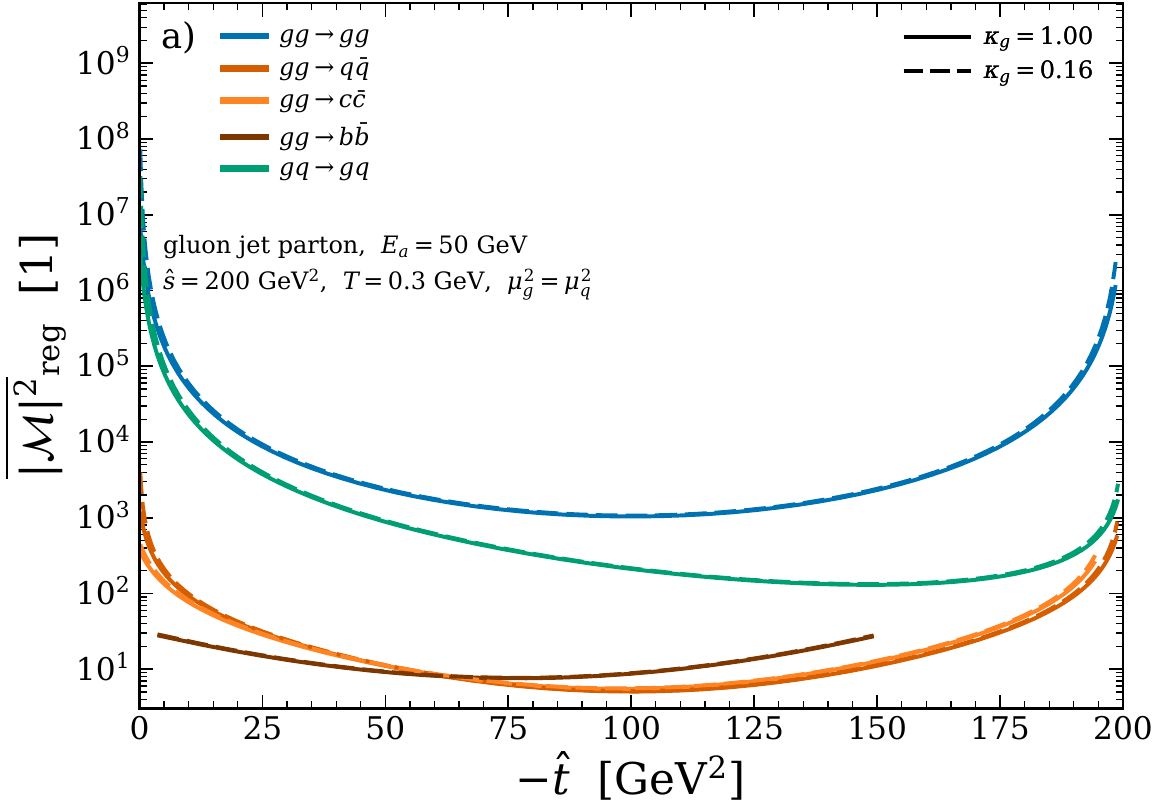}{a}\hfill
  \figpanel{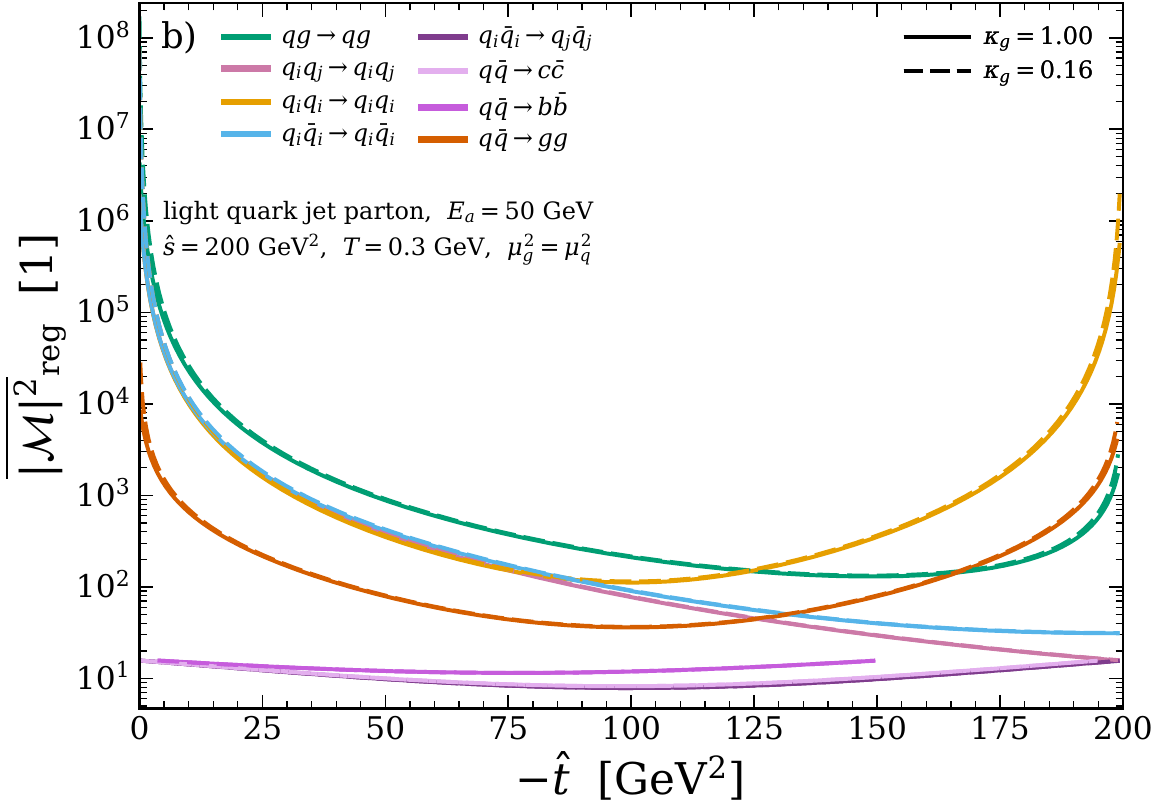}{b}\hfill
  \figpanel{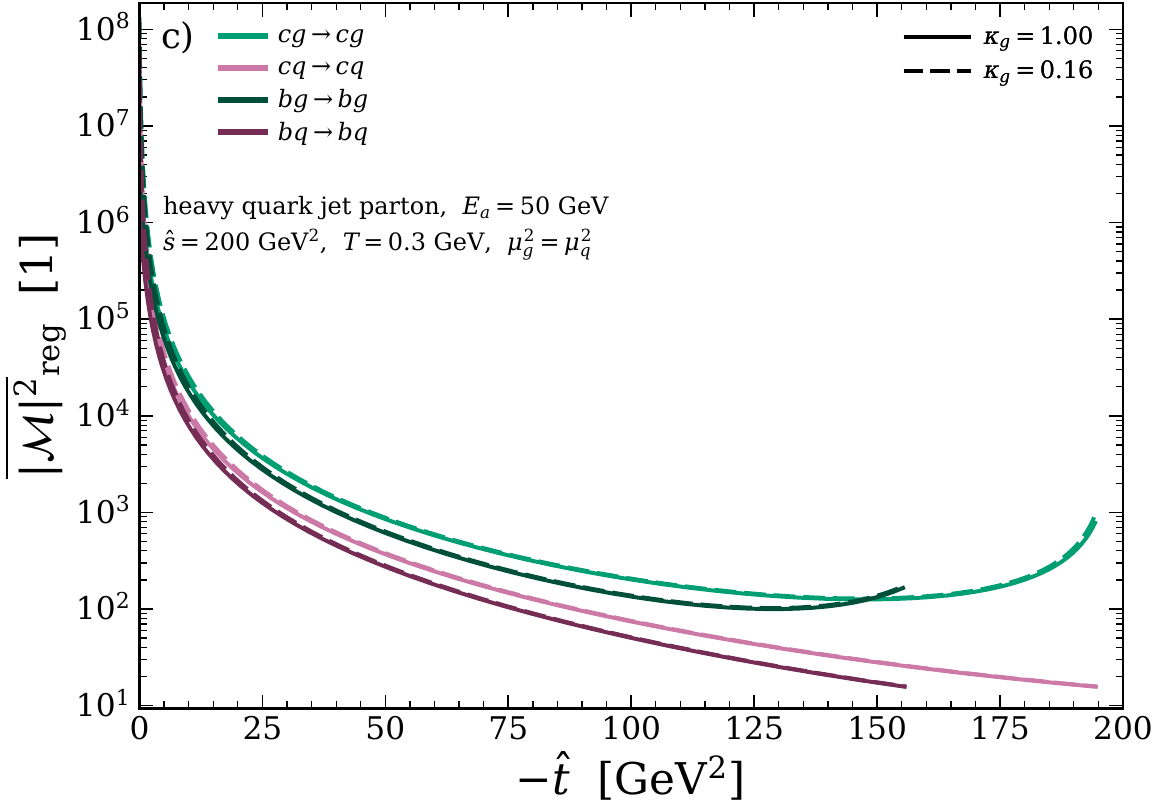}{c}
  \caption{\label{fig:me}Regularised squared matrix elements $\Msqreg$ against $-\hat t$ for a gluon (a), a
  light-quark (b) and a heavy-quark (c) jet parton, at $\hat s=200$~GeV$^2$, $E_a=50$~GeV and $T=0.3$~GeV, for
  $\kappa_g=1.0$ (solid) and $0.16$ (dashed), $\kappa_q=4.5\,\kappa_g$, thermal masses on. Each curve spans the
  kinematic window $[\hat t_-,\hat t_+]$ of Eq.~(\ref{eq:tbounds}); the masses change the window, not the shape.}
\end{figure}

\begin{figure}
  \centering
  \figpanel{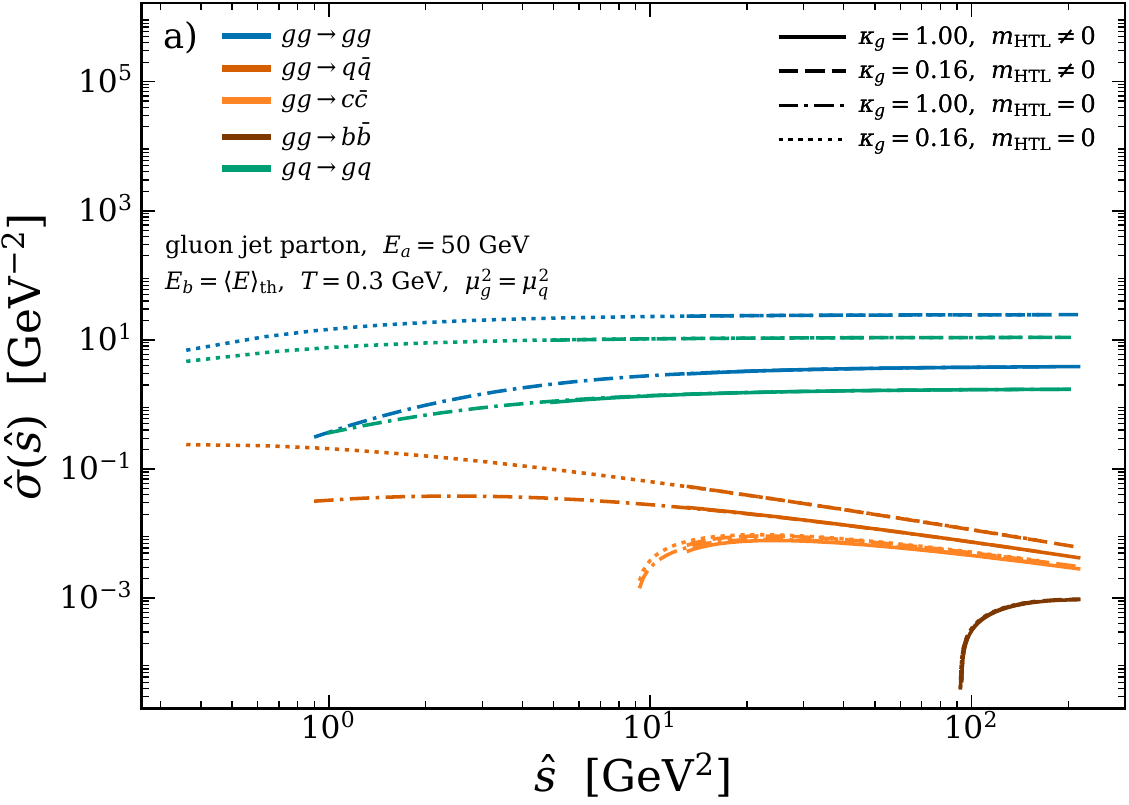}{a}\hfill
  \figpanel{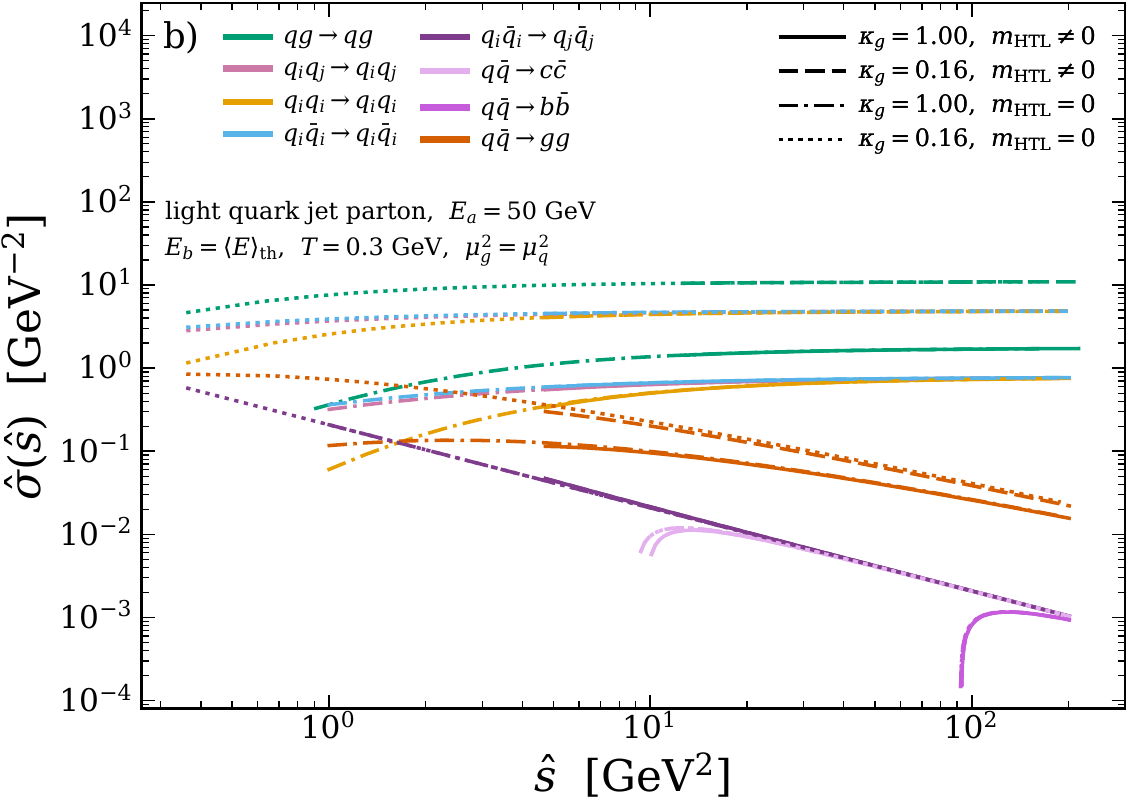}{b}\hfill
  \figpanel{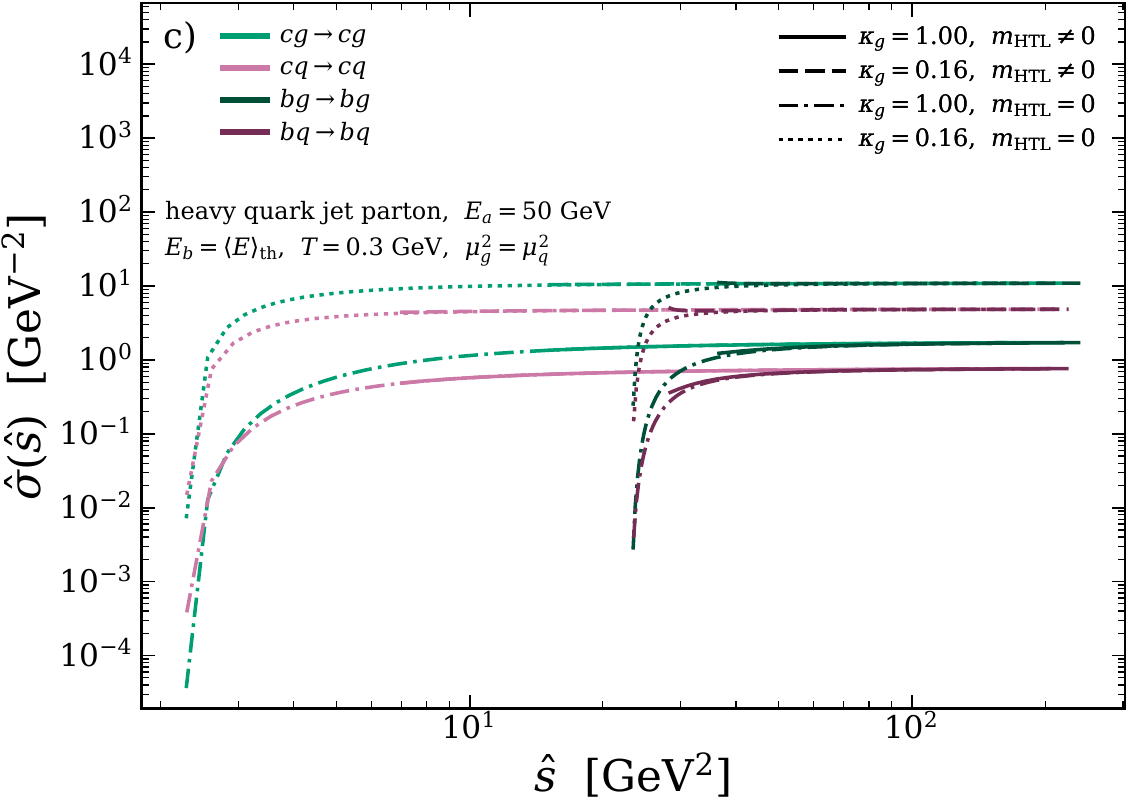}{c}\\[6pt]
  \figpanel{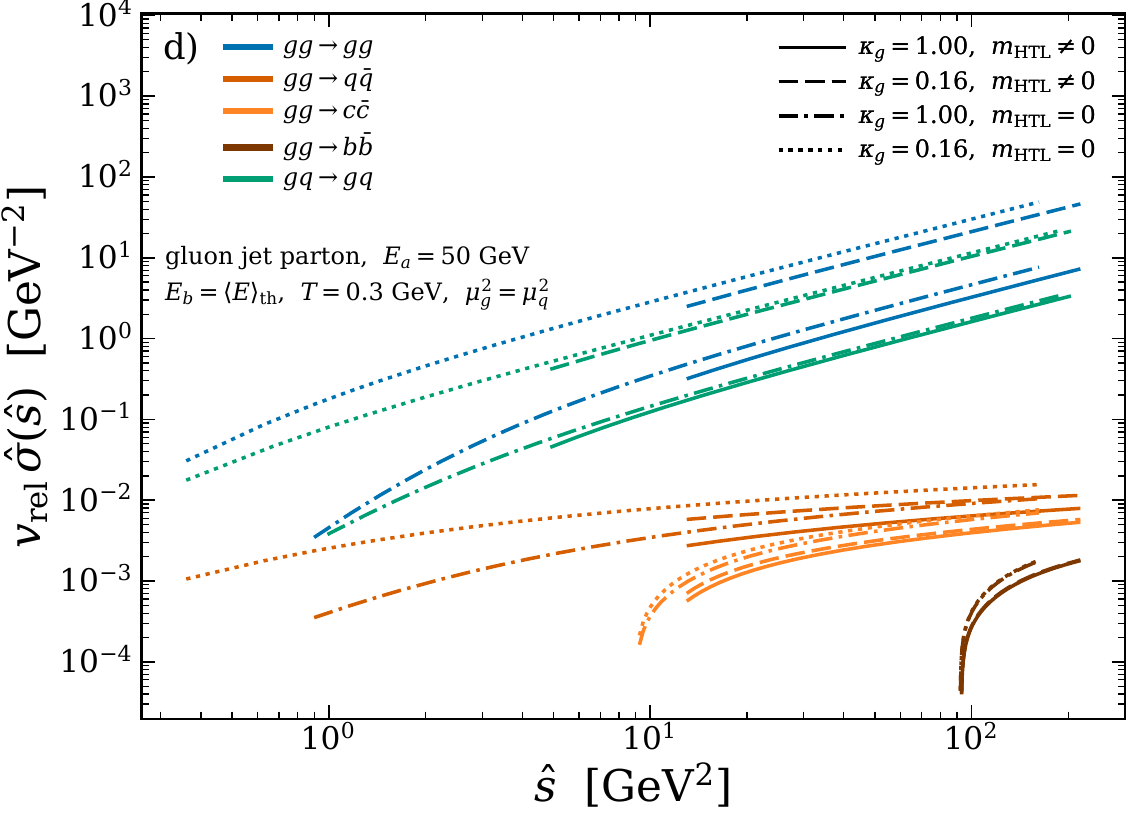}{d}\hfill
  \figpanel{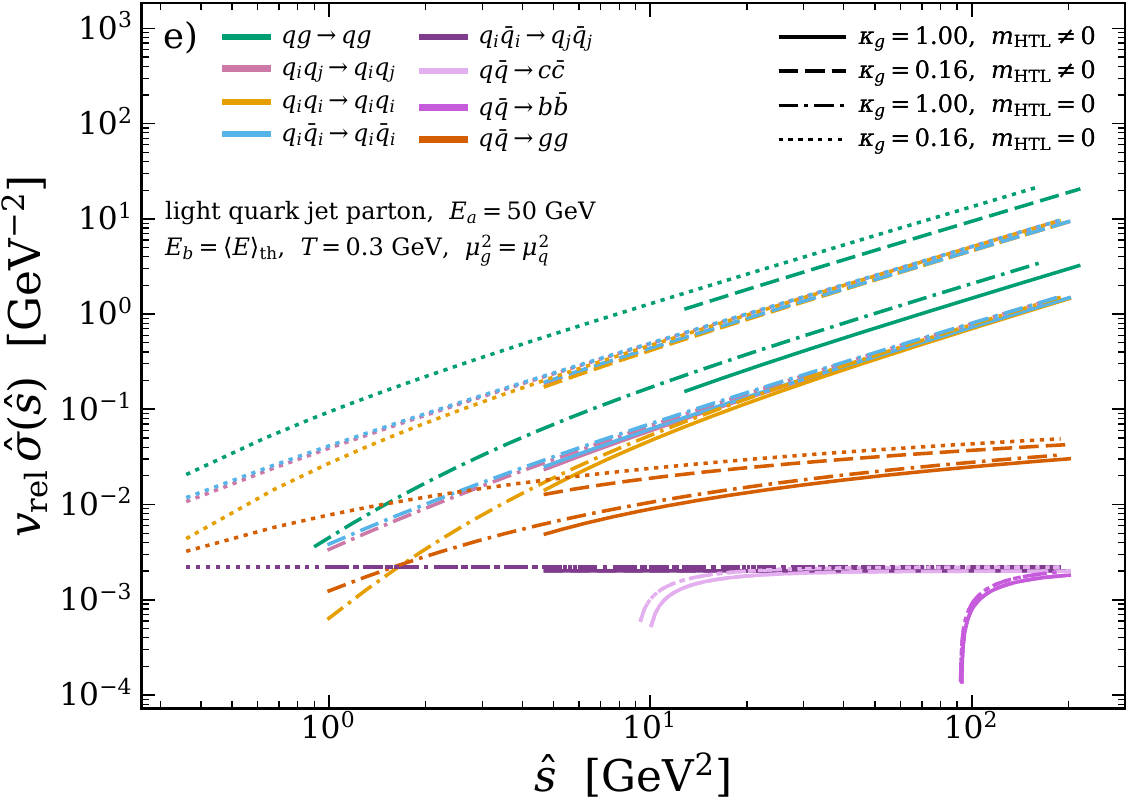}{e}\hfill
  \figpanel{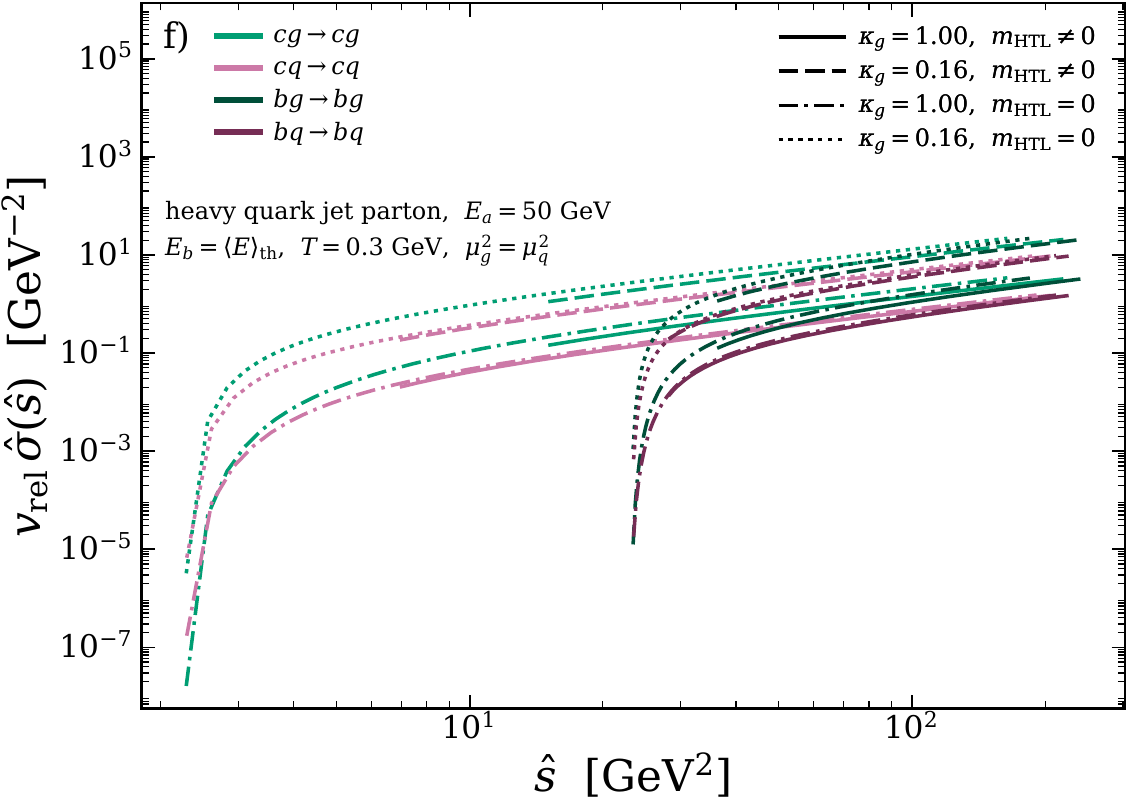}{f}
  \caption{\label{fig:sigma}Cross-sections $\hat\sigma(\hat s)$, Eq.~(\ref{eq:sigmadef}) (a--c), and the weight
  $v_{\rm rel}\hat\sigma(\hat s)$, Eq.~(\ref{eq:moller}), from which $\hat s$ is sampled (d--f), for a gluon
  (a,\,d), a light-quark (b,\,e) and a heavy-quark (c,\,f) jet parton, at $E_a=50$~GeV, $T=0.3$~GeV and the mean
  thermal energy of the medium parton, $E_b=\langle E\rangle_{\rm th}$. Each curve spans the window
  $[\hat s_-,\hat s_+]$; the heavy-pair channels start at their threshold. In (c,\,f), bottom is drawn in the
  darker shade. \cfgstyles}
\end{figure}

\begin{figure}
  \centering
  \figpanel[0.48]{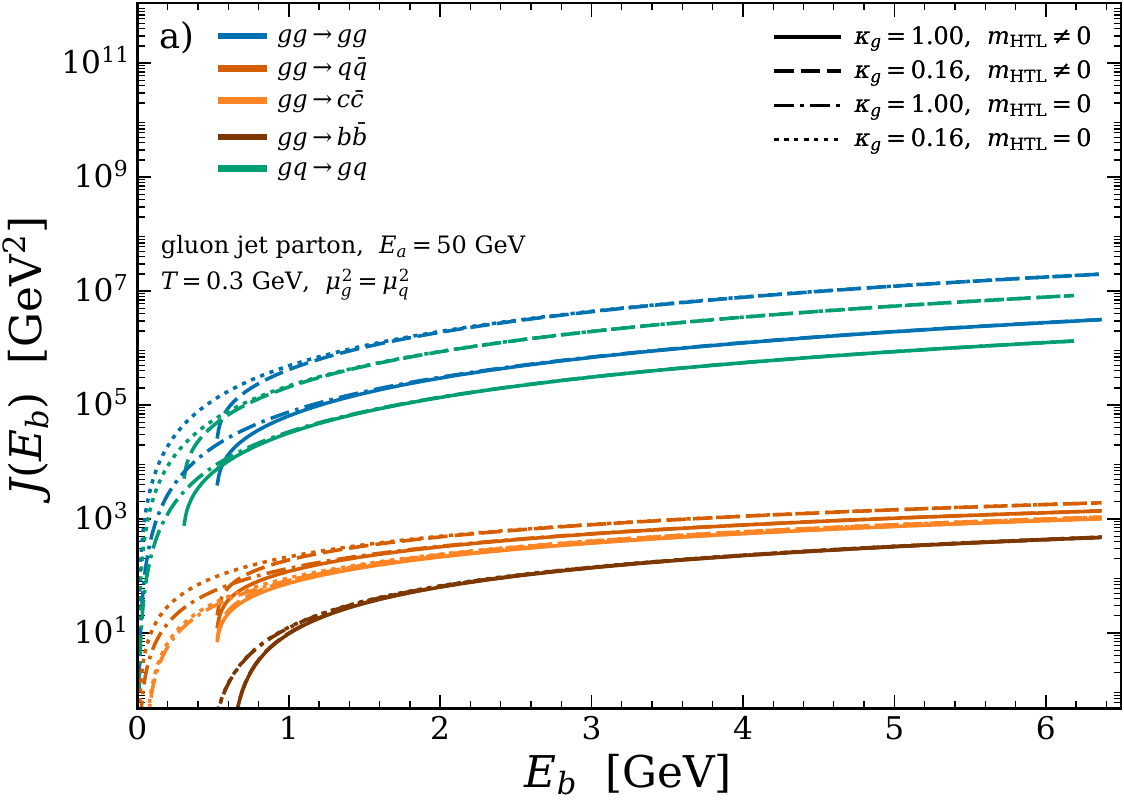}{a}\hfill
  \figpanel[0.48]{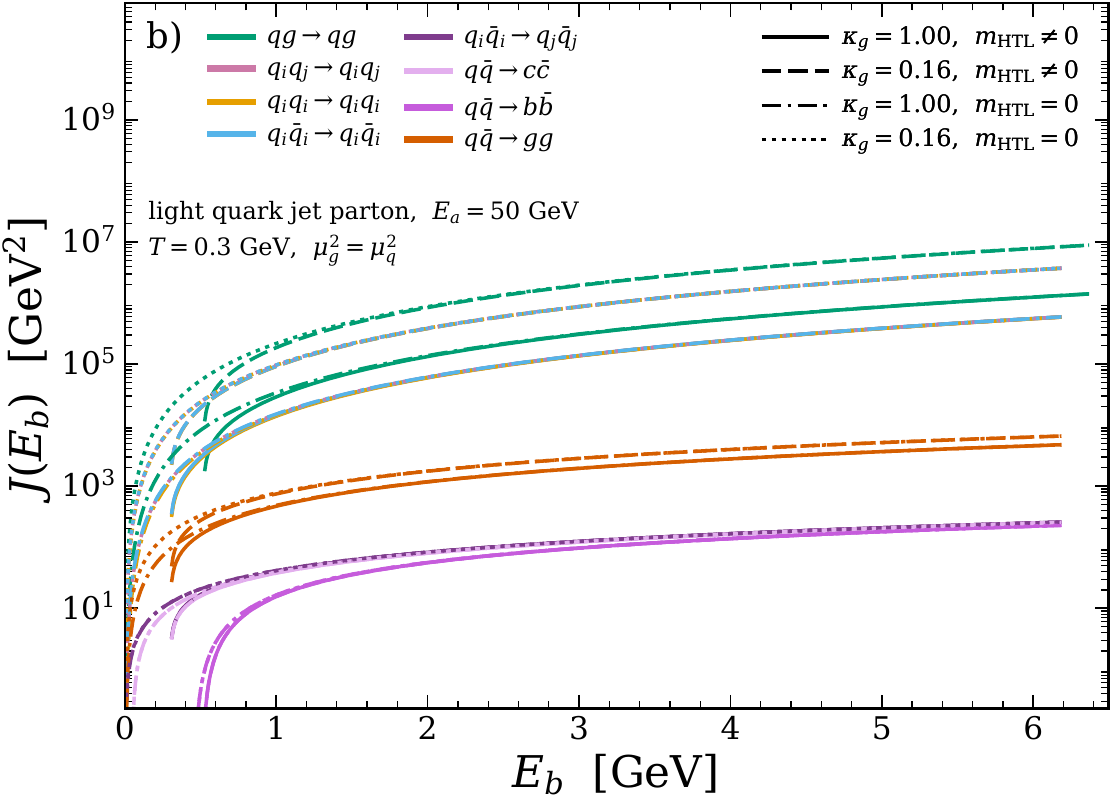}{b}\\[6pt]
  \figpanel[0.48]{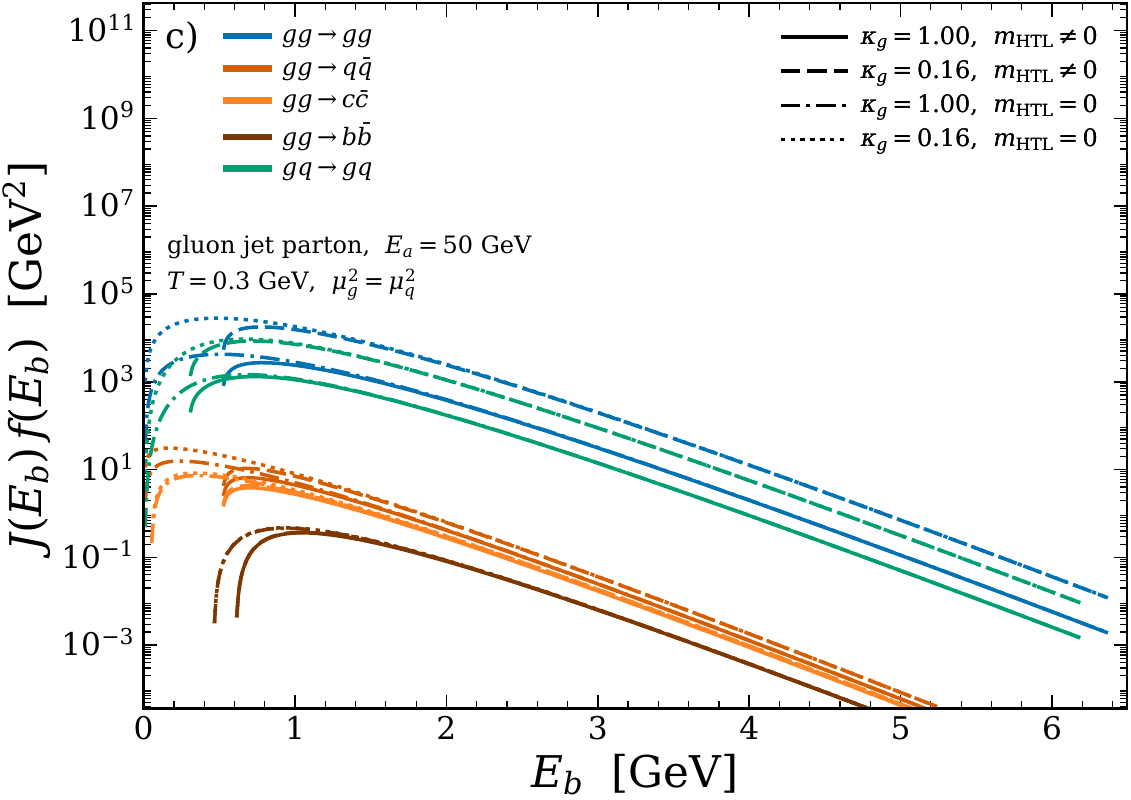}{c}\hfill
  \figpanel[0.48]{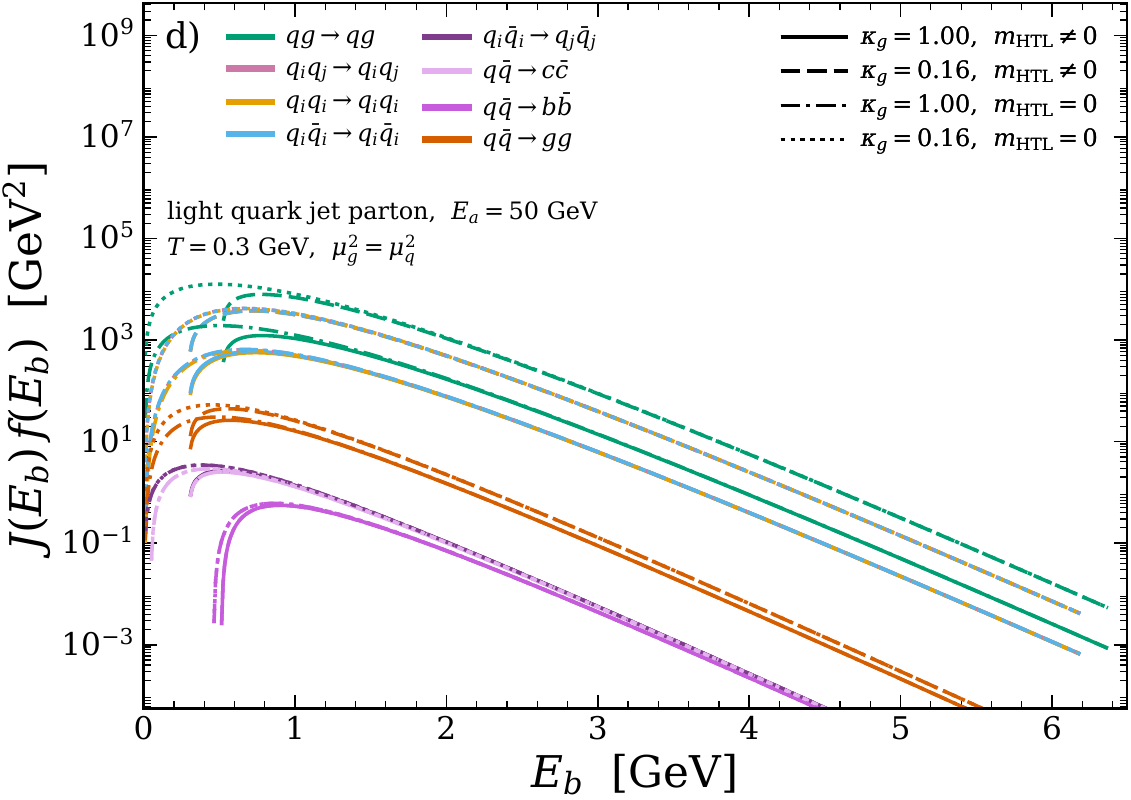}{d}
  \caption{\label{fig:J}The function $J(E_b)$, Eq.~(\ref{eq:Jmassless}) (a,\,b), and the distribution
  $f_b(E_b)\,J(E_b)$ from which the energy of the medium parton is sampled (c,\,d), for a gluon (a,\,c) and a
  light-quark (b,\,d) jet parton at $E_a=50$~GeV and $T=0.3$~GeV, over $E_b\in[m_b,E_{b,\max}]$. The heavy-quark
  channels use the massless $J$ of $gq\to gq$ and $q_iq_j\to q_iq_j$ (Appendices~\ref{app:QgQg}
  and~\ref{app:QqQq}) and are not shown. \cfgstyles}
\end{figure}

Figures~\ref{fig:me}--\ref{fig:J} show, at the reference point $T=0.3$~GeV and $E_a=50$~GeV, the regularised
squared matrix elements, the cross-sections, and the $J$ functions of Appendix~\ref{app:closedforms}, as the
simulation evaluates them (Sec.~\ref{sec:mc}). These functions are used in the sampling procedure of Sec.~\ref{sec:mc},
evaluated with the closed forms of Appendix~\ref{app:closedforms} at $T=0.3$~GeV and $E_a=50$~GeV.
Figure~\ref{fig:me} shows the regularised squared matrix element $\Msqreg$ within the kinematic window before it is
split into the two terms of Eq.~(\ref{eq:copies}). Figure~\ref{fig:sigma} shows the cross-sections of
Eq.~(\ref{eq:sigmadef}) together with the weight from which $\hat s$ is sampled, and Fig.~\ref{fig:J} shows the
function $J$ of Eq.~(\ref{eq:Jmassless}) from which $E_b$ is sampled. The quantities in Figs.~\ref{fig:sigma}
and~\ref{fig:J} are evaluated in the same way as in the simulation. Since $\kappa_q=4.5\,\kappa_g$ in all three
figures, the two regulators are equal, $\mu_q^2=\mu_g^2$.

In all channels with a $\hat t$-channel gluon exchange, which account for nearly the whole rate, the matrix element
is dominated by the forward peak at $\hat t\to0$ (Fig.~\ref{fig:me}). The height of the peak scales as
$\hat s^2/\mu_g^4$ and its width as $\mu_g^2$. Lowering the regulator from $\kappa_g=1.0$ to $0.16$ therefore raises the
peak by more than an order of magnitude, whereas for $|\hat t|$ larger than a few $\mu_g^2$ the solid and dashed curves
practically coincide. The regulator thus affects only the soft collisions. This explains why the rate increases about
six-fold, while the momentum broadening and the energy loss in the static medium increase only by about a factor of
two (Sec.~\ref{sec:brick}). A backward peak at $\hat u\to0$ is present in the channels in which a $\hat u$-channel
propagator connects the outgoing partons. Gluon exchange between identical partons, as in $gg\to gg$ and
$q_iq_i\to q_iq_i$, gives a double pole, and quark exchange in $gq\to gq$ gives a weaker single pole. In
the annihilation channels $gg\to q\bar q$ and $q\bar q\to gg$, quark exchange produces single poles at both ends of the
window. The pure $\hat s$-channel processes $q_i\bar q_i\to q_j\bar q_j$ and $q_i\bar q_i\to Q\bar Q$ have no poles.
Their matrix elements vary by no more than a factor of two over the window and stay several orders of magnitude below
the forward peaks.

For light partons at $\hat s=200$~GeV$^2$ of Fig.~\ref{fig:me}, the thermal masses hardly change the window, which extends from
$\hat t_+=0$ to $\hat t_-=-\hat s_{\rm red}+\varepsilon$, Eq.~(\ref{eq:eps}). At the lower end, however, the window
terminates before the $\hat u$-channel pole, at a distance of the order of the squared thermal masses, so that the
backward peaks are cut off before they reach their maximum. For $gg\to gg$ and $q_iq_i\to q_iq_i$, the backward end
lies several times below the forward peak for $\kappa_g=1.0$, and more than an order of magnitude below it for
$\kappa_g=0.16$, where the gap is large compared with $\mu_g^2$. The split of Eq.~(\ref{eq:copies}) was introduced to
remove this asymmetry. In the simulation, the $\hat u$-channel term is evaluated at its own point of massless
kinematics, and for identical outgoing partons the $\hat t$-channel term alone carries the full peak. As a result, the
cut-off does not reduce the cross-section, as shown below. For a heavy-quark jet parton (Fig.~\ref{fig:me}(c)), the
forward peaks of $Qg\to Qg$ and $Qq\to Qq$ are the same as those of a light quark at equal $2p_a\cdot p_b$. There is no
backward peak, because the outgoing partons are distinguishable and the heavy-quark mass keeps the propagators away
from their poles. Only a mild rise remains at the backward end of $cg\to cg$. The mass enters instead through the size
of the window. The largest momentum transfer, $|\hat t|_{\max}\simeq\hat s_{\rm red}^2/(M_Q^2+\hat s_{\rm red})$
(Sec.~\ref{sec:brick}), is close to the light-quark value for charm but about a fifth smaller for bottom at this
$\hat s$, and the difference grows towards lower $\hat s$. The windows of the pair channels are narrower still, most
visibly for $b\bar b$, because pair production requires a minimal momentum transfer. Their matrix elements have no
poles.

Figure~\ref{fig:sigma}(a--c) shows the cross-sections for a medium parton with the mean thermal energy, for which the
window $[\hat s_-,\hat s_+]$ extends up to $\hat s_+\simeq4E_aE_b$. In the channels with a $\hat t$-channel gluon
exchange, $\hat\sigma$ rises from the lower edge of the window and saturates for $\hat s\gg\mu_g^2$, at a value
proportional to $1/\mu_g^2$ and independent of $\hat s$. For this reason the rate depends only weakly on $E_a$ above
about 10~GeV (Fig.~\ref{fig:rates}). At all $\hat s$, the cross-sections for $\kappa_g=0.16$ exceed those for
$\kappa_g=1.0$ by a factor close to $1/\kappa_g$. The plateau is not affected by the thermal masses, and the curves with
and without them merge at large $\hat s$. This also confirms that the split of Eq.~(\ref{eq:copies}) recovers the full
cross-sections of $gg\to gg$ and $q_iq_i\to q_iq_i$ in spite of the gap at the backward end.

The effect of the masses is confined to the lower edge of the window. For massless partons, the processes open at
$\hat s_{\rm red}=\max(\mu_g^2,\mu_q^2)$, where $\hat\sigma$ is still well below its plateau. With thermal masses, the
window begins only at $\hat s_-\sim E_am_b^2/E_b$, which is above 10~GeV$^2$ for a medium gluon and about 5~GeV$^2$ for
a medium quark, so that nearly collinear collisions are excluded. At the same time, the higher mean energy of massive
medium partons extends the window to larger $\hat s$. Because $v_{\rm rel}\hat\sigma$ is small at low $\hat s$ (see
below), the two effects compensate each other, and the average of $v_{\rm rel}\hat\sigma$ over the window changes by
less than about 1\,\% when the thermal masses are switched on. The reduction of the rate by the thermal masses
(Sec.~\ref{sec:density} and Fig.~\ref{fig:rates}) therefore originates from the lower density of scattering centres,
Eqs.~(\ref{eq:nq}) and~(\ref{eq:ng}), and not from the cross-sections. The annihilation cross-sections fall as
$1/\hat s$. The heavy-pair channels open at their thresholds, $\hat s=4M_Q^2$ for massless partons, and their
cross-sections are orders of magnitude smaller than those of the $\hat t$-channel processes. Together, the annihilation
and pair channels contribute less than 0.5\,\% of the rate. For a heavy-quark jet parton (Fig.~\ref{fig:sigma}(c)), the
window starts above $(M_Q+m_b)^2$. Close to this threshold $|\hat t|_{\max}$ is small, and so is $\hat\sigma$. The
cross-section then rises steeply and approaches the light-quark value to within 10\,\% once $\hat s$ exceeds a few
$M_Q^2$. At large $\hat s$ the cross-sections of charm, bottom and light quarks coincide. The heavy-quark mass
therefore influences the rate only through the region of the window near threshold, consistent with the nearly equal
rates of heavy and light quarks at $E_a=50$~GeV. Its effect on the momentum and energy transfer arises from the
kinematics of the individual collisions, as discussed in Sec.~\ref{sec:brick}.

The weight $v_{\rm rel}\hat\sigma$ from which $\hat s$ is sampled is shown in Fig.~\ref{fig:sigma}(d--f). It includes
the M\o{}ller velocity, which increases from zero for collinear collisions to two for head-on collisions of nearly
massless partons. As a consequence, $v_{\rm rel}\hat\sigma$ of the $\hat t$-channel processes increases almost linearly
with $\hat s$, by more than an order of magnitude across the window. Head-on collisions with the medium partons are
thus favoured in the sampling, and typical values of $\hat s$ lie in the upper part of the window, of the order of
$10^2$~GeV$^2$ at the reference point. This is the range shown in Fig.~\ref{fig:me}. The regulator scales
$v_{\rm rel}\hat\sigma$ by a factor close to $1/\kappa_g$, and the thermal masses remove its low-$\hat s$ part. Neither
of them changes the shape at large $\hat s$, so the $\hat s$ distribution of the sampled collisions depends only weakly
on $\kappa_g$ and on the thermal masses. In the annihilation channels, the decrease of $\hat\sigma$ largely compensates
the increase of $v_{\rm rel}$. In the heavy-pair channels and for heavy-quark jet partons, $v_{\rm rel}\hat\sigma$ rises
steeply above threshold.

In all channels with a $\hat t$-channel pole, the function $J$ grows as $E_b^2$ (Fig.~\ref{fig:J}(a,\,b)). The inner
integral in Eq.~(\ref{eq:Jmassless}) is dominated by the forward peak, $\int\dd\hat t\,\Msqreg\propto\hat s_{\rm
red}^2/\mu_g^2$, and the outer integral extends up to $\hat s_{{\rm red},+}\simeq4E_aE_b$. As for the cross-sections,
the curves for $\kappa_g=0.16$ lie above those for $\kappa_g=1.0$ by a factor close to $1/\kappa_g$. Channels with a gluon
as the collision partner lie above those with a quark partner by the colour factor $C_A/C_F=9/4$. The channels
$q_iq_j\to q_iq_j$, $q_iq_i\to q_iq_i$ and $q_i\bar q_i\to q_i\bar q_i$ share the same forward peak and are almost
indistinguishable. The masses enter $J$ only through the integration limits, and the curves with and without thermal
masses coincide wherever both are defined. With thermal masses, $J$ starts at $E_b=m_b$, the thermal mass of the medium
gluon or quark, while for massless partons it extends nearly down to $E_b=0$. The heavy-pair channels start at
$E_b\simeq M_Q^2/E_a$, where $\hat s_+$ reaches the pair threshold.

Since $J\propto E_b^2$, the sampling density $f_bJ$ shown in Fig.~\ref{fig:J}(c,\,d) is proportional to
$E_b^2f_b(E_b)$, which is the energy distribution of the medium partons themselves. Because the $\hat t$-channel
cross-section does not depend on $\hat s$, a fast jet parton selects its collision partners according to their
abundance, independently of their energy. For massless partons, $f_bJ$ has its maximum at about $1.6\,T$ for medium
gluons and $2.2\,T$ for medium quarks, and the mean energy of the struck parton equals the mean thermal energy. Above a
few $T$ the distribution decreases nearly as $e^{-E_b/T}$, so the cut-off $E_{b,\max}\approx20\,T$ lies far in the
tail. With thermal masses, $f_bJ$ starts at $E_b=m_b$ and its bulk is shifted to higher energies. The mean energy of
the struck parton then increases by about 40\,\% for medium gluons and by about 10\,\% for medium quarks. The regulator
changes only the normalisation of $f_bJ$ and not its shape, so the jet parton scatters off medium partons with the same
energy distribution for $\kappa_g=1.0$ and $0.16$. The annihilation and pair channels are again orders of magnitude
smaller.

In summary, the regulator scales $\hat\sigma$, $v_{\rm rel}\hat\sigma$ and $J$ by a factor close to $1/\kappa_g$, but
it modifies the matrix elements only for $|\hat t|$ of the order of $\mu_g^2$. The masses of the external legs, on the
other hand, leave the matrix elements and the plateau of the cross-sections unchanged. They act only through the
kinematic windows and through the density of scattering centres. These two mechanisms underlie the dependence of the
results of Sec.~\ref{sec:results} on $\kappa_g$, on the thermal masses and on the heavy-quark mass.

\section{Momentum loss}\label{app:momloss}
\begin{figure}
  \centering
  \figpanel[0.48]{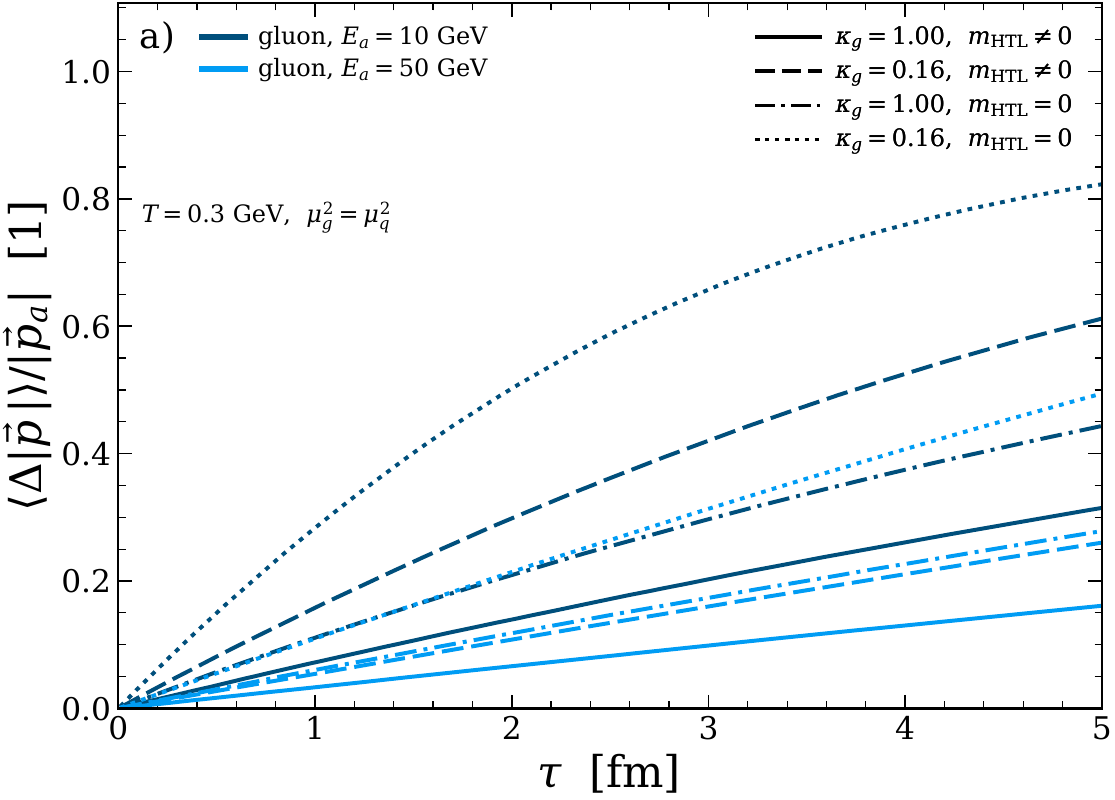}{a}\hfill
  \figpanel[0.48]{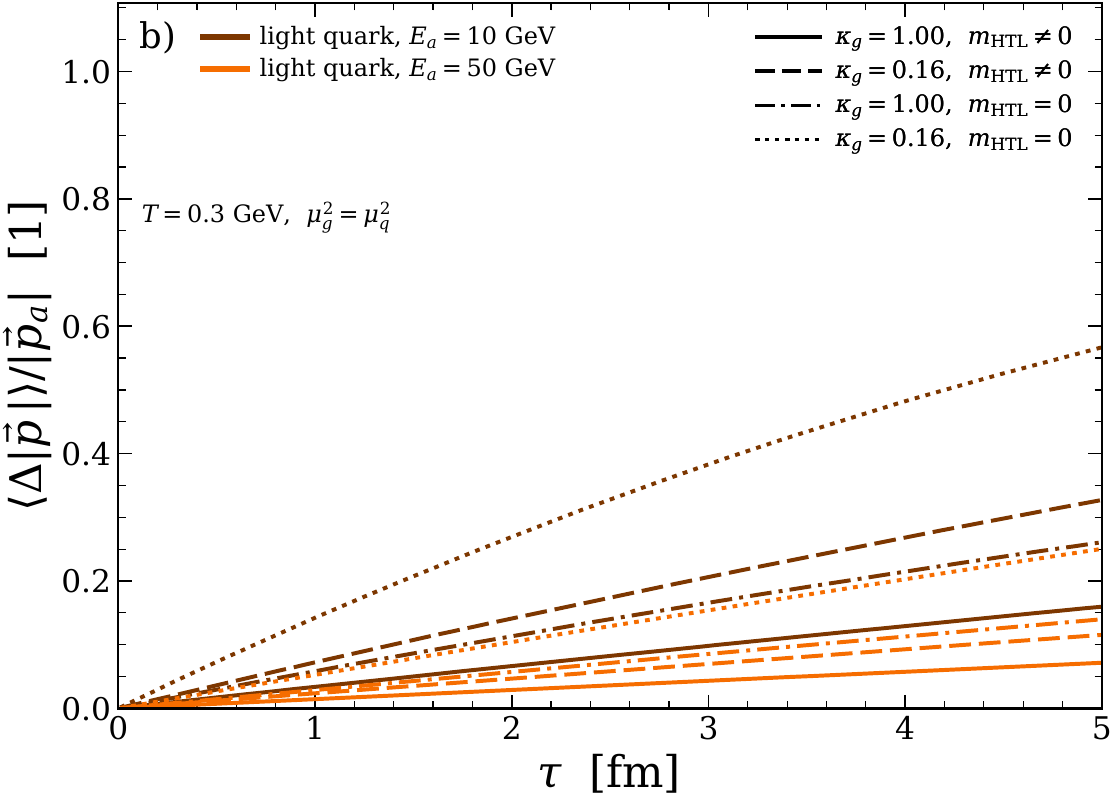}{b}\\[6pt]
  \figpanel[0.48]{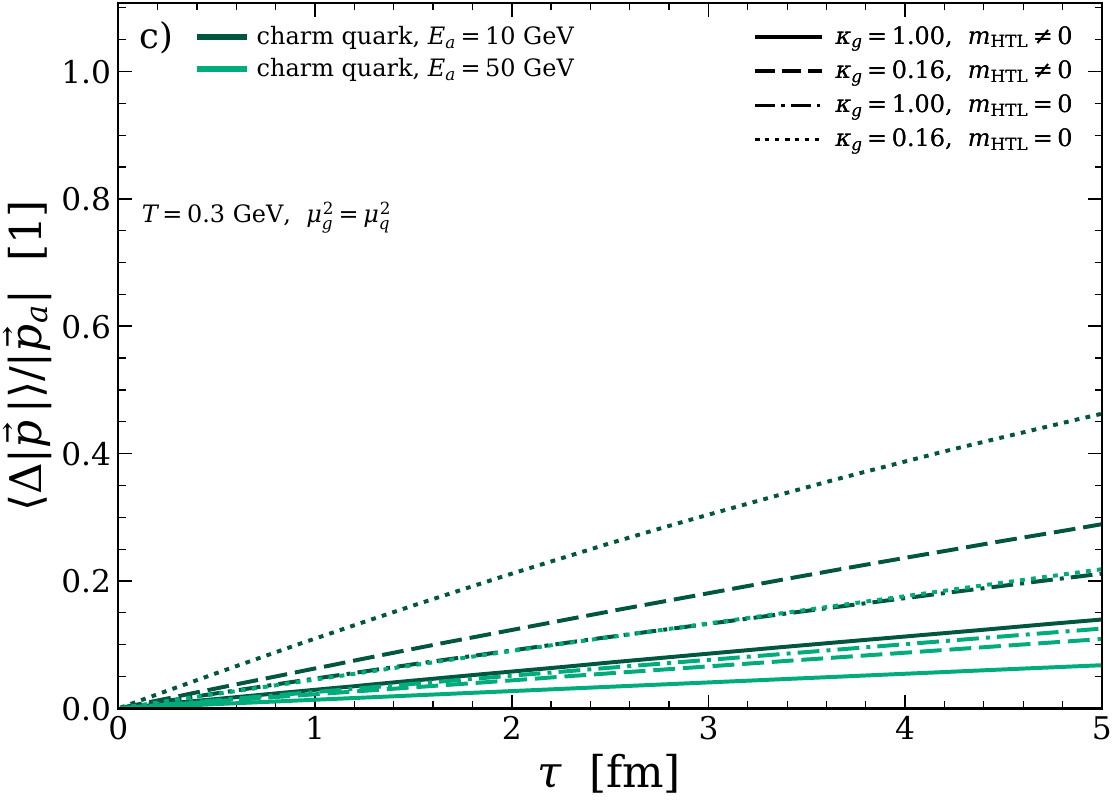}{c}\hfill
  \figpanel[0.48]{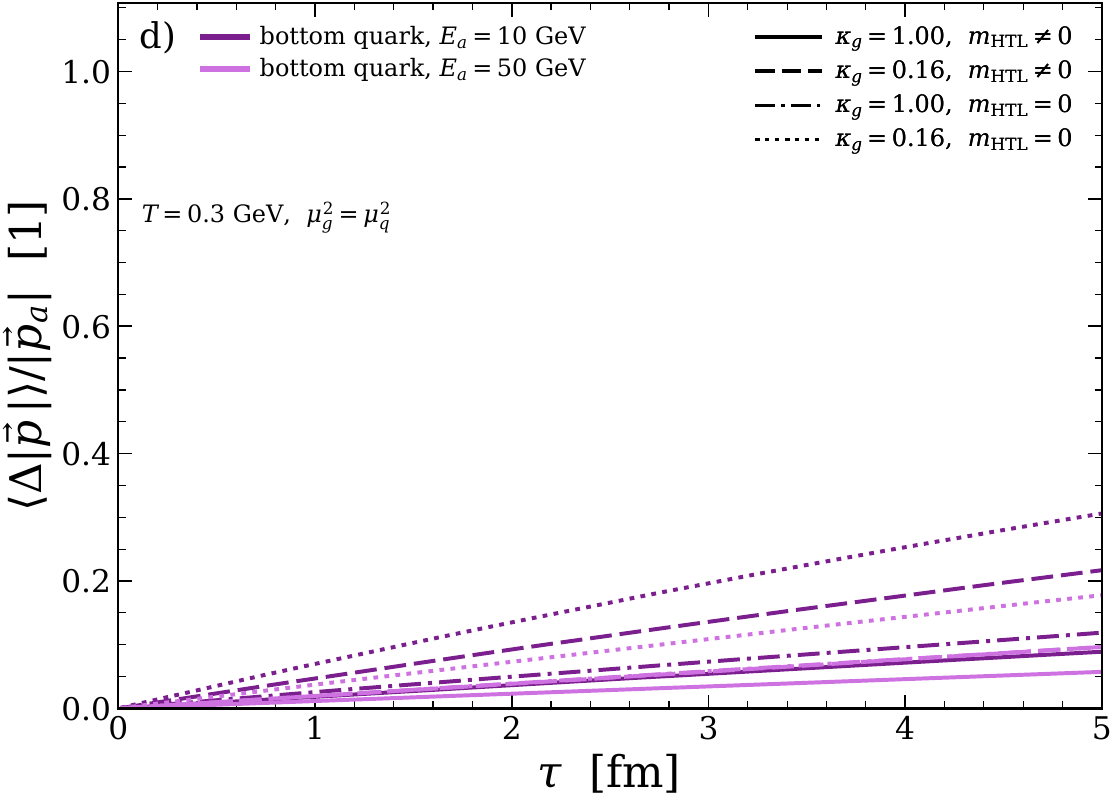}{d}
  \caption{\label{fig:brick_ploss}Mean fractional momentum loss $\langle\Delta|\vec p|\rangle/|\vec p_a|$ against
  the time $\tau$ in a static medium at $T=0.3$~GeV, for a gluon (a), light-quark (b), charm-quark (c) and
  bottom-quark (d) jet parton with initial energy $E_a=10$~GeV (dark) and 50~GeV (light). \cfgstyles}
\end{figure}

Figure~\ref{fig:brick_ploss} shows the mean fractional momentum loss
$\langle\Delta|\vec p|\rangle/|\vec p_a|$, $\Delta|\vec p|=|\vec p_a|-|\vec p|$, for the jet partons of
Fig.~\ref{fig:brick_eloss}. For gluons and light quarks it equals $\langle\Delta E\rangle/E_a$ within about 1\,\%. Since
$\dd E=v\,\dd|\vec p|$, the fractional momentum loss of a heavy quark exceeds its fractional energy loss by a factor
of about $E_a^2/|\vec p_a|^2=1/v_a^2$ as long as the loss is small. The factor is 1.3 for a bottom quark of 10~GeV
($v_a=0.88$) and below 1.05 for the charm quark at 10~GeV and for both heavy quarks at 50~GeV.

\section{Soft sector of the medium}\label{app:soft}
\begin{figure}
  \centering
  \figpanel[0.48]{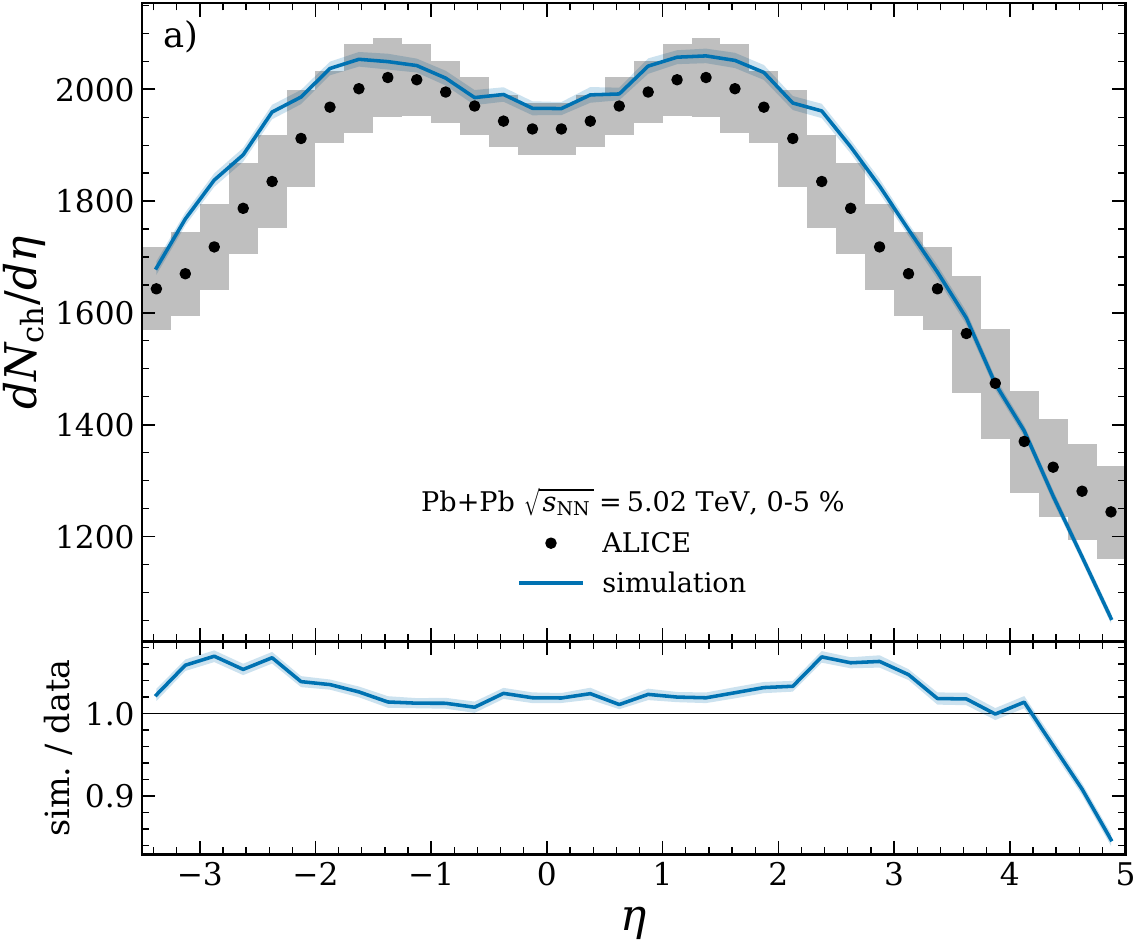}{a}\hfill
  \figpanel[0.48]{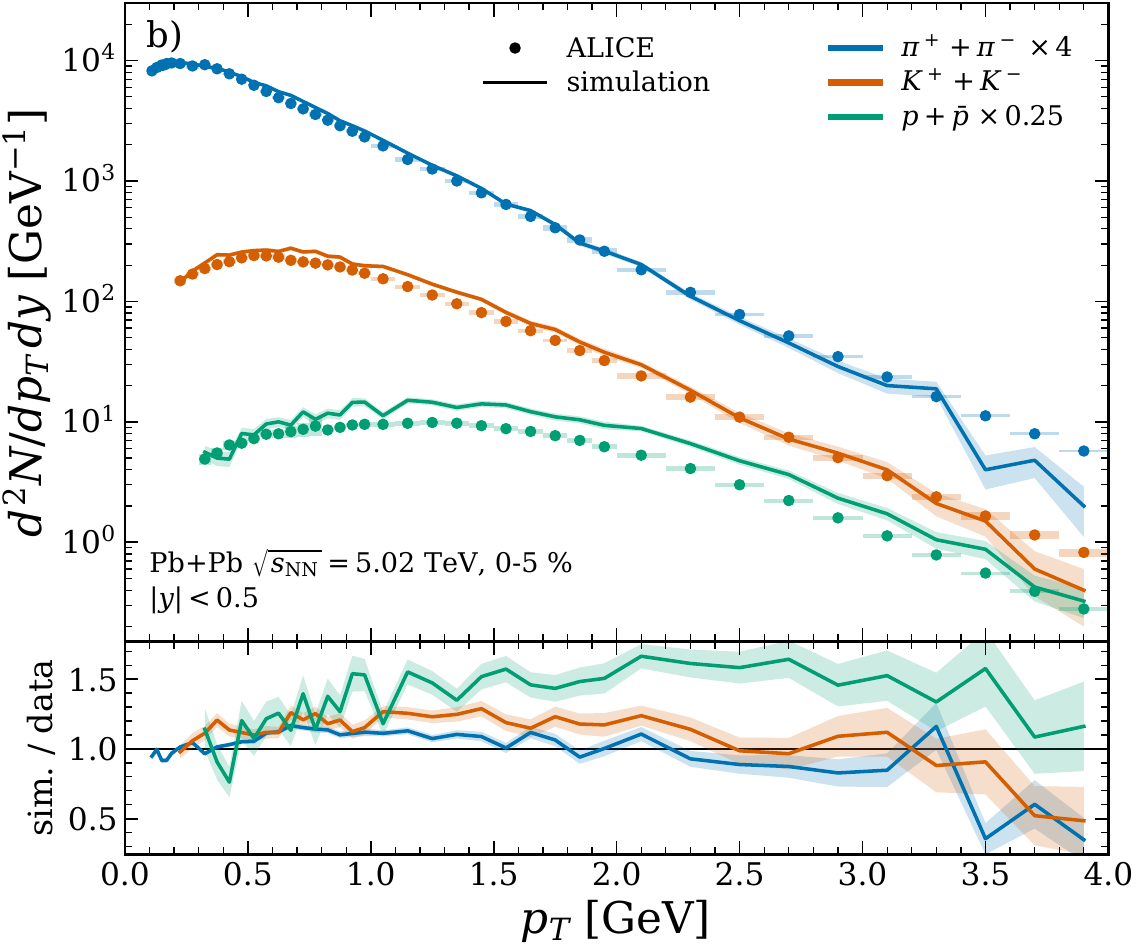}{b}
  \caption{\label{fig:medium_soft}Soft observables of 0--5\,\% Pb+Pb collisions at $\sqrt{s_{\rm NN}}=5.02$~TeV, with 50 hadron-sampler events followed by SMASH.
  (a)~Charged-particle pseudorapidity density compared with ALICE~\cite{ALICE:2016fbt}. (b)~Transverse-momentum
  spectra of $\pi^++\pi^-$ ($\times4$), $K^++K^-$ and $p+\bar p$ ($\times0.25$) at $|y|<0.5$ compared with
  ALICE~\cite{ALICE:2019hno}. Data: statistical errors as bars, systematic errors as boxes; the band is the
  statistical error of the simulation. The lower panels show simulation over data.}
\end{figure}

Figure~\ref{fig:medium_soft} compares the soft hadrons of the medium background of Sec.~\ref{sec:medium} with
ALICE data~\cite{ALICE:2016fbt,ALICE:2019hno}.

\bibliography{ref}

@article{Combridge:1978kx,
    author = "Combridge, B. L.",
    title = "{Associated Production of Heavy Flavor States in p p and anti-p p Interactions: Some QCD Estimates}",
    reportNumber = "CERN-TH-2574",
    doi = "10.1016/0550-3213(79)90449-8",
    journal = "Nucl. Phys. B",
    volume = "151",
    pages = "429--456",
    year = "1979"
}

@article{Auvinen:2009qm,
    author = "Auvinen, Jussi and Eskola, Kari J. and Renk, Thorsten",
    title = "{A Monte-Carlo model for elastic energy loss in a hydrodynamical background}",
    eprint = "0912.2265",
    archivePrefix = "arXiv",
    primaryClass = "hep-ph",
    doi = "10.1103/PhysRevC.82.024906",
    journal = "Phys. Rev. C",
    volume = "82",
    pages = "024906",
    year = "2010"
}

@article{Luo:2023nsi,
    author = "Luo, Tan and He, Yayun and Cao, Shanshan and Wang, Xin-Nian",
    title = "{Linear Boltzmann transport for jet propagation in the quark-gluon plasma: Inelastic processes and jet modification}",
    eprint = "2306.13742",
    archivePrefix = "arXiv",
    primaryClass = "nucl-th",
    doi = "10.1103/PhysRevC.109.034919",
    journal = "Phys. Rev. C",
    volume = "109",
    number = "3",
    pages = "034919",
    year = "2024"
}

@article{He:2015pra,
    author = "He, Yayun and Luo, Tan and Wang, Xin-Nian and Zhu, Yan",
    title = "{Linear Boltzmann Transport for Jet Propagation in the Quark-Gluon Plasma: Elastic Processes and Medium Recoil}",
    eprint = "1503.03313",
    archivePrefix = "arXiv",
    primaryClass = "nucl-th",
    doi = "10.1103/PhysRevC.91.054908",
    journal = "Phys. Rev. C",
    volume = "91",
    pages = "054908",
    year = "2015",
    note = "[Erratum: Phys.Rev.C 97, 019902 (2018)]"
}

@article{Karpenko:2024fgg,
    author = "Karpenko, Iurii and Lind, Alexander and Rohrmoser, Martin and Aichelin, Joerg and Gossiaux, Pol-Bernard",
    title = "{SUBA-jet: a new model for jets in heavy ion collisions}",
    eprint = "2404.14579",
    archivePrefix = "arXiv",
    primaryClass = "hep-ph",
    doi = "10.1007/JHEP03(2025)057",
    journal = "JHEP",
    volume = "2025",
    number = "03",
    pages = "057",
    year = "2025"
}

@techreport{Bjorken:1982tu,
    author = "Bjorken, J. D.",
    title = "{Energy Loss of Energetic Partons in Quark - Gluon Plasma: Possible Extinction of High p(t) Jets in Hadron - Hadron Collisions}",
    institution = "Fermilab",
    number = "FERMILAB-PUB-82-059-THY",
    month = "8",
    year = "1982"
}

@article{Braaten:1991we,
    author = "Braaten, Eric and Thoma, Markus H.",
    title = "{Energy loss of a heavy quark in the quark - gluon plasma}",
    reportNumber = "LBL-30998, NUHEP-TH-91-14",
    doi = "10.1103/PhysRevD.44.R2625",
    journal = "Phys. Rev. D",
    volume = "44",
    number = "9",
    pages = "R2625",
    year = "1991"
}

@article{Braaten:1991jj,
    author = "Braaten, Eric and Thoma, Markus H.",
    title = "{Energy loss of a heavy fermion in a hot plasma}",
    reportNumber = "LBL-30303, NUHEP-TH-91-2",
    doi = "10.1103/PhysRevD.44.1298",
    journal = "Phys. Rev. D",
    volume = "44",
    pages = "1298--1310",
    year = "1991"
}

@article{Peigne:2008nd,
    author = "Peigne, Stephane and Peshier, Andre",
    title = "{Collisional energy loss of a fast heavy quark in a quark-gluon plasma}",
    eprint = "0802.4364",
    archivePrefix = "arXiv",
    primaryClass = "hep-ph",
    doi = "10.1103/PhysRevD.77.114017",
    journal = "Phys. Rev. D",
    volume = "77",
    pages = "114017",
    year = "2008"
}

@article{Gossiaux:2008jv,
    author = "Gossiaux, P. B. and Aichelin, J.",
    editor = "Alam, Jan-e and Chattopadhyay, Subhasis and Nayak, Tapan and Sinha, Bikash and Viyogi, Yogendra P.",
    title = "{Towards an understanding of the RHIC single electron data}",
    eprint = "0802.2525",
    archivePrefix = "arXiv",
    primaryClass = "hep-ph",
    doi = "10.1103/PhysRevC.78.014904",
    journal = "Phys. Rev. C",
    volume = "78",
    pages = "014904",
    year = "2008"
}

@article{Moore:2004tg,
    author = "Moore, Guy D. and Teaney, Derek",
    title = "{How much do heavy quarks thermalize in a heavy ion collision?}",
    eprint = "hep-ph/0412346",
    archivePrefix = "arXiv",
    doi = "10.1103/PhysRevC.71.064904",
    journal = "Phys. Rev. C",
    volume = "71",
    pages = "064904",
    year = "2005"
}

@article{Combridge:1977dm,
    author = "Combridge, B. L. and Kripfganz, J. and Ranft, J.",
    title = "{Hadron Production at Large Transverse Momentum and QCD}",
    reportNumber = "CERN-TH-2343",
    doi = "10.1016/0370-2693(77)90528-7",
    journal = "Phys. Lett. B",
    volume = "70",
    pages = "234",
    year = "1977"
}

@article{Cutler:1977qm,
    author = "Cutler, Roger and Sivers, Dennis W.",
    title = "{Quantum Chromodynamic Gluon Contributions to Large p(T) Reactions}",
    reportNumber = "ANL-HEP-PR-77-40",
    doi = "10.1103/PhysRevD.17.196",
    journal = "Phys. Rev. D",
    volume = "17",
    pages = "196",
    year = "1978"
}

@article{Weldon:1982aq,
    author = "Weldon, H. Arthur",
    title = "{Covariant Calculations at Finite Temperature: The Relativistic Plasma}",
    reportNumber = "PRINT-82-0313 (PENN)",
    doi = "10.1103/PhysRevD.26.1394",
    journal = "Phys. Rev. D",
    volume = "26",
    pages = "1394",
    year = "1982"
}

@article{Weldon:1982bn,
    author = "Weldon, H. Arthur",
    title = "{Effective Fermion Masses of Order gT in High Temperature Gauge Theories with Exact Chiral Invariance}",
    reportNumber = "PRINT-82-0423 (PENN)",
    doi = "10.1103/PhysRevD.26.2789",
    journal = "Phys. Rev. D",
    volume = "26",
    pages = "2789",
    year = "1982"
}

@article{Arnold:2002zm,
    author = "Arnold, Peter Brockway and Moore, Guy D. and Yaffe, Laurence G.",
    title = "{Effective kinetic theory for high temperature gauge theories}",
    eprint = "hep-ph/0209353",
    archivePrefix = "arXiv",
    doi = "10.1088/1126-6708/2003/01/030",
    journal = "JHEP",
    volume = "2003",
    number = "01",
    pages = "030",
    year = "2003"
}

@article{Zapp:2008gi,
    author = "Zapp, Korinna and Ingelman, Gunnar and Rathsman, Johan and Stachel, Johanna and Wiedemann, Urs Achim",
    title = "{A Monte Carlo Model for 'Jet Quenching'}",
    eprint = "0804.3568",
    archivePrefix = "arXiv",
    primaryClass = "hep-ph",
    reportNumber = "CERN-PH-TH-2008-067",
    doi = "10.1140/epjc/s10052-009-0941-2",
    journal = "Eur. Phys. J. C",
    volume = "60",
    pages = "617--632",
    year = "2009"
}

@article{Zapp:2013vla,
    author = "Zapp, Korinna C.",
    title = "{JEWEL 2.0.0: directions for use}",
    eprint = "1311.0048",
    archivePrefix = "arXiv",
    primaryClass = "hep-ph",
    reportNumber = "CERN-PH-TH-2013-255, MCNET-13-17",
    doi = "10.1140/epjc/s10052-014-2762-1",
    journal = "Eur. Phys. J. C",
    volume = "74",
    number = "2",
    pages = "2762",
    year = "2014"
}

@article{Milhano:2017nzm,
    author = "Milhano, Guilherme and Wiedemann, Urs Achim and Zapp, Korinna Christine",
    title = "{Sensitivity of jet substructure to jet-induced medium response}",
    eprint = "1707.04142",
    archivePrefix = "arXiv",
    primaryClass = "hep-ph",
    reportNumber = "CERN-TH-2017-150, MCNET-17-12",
    doi = "10.1016/j.physletb.2018.01.029",
    journal = "Phys. Lett. B",
    volume = "779",
    pages = "409--413",
    year = "2018"
}

@article{Xu:2004mz,
    author = "Xu, Zhe and Greiner, Carsten",
    title = "{Thermalization of gluons in ultrarelativistic heavy ion collisions by including three-body interactions in a parton cascade}",
    eprint = "hep-ph/0406278",
    archivePrefix = "arXiv",
    doi = "10.1103/PhysRevC.71.064901",
    journal = "Phys. Rev. C",
    volume = "71",
    pages = "064901",
    year = "2005"
}

@article{KunnawalkamElayavalli:2017hxo,
    author = "Kunnawalkam Elayavalli, Raghav and Zapp, Korinna Christine",
    title = "{Medium response in JEWEL and its impact on jet shape observables in heavy ion collisions}",
    eprint = "1707.01539",
    archivePrefix = "arXiv",
    primaryClass = "hep-ph",
    reportNumber = "CERN-TH-2017-146, MCNET-17-11",
    doi = "10.1007/JHEP07(2017)141",
    journal = "JHEP",
    volume = "2017",
    number = "07",
    pages = "141",
    year = "2017"
}

@article{Eskola:1999fc,
    author = "Eskola, K. J. and Kajantie, K. and Ruuskanen, P. V. and Tuominen, Kimmo",
    title = "{Scaling of transverse energies and multiplicities with atomic number and energy in ultrarelativistic nuclear collisions}",
    eprint = "hep-ph/9909456",
    archivePrefix = "arXiv",
    reportNumber = "JYFL-8-99",
    doi = "10.1016/S0550-3213(99)00720-8",
    journal = "Nucl. Phys. B",
    volume = "570",
    pages = "379--389",
    year = "2000"
}

@article{Niemi:2015qia,
    author = "Niemi, H. and Eskola, K. J. and Paatelainen, R.",
    title = "{Event-by-event fluctuations in a perturbative QCD + saturation + hydrodynamics model: Determining QCD matter shear viscosity in ultrarelativistic heavy-ion collisions}",
    eprint = "1505.02677",
    archivePrefix = "arXiv",
    primaryClass = "hep-ph",
    doi = "10.1103/PhysRevC.93.024907",
    journal = "Phys. Rev. C",
    volume = "93",
    number = "2",
    pages = "024907",
    year = "2016"
}

@article{Kuha:2024kmq,
    author = "Kuha, Mikko and Auvinen, Jussi and Eskola, Kari J. and Hirvonen, Henry and Kanakubo, Yuuka and Niemi, Harri",
    title = "{Monte Carlo event generator MC-EKRT with saturated minijet production for initializing (3+1)D fluid dynamics in high-energy nuclear collisions}",
    eprint = "2406.17592",
    archivePrefix = "arXiv",
    primaryClass = "hep-ph",
    doi = "10.1103/PhysRevC.111.054914",
    journal = "Phys. Rev. C",
    volume = "111",
    number = "5",
    pages = "054914",
    year = "2025"
}

@article{Kurkela:2018vqr,
    author = {Kurkela, Aleksi and Mazeliauskas, Aleksas and Paquet, Jean-Fran{\c{c}}ois and Schlichting, S{\"o}ren and Teaney, Derek},
    title = "{Effective kinetic description of event-by-event pre-equilibrium dynamics in high-energy heavy-ion collisions}",
    eprint = "1805.00961",
    archivePrefix = "arXiv",
    primaryClass = "hep-ph",
    doi = "10.1103/PhysRevC.99.034910",
    journal = "Phys. Rev. C",
    volume = "99",
    number = "3",
    pages = "034910",
    year = "2019"
}

@article{Kurkela:2018wud,
    author = {Kurkela, Aleksi and Mazeliauskas, Aleksas and Paquet, Jean-Fran{\c{c}}ois and Schlichting, S{\"o}ren and Teaney, Derek},
    title = "{Matching the Nonequilibrium Initial Stage of Heavy Ion Collisions to Hydrodynamics with QCD Kinetic Theory}",
    eprint = "1805.01604",
    archivePrefix = "arXiv",
    primaryClass = "hep-ph",
    doi = "10.1103/PhysRevLett.122.122302",
    journal = "Phys. Rev. Lett.",
    volume = "122",
    number = "12",
    pages = "122302",
    year = "2019"
}

@article{Karpenko:2013wva,
    author = "Karpenko, Iu. and Huovinen, P. and Bleicher, M.",
    title = "{A 3+1 dimensional viscous hydrodynamic code for relativistic heavy ion collisions}",
    eprint = "1312.4160",
    archivePrefix = "arXiv",
    primaryClass = "nucl-th",
    doi = "10.1016/j.cpc.2014.07.010",
    journal = "Comput. Phys. Commun.",
    volume = "185",
    pages = "3016--3027",
    year = "2014"
}

@article{Israel:1979wp,
    author = "Israel, W. and Stewart, J. M.",
    title = "{Transient relativistic thermodynamics and kinetic theory}",
    doi = "10.1016/0003-4916(79)90130-1",
    journal = "Annals Phys.",
    volume = "118",
    pages = "341--372",
    year = "1979"
}

@article{Denicol:2012cn,
    author = "Denicol, G. S. and Niemi, H. and Molnar, E. and Rischke, D. H.",
    title = "{Derivation of transient relativistic fluid dynamics from the Boltzmann equation}",
    eprint = "1202.4551",
    archivePrefix = "arXiv",
    primaryClass = "nucl-th",
    doi = "10.1103/PhysRevD.85.114047",
    journal = "Phys. Rev. D",
    volume = "85",
    pages = "114047",
    year = "2012",
    note = "[Erratum: Phys.Rev.D 91, 039902 (2015)]"
}

@article{Borsanyi:2016ksw,
    author = "Borsanyi, Sz. and others",
    title = "{Calculation of the axion mass based on high-temperature lattice quantum chromodynamics}",
    eprint = "1606.07494",
    archivePrefix = "arXiv",
    primaryClass = "hep-lat",
    reportNumber = "DESY-16-105",
    doi = "10.1038/nature20115",
    journal = "Nature",
    volume = "539",
    number = "7627",
    pages = "69--71",
    year = "2016"
}

@article{Hirvonen:2022xfv,
    author = "Hirvonen, H. and Eskola, K. J. and Niemi, H.",
    title = "{Flow correlations from a hydrodynamics model with dynamical freeze-out and initial conditions based on perturbative QCD and saturation}",
    eprint = "2206.15207",
    archivePrefix = "arXiv",
    primaryClass = "hep-ph",
    doi = "10.1103/PhysRevC.106.044913",
    journal = "Phys. Rev. C",
    volume = "106",
    number = "4",
    pages = "044913",
    year = "2022"
}

@article{Auvinen:2026haf,
    author = "Auvinen, Jussi and Eskola, Kari J. and Hirvonen, Henry and Niemi, Harri",
    title = "{Neural-network-enhanced Bayesian global analysis of relativistic heavy-ion collisions}",
    eprint = "2603.26413",
    archivePrefix = "arXiv",
    primaryClass = "hep-ph",
    doi = "10.1103/13dy-4g64",
    journal = "Phys. Rev. C",
    volume = "114",
    number = "1",
    pages = "014904",
    year = "2026"
}

@article{SMASH:2016zqf,
    author = "Weil, J. and others",
    collaboration = "SMASH",
    title = "{Particle production and equilibrium properties within a new hadron transport approach for heavy-ion collisions}",
    eprint = "1606.06642",
    archivePrefix = "arXiv",
    primaryClass = "nucl-th",
    doi = "10.1103/PhysRevC.94.054905",
    journal = "Phys. Rev. C",
    volume = "94",
    number = "5",
    pages = "054905",
    year = "2016"
}

@article{ALICE:2016fbt,
    author = "Adam, Jaroslav and others",
    collaboration = "ALICE",
    title = "{Centrality dependence of the pseudorapidity density distribution for charged particles in Pb-Pb collisions at $\sqrt{s_{\rm NN}}=5.02$ TeV}",
    eprint = "1612.08966",
    archivePrefix = "arXiv",
    primaryClass = "nucl-ex",
    reportNumber = "CERN-EP-2016-327",
    doi = "10.1016/j.physletb.2017.07.017",
    journal = "Phys. Lett. B",
    volume = "772",
    pages = "567--577",
    year = "2017"
}

@article{ALICE:2019hno,
    author = "Acharya, Shreyasi and others",
    collaboration = "ALICE",
    title = "{Production of charged pions, kaons, and (anti-)protons in Pb-Pb and inelastic $pp$ collisions at $\sqrt {s_{NN}}$ = 5.02 TeV}",
    eprint = "1910.07678",
    archivePrefix = "arXiv",
    primaryClass = "nucl-ex",
    reportNumber = "CERN-EP-2019-208",
    doi = "10.1103/PhysRevC.101.044907",
    journal = "Phys. Rev. C",
    volume = "101",
    number = "4",
    pages = "044907",
    year = "2020"
}

@article{Sjostrand:2004ef,
    author = "Sjostrand, T. and Skands, Peter Z.",
    title = "{Transverse-momentum-ordered showers and interleaved multiple interactions}",
    eprint = "hep-ph/0408302",
    archivePrefix = "arXiv",
    reportNumber = "LU-TP-04-29",
    doi = "10.1140/epjc/s2004-02084-y",
    journal = "Eur. Phys. J. C",
    volume = "39",
    pages = "129--154",
    year = "2005"
}

@article{Bierlich:2022pfr,
    author = "Bierlich, Christian and others",
    title = "{A comprehensive guide to the physics and usage of PYTHIA 8.3}",
    eprint = "2203.11601",
    archivePrefix = "arXiv",
    primaryClass = "hep-ph",
    reportNumber = "LU-TP 22-16, MCNET-22-04, FERMILAB-PUB-22-227-SCD",
    doi = "10.21468/SciPostPhysCodeb.8",
    journal = "SciPost Phys. Codeb.",
    volume = "2022",
    pages = "8",
    year = "2022"
}

@article{Cacciari:2011ma,
    author = "Cacciari, Matteo and Salam, Gavin P. and Soyez, Gregory",
    title = "{FastJet User Manual}",
    eprint = "1111.6097",
    archivePrefix = "arXiv",
    primaryClass = "hep-ph",
    reportNumber = "CERN-PH-TH-2011-297",
    doi = "10.1140/epjc/s10052-012-1896-2",
    journal = "Eur. Phys. J. C",
    volume = "72",
    pages = "1896",
    year = "2012"
}

@article{Cacciari:2008gp,
    author = "Cacciari, Matteo and Salam, Gavin P. and Soyez, Gregory",
    title = "{The anti-$k_t$ jet clustering algorithm}",
    eprint = "0802.1189",
    archivePrefix = "arXiv",
    primaryClass = "hep-ph",
    reportNumber = "LPTHE-07-03",
    doi = "10.1088/1126-6708/2008/04/063",
    journal = "JHEP",
    volume = "2008",
    number = "04",
    pages = "063",
    year = "2008"
}

@article{ATLAS:2018gwx,
    author = "Aaboud, Morad and others",
    collaboration = "ATLAS",
    title = "{Measurement of the nuclear modification factor for inclusive jets in Pb+Pb collisions at $\sqrt{s_\mathrm{NN}}=5.02$ TeV with the ATLAS detector}",
    eprint = "1805.05635",
    archivePrefix = "arXiv",
    primaryClass = "nucl-ex",
    reportNumber = "CERN-EP-2018-105",
    doi = "10.1016/j.physletb.2018.10.076",
    journal = "Phys. Lett. B",
    volume = "790",
    pages = "108--128",
    year = "2019"
}

@article{ATLAS:2019pid,
    author = "Aad, Georges and others",
    collaboration = "ATLAS",
    title = "{Measurement of angular and momentum distributions of charged particles within and around jets in Pb+Pb and $pp$ collisions at $\sqrt{s_{\mathrm{NN}}} = 5.02$ TeV with the ATLAS detector}",
    eprint = "1908.05264",
    archivePrefix = "arXiv",
    primaryClass = "nucl-ex",
    reportNumber = "CERN-EP-2019-158",
    doi = "10.1103/PhysRevC.100.064901",
    journal = "Phys. Rev. C",
    volume = "100",
    number = "6",
    pages = "064901",
    year = "2019",
    note = "[Erratum: Phys.Rev.C 101, 059903 (2020)]"
}

@article{ATLAS:2018bvp,
    author = "Aaboud, Morad and others",
    collaboration = "ATLAS",
    title = "{Measurement of jet fragmentation in Pb+Pb and $pp$ collisions at $\sqrt{s_{NN}} = 5.02$ TeV with the ATLAS detector}",
    eprint = "1805.05424",
    archivePrefix = "arXiv",
    primaryClass = "nucl-ex",
    reportNumber = "CERN-EP-2018-096",
    doi = "10.1103/PhysRevC.98.024908",
    journal = "Phys. Rev. C",
    volume = "98",
    number = "2",
    pages = "024908",
    year = "2018"
}

@article{Eskola:2009uj,
    author = "Eskola, K. J. and Paukkunen, H. and Salgado, C. A.",
    title = "{EPS09: A New Generation of NLO and LO Nuclear Parton Distribution Functions}",
    eprint = "0902.4154",
    archivePrefix = "arXiv",
    primaryClass = "hep-ph",
    doi = "10.1088/1126-6708/2009/04/065",
    journal = "JHEP",
    volume = "2009",
    number = "04",
    pages = "065",
    year = "2009"
}

@article{Ball:2013hta,
    author = "Ball, Richard D. and others",
    collaboration = "NNPDF",
    title = "{Parton distributions with QED corrections}",
    eprint = "1308.0598",
    archivePrefix = "arXiv",
    primaryClass = "hep-ph",
    doi = "10.1016/j.nuclphysb.2013.10.010",
    journal = "Nucl. Phys. B",
    volume = "877",
    pages = "290--320",
    year = "2013"
}

@article{Skands:2014pea,
    author = "Skands, Peter and Carrazza, Stefano and Rojo, Juan",
    title = "{Tuning PYTHIA 8.1: the Monash 2013 Tune}",
    eprint = "1404.5630",
    archivePrefix = "arXiv",
    primaryClass = "hep-ph",
    doi = "10.1140/epjc/s10052-014-3024-y",
    journal = "Eur. Phys. J. C",
    volume = "74",
    number = "8",
    pages = "3024",
    year = "2014"
}

@incollection{Landau-mechanics,
    author = "Landau, L.D. and Lifshitz, E.M.",
    title = "{Mechanics}",
    booktitle = "Course of Theoretical Physics, 3rd ed.",
    editor = "Sykes, J.B. and Bell, J.S.",
    publisher = "Butterworth-Heinemann",
    year = "1976",
}

@article{Spousta:2015fca,
    author = "Spousta, Martin and Cole, Brian",
    title = "{Interpreting single jet measurements in Pb $+$ Pb collisions at the LHC}",
    eprint = "1504.05169",
    archivePrefix = "arXiv",
    primaryClass = "hep-ph",
    doi = "10.1140/epjc/s10052-016-3896-0",
    journal = "Eur. Phys. J. C",
    volume = "76",
    pages = "50",
    year = "2016"
}

@article{Brewer:2018dfs,
    author = "Brewer, Jasmine and Milhano, Jos\'e Guilherme and Thaler, Jesse",
    title = "{Sorting out quenched jets}",
    eprint = "1812.05111",
    archivePrefix = "arXiv",
    primaryClass = "hep-ph",
    doi = "10.1103/PhysRevLett.122.222301",
    journal = "Phys. Rev. Lett.",
    volume = "122",
    pages = "222301",
    year = "2019"
}

@article{Rajagopal:2016uip,
    author = "Rajagopal, Krishna and Sadofyev, Andrey V. and van der Schee, Wilke",
    title = "{Evolution of the jet opening angle distribution in holographic plasma}",
    eprint = "1602.04187",
    archivePrefix = "arXiv",
    primaryClass = "nucl-th",
    doi = "10.1103/PhysRevLett.116.211603",
    journal = "Phys. Rev. Lett.",
    volume = "116",
    pages = "211603",
    year = "2016"
}

@article{Maity:2025zvz,
    author = "Maity, Monideepa and Pal, Subrata",
    title = "{Jet shape modification in a transport calculation}",
    eprint = "2505.02436",
    archivePrefix = "arXiv",
    primaryClass = "nucl-th",
    doi = "10.1016/j.physletb.2025.139595",
    journal = "Phys. Lett. B",
    volume = "866",
    pages = "139595",
    year = "2025"
}

@article{Luo:2021hoo,
    author = "Luo, Ao and Mao, Ya-Xian and Qin, Guang-You and Wang, En-Ke and Zhang, Han-Zhong",
    title = "{Jet shape and redistribution of the lost energy from jets in Pb+Pb collisions at the LHC in a multiphase transport model}",
    eprint = "2107.11751",
    archivePrefix = "arXiv",
    primaryClass = "hep-ph",
    doi = "10.1140/epjc/s10052-022-10110-9",
    journal = "Eur. Phys. J. C",
    volume = "82",
    pages = "156",
    year = "2022"
}

@article{Senzel:2016qau,
    author = "Senzel, F. and Uphoff, J. and Xu, Z. and Greiner, C.",
    title = "{The different energy loss mechanisms of inclusive and b-tagged reconstructed jets within ultra-relativistic heavy-ion collisions}",
    eprint = "1602.05086",
    archivePrefix = "arXiv",
    primaryClass = "hep-ph",
    doi = "10.1016/j.physletb.2017.09.022",
    journal = "Phys. Lett. B",
    volume = "773",
    pages = "620--624",
    year = "2017"
}

@article{Liu:2022kzv,
    author = "Liu, Yun-Fan and Dai, Wei and Zhang, Ben-Wei and Wang, Enke",
    title = "{Exposing the dead-cone effect of jet quenching in QCD medium}",
    eprint = "2205.14668",
    archivePrefix = "arXiv",
    primaryClass = "hep-ph",
    doi = "10.1088/1674-1137/ada7cf",
    journal = "Chin. Phys. C",
    volume = "49",
    pages = "044108",
    year = "2025"
}

@article{Wang:2019xey,
    author = "Wang, Sa and Dai, Wei and Zhang, Ben-Wei and Wang, Enke",
    title = "{Diffusion of charm quarks in jets in high-energy heavy-ion collisions}",
    eprint = "1906.01499",
    archivePrefix = "arXiv",
    primaryClass = "nucl-th",
    doi = "10.1140/epjc/s10052-019-7312-4",
    journal = "Eur. Phys. J. C",
    volume = "79",
    pages = "789",
    year = "2019"
}

@article{Beraudo:2025nvq,
    author = "Beraudo, Andrea and Du Plessis, Jean F. and Pablos, Daniel and Rajagopal, Krishna",
    title = "{Heavy quark energy loss in the Hybrid Model}",
    eprint = "2510.24847",
    archivePrefix = "arXiv",
    primaryClass = "hep-ph",
    doi = "10.1007/JHEP06(2026)220",
    journal = "JHEP",
    volume = "2026",
    number = "06",
    pages = "220",
    year = "2026"
}

@article{Djordjevic:2026udm,
    author = "Djordjevic, Magdalena and Ilic, Bojana and Djordjevic, Marko",
    title = "{Cone-dependent jet collisional energy loss in finite QCD medium}",
    eprint = "2601.21655",
    archivePrefix = "arXiv",
    primaryClass = "hep-ph",
    doi = "10.1016/j.physletb.2026.140549",
    journal = "Phys. Lett. B",
    volume = "878",
    pages = "140549",
    year = "2026"
}

@article{Chang:2016gjp,
    author = "Chang, Ning-Bo and Qin, Guang-You",
    title = "{Full jet evolution in quark-gluon plasma and nuclear modification of jet production and jet shape in Pb+Pb collisions at 2.76 ATeV at the CERN Large Hadron Collider}",
    eprint = "1603.01920",
    archivePrefix = "arXiv",
    primaryClass = "nucl-th",
    doi = "10.1103/PhysRevC.94.024902",
    journal = "Phys. Rev. C",
    volume = "94",
    pages = "024902",
    year = "2016"
}

@article{JETSCAPE:2021ehl,
    author = "Cao, S. and others",
    collaboration = "JETSCAPE",
    title = "{Determining the jet transport coefficient $\hat{q}$ from inclusive hadron suppression measurements using Bayesian parameter estimation}",
    eprint = "2102.11337",
    archivePrefix = "arXiv",
    primaryClass = "nucl-th",
    doi = "10.1103/PhysRevC.104.024905",
    journal = "Phys. Rev. C",
    volume = "104",
    pages = "024905",
    year = "2021"
}

@article{JET:2013cls,
    author = "Burke, Karen M. and others",
    collaboration = "JET",
    title = "{Extracting the jet transport coefficient from jet quenching in high-energy heavy-ion collisions}",
    eprint = "1312.5003",
    archivePrefix = "arXiv",
    primaryClass = "nucl-th",
    doi = "10.1103/PhysRevC.90.014909",
    journal = "Phys. Rev. C",
    volume = "90",
    pages = "014909",
    year = "2014"
}

@article{Cao:2017hhk,
    author = "Cao, Shanshan and Luo, Tan and Qin, Guang-You and Wang, Xin-Nian",
    title = "{Heavy and light flavor jet quenching at RHIC and LHC energies}",
    eprint = "1703.00822",
    archivePrefix = "arXiv",
    primaryClass = "nucl-th",
    doi = "10.1016/j.physletb.2017.12.023",
    journal = "Phys. Lett. B",
    volume = "777",
    pages = "255--259",
    year = "2018"
}

@article{Berrehrah:2014kba,
    author = "Berrehrah, H. and Gossiaux, P. B. and Aichelin, J. and Cassing, W. and Bratkovskaya, E.",
    title = "{Dynamical collisional energy loss and transport properties of on- and off-shell heavy quarks in vacuum and in the Quark Gluon Plasma}",
    eprint = "1405.3243",
    archivePrefix = "arXiv",
    primaryClass = "hep-ph",
    doi = "10.1103/PhysRevC.90.064906",
    journal = "Phys. Rev. C",
    volume = "90",
    pages = "064906",
    year = "2014"
}

@article{Uphoff:2011ad,
    author        = "Uphoff, Jan and Fochler, Oliver and Xu, Zhe and Greiner, Carsten",
    title         = "{Elliptic flow and energy loss of heavy quarks in ultra-relativistic heavy ion collisions}",
    journal       = "Phys. Rev. C",
    volume        = "84",
    number        = "2",
    pages         = "024908",
    year          = "2011",
    doi           = "10.1103/PhysRevC.84.024908",
    eprint        = "1104.2295",
    archivePrefix = "arXiv",
    primaryClass  = "hep-ph"
}

@article{Gyulassy:1993hr,
    author        = "Gyulassy, Miklos and Wang, Xin-Nian",
    title         = "{Multiple collisions and induced gluon bremsstrahlung in QCD}",
    journal       = "Nucl. Phys. B",
    volume        = "420",
    number        = "3",
    pages         = "583--614",
    year          = "1994",
    doi           = "10.1016/0550-3213(94)90079-5",
    eprint        = "nucl-th/9306003",
    archivePrefix = "arXiv"
}

@article{Jing:2025bwi,
    author = "Jing, Peng and Dang, Yichao and Zhang, Lejing and He, Yang and Cao, Shanshan and Yi, Li and Wang, Xin-Nian",
    title = "{Emergence of Thermal Recoil Jets in High-Energy Heavy-Ion Collisions}",
    eprint = "2512.12715",
    archivePrefix = "arXiv",
    primaryClass = "nucl-th",
    doi = "10.1103/9x1t-b84m",
    journal = "Phys. Rev. Lett.",
    volume = "137",
    number = "10",
    pages = "102301",
    year = "2026"
}

@article{ALICE:2024gqr,
    author = "Acharya, Shreyasi and others",
    collaboration = "ALICE",
    title = "{Investigating charm quark energy loss in medium with the nuclear modification factor of D$^0$-tagged jets}",
    eprint = "2409.11939",
    archivePrefix = "arXiv",
    primaryClass = "nucl-ex",
    reportNumber = "CERN-EP-2024-240",
    doi = "10.1016/j.physletb.2026.140299",
    journal = "Phys. Lett. B",
    volume = "875",
    pages = "140299",
    year = "2026"
}

@article{ATLAS:2022agz,
    author = "Aad, Georges and others",
    collaboration = "ATLAS",
    title = "{Measurement of the nuclear modification factor of $b$-jets in 5.02~TeV Pb+Pb collisions with the ATLAS detector}",
    eprint = "2204.13530",
    archivePrefix = "arXiv",
    primaryClass = "nucl-ex",
    reportNumber = "CERN-EP-2022-043",
    doi = "10.1140/epjc/s10052-023-11427-9",
    journal = "Eur. Phys. J. C",
    volume = "83",
    number = "5",
    pages = "438",
    year = "2023"
}

@article{Berrehrah:2013mua,
    author = "Berrehrah, H. and Bratkovskaya, E. and Cassing, W. and Gossiaux, P. B. and Aichelin, J. and Bleicher, M.",
    title = "{Collisional processes of on-shell and off-shell heavy quarks in vacuum and in the Quark-Gluon-Plasma}",
    eprint = "1308.5148",
    archivePrefix = "arXiv",
    primaryClass = "hep-ph",
    doi = "10.1103/PhysRevC.89.054901",
    journal = "Phys. Rev. C",
    volume = "89",
    number = "5",
    pages = "054901",
    year = "2014"
}

@article{Moreau:2019vhw,
    author = "Moreau, Pierre and Soloveva, Olga and Oliva, Lucia and Song, Taesoo and Cassing, Wolfgang and Bratkovskaya, Elena",
    title = "{Exploring the partonic phase at finite chemical potential within an extended off-shell transport approach}",
    eprint = "1903.10257",
    archivePrefix = "arXiv",
    primaryClass = "nucl-th",
    doi = "10.1103/PhysRevC.100.014911",
    journal = "Phys. Rev. C",
    volume = "100",
    number = "1",
    pages = "014911",
    year = "2019"
}

@article{Aurenche:2002pd,
    author = "Aurenche, P. and Gelis, F. and Zaraket, H.",
    title = "{A Simple sum rule for the thermal gluon spectral function and applications}",
    eprint = "hep-ph/0204146",
    archivePrefix = "arXiv",
    reportNumber = "LAPTH-909-02, LPT-ORSAY-02-27",
    doi = "10.1088/1126-6708/2002/05/043",
    journal = "JHEP",
    volume = "05",
    pages = "043",
    year = "2002"
}

\end{document}